\documentclass[10pt]{article}

\makeatletter
\def\@part[#1]#2{%
  \refstepcounter{part}%
  \addcontentsline{toc}{part}{\protect\numberline{\thepart}#1}%
  {\centering\interlinepenalty\@M\normalfont\Large\bfseries
   \partname\nobreakspace\thepart.\ #2\par}%
  \nobreak\vskip 2ex\@afterheading}
\makeatother

\usepackage{dcolumn}
\usepackage{bm}
\usepackage{hyperref}
\usepackage{verbatim}       

\usepackage{color}
\usepackage{graphicx}

\usepackage{amsthm}
\usepackage{amssymb}

\usepackage{bm}
\usepackage{amstext}
\usepackage{psfrag}
\usepackage{amsmath}
\usepackage{amsfonts}
\usepackage{units}
\usepackage{mathrsfs}

\usepackage{array}

\newcommand{\p}{\partial}

\newcommand{\dd}{{\rm d}}

\newcommand{\bd}{\begin{definition}}                
\newcommand{\ed}{\end{definition}}                  
\newcommand{\bc}{\begin{corollary}}                 
\newcommand{\ec}{\end{corollary}}                   
\newcommand{\bl}{\begin{lemma}}                     
\newcommand{\el}{\end{lemma}}                       
\newcommand{\bp}{\begin{proposition}}            
\newcommand{\ep}{\end{proposition}}                
\newcommand{\bere}{\begin{remark}}                  
\newcommand{\ere}{\end{remark}}                     

\newcommand{\bt}{\begin{theorem}}
\newcommand{\et}{\end{theorem}}

\newcommand{\be}{\begin{equation}}
\newcommand{\ee}{\end{equation}}

\newcommand{\bit}{\begin{itemize}}
\newcommand{\eit}{\end{itemize}}
\newtheorem{theorem}{Theorem}[section]
\newtheorem{corollary}[theorem]{Corollary}
\newtheorem{lemma}[theorem]{Lemma}
\newtheorem{proposition}[theorem]{Proposition}
\theoremstyle{definition}
\newtheorem{definition}[theorem]{Definition}
\theoremstyle{remark}
\newtheorem{remark}[theorem]{Remark}
\newtheorem{example}[theorem]{Example}

\begin{document}

\title{Area theorem and regularity of compact Cauchy horizons in Finsler spacetimes}

\author{E. Minguzzi\footnote{Dipartimento di Matematica, Universit\`a degli Studi di Pisa,  Via
B. Pontecorvo 5,  I-56127 Pisa, Italy. E-mail:
ettore.minguzzi@unipi.it, ORCID:0000-0002-8293-3802}}

\date{}

\maketitle

\begin{abstract}
\noindent
We study $C^0$ null hypersurfaces (horizons) in Lorentz-Finsler geometry. In Part I we prove that every generator of a future Cauchy horizon which is past imprisoned in a compact set is past complete. In particular, all the generators of a compactly generated future Cauchy horizon are past complete. No curvature condition is used and a $C^{1,1}$ metric suffices. The result follows from a deformation theorem: a past-incomplete lightlike geodesic imprisoned in a compact set can be pushed to the past along the flow of any future-directed timelike field, so as to obtain a timelike curve with the same past accumulation points. The proof is short also in the Lorentzian case. In Part II we extend to Finsler spacetimes our results on the regularity of horizons and our quantitative area theorem, including a version for the sections cut by the level sets of a $C^1$ function with timelike differential that holds for every pair of levels. Here the expansion depends non-linearly on the gradient of the graphing function through the inverse Legendre map. By using Part I we prove that under the null convergence condition every compactly generated Cauchy horizon is compact, totally geodesic, and as regular as the Legendre map: if the latter is $C^{k,\alpha}$, $3\le k<\infty$, $0\le\alpha<1$, so is the horizon, which is smooth (analytic) if the Finsler Lagrangian is. In the smooth case it admits a lightlike tangent field of constant surface gravity, with no need of the additional curvature condition used in previous work. Killing horizons, compact or not, are also totally geodesic, and under the null convergence condition their surface gravity is constant. The results on compact Cauchy horizons hold also under the weighted (Bakry-\'Emery) condition $\textrm{Ric}_N\ge0$, $N\in(-\infty,1)\cup[n,+\infty]$.
\end{abstract}

\setcounter{tocdepth}{1}
\makeatletter
\renewcommand*\l@part[2]{\addvspace{0.8em}{\bfseries\@dottedtocline{0}{0em}{1.8em}{#1}{#2}}}
\renewcommand*\l@section{\@dottedtocline{1}{0em}{1.8em}}
\makeatother
\newpage
\tableofcontents

\section{Introduction}

Regularity results on $C^0$ null hypersurfaces in Lorentzian geometry are by now well established. Achronal boundaries are often of this type so their study is of relevance in several causality arguments. They are also important in the PDE evolutionary problem of general relativity as the Cauchy horizon of a partial Cauchy hypersurface is of this form. In particular, it is interesting to study the geometry of compact Cauchy horizons.

It is well known that Cauchy horizons can be highly non-regular \cite{chrusciel98}, so we cannot really assume that the Cauchy horizon is $C^2$ as Hawking and Ellis did in the first study of the completeness of its generators \cite[Lemma 8.5.5]{hawking73}. This was the same regularity assumption that they used to prove the area theorem. As we showed in \cite{minguzzi14,minguzzi14d}, in the Lorentzian case the logic to be followed has to be inverted. First one proves the past completeness of the generators of compact future Cauchy horizons without regularity assumptions. Then one uses this fact, and an area theorem for horizons of low regularity, to prove that under the null convergence condition compact Cauchy horizons are totally geodesic hypersurfaces as regular as the metric.

It is natural to ask whether these developments find a generalization in Lorentz-Finsler geometry. In this work we give a positive answer by following the same logical order. In Part \ref{partI} we prove the completeness of the generators. In Part \ref{partII} we generalize the regularity results for horizons and the area theorem, and we use them, jointly with the results of Part \ref{partI}, to prove the regularity of compact Cauchy horizons.

We shall work with Finsler spacetimes as they probably provide the most natural mathematical framework for a modified gravitational theory. The use of Finsler geometry in relativistic physics has a long history \cite{horvath50,takano74,ishikawa81,asanov85,tavakol86}. It has been motivated by the study of anisotropic generalizations of special relativity \cite{goenner99,gibbons07}, of modified dispersion relations and violations of Lorentz symmetry \cite{girelli07,kostelecky11}, and of bi-metric theories \cite{skakala11}. Field equations for Finslerian gravity have been proposed by several authors \cite{rutz93,vacaru12,hohmann19}. For exact solutions and specific models see e.g.\ \cite{lammerzahl12,li14,fuster16}.

In a previous work we began the mathematical study of causality theory in Finsler spacetimes by establishing
the local length maximality of causal geodesics in Finsler geometry \cite{minguzzi13d}. This single  fact is probably the most relevant for building the edifice of causality theory. As argued in that work, together with the existence of convex neighborhoods it allows one to translate most results from Lorentzian causality theory word for word.
In fact, in subsequent works the generalization of the causal ladder and of all notable singularity theorems was presented \cite{minguzzi15}, see also \cite{aazami16} for Penrose's theorem.

For instance, the limit curve theorems and their proof translate to the Finslerian framework \cite[Prop.\ 6.1]{minguzzi15} and can also be obtained via a suitable trick from the limit curve theorem for the standard Lorentzian case \cite[Remark 2]{minguzzi14h}. Nowadays this result can also be seen as following from the general causality theory for closed and proper cone structures \cite{minguzzi17}. Some generalizations not mentioned in \cite{minguzzi15} might  thus follow from a specialization of the results  there presented  \cite{minguzzi17}. For other studies on the causality of cone structures see \cite{fathi12,bernard18,herrera25}, and for Fermat's principle in Finsler spacetimes see \cite{gallego12}.

{\em Results of Part \ref{partI}.} In order to state the results a few definitions will be helpful.
A past-inextendible causal curve $\eta\colon (c, d]\to M$, $-\infty\le c<d$, is {\em past imprisoned} in a compact set $K$ if $\eta((c,t])\subset K$ for some $t$. A past-inextendible geodesic is {\em past complete} if its affine parameter is unbounded from below, and {\em past incomplete} otherwise. Analogous definitions hold in the future case. A {\em partial Cauchy hypersurface} $S$ is an acausal edgeless (and hence closed) set \cite[Def.\ 3.35]{minguzzi18b}. Its future Cauchy horizon $H^+(S)$ is ruled by past-inextendible lightlike geodesics, called {\em generators}, and dually for $H^-(S)$, see Section \ref{compl}.

\begin{theorem} \label{cbqy2}
Let $(M,\mathscr{L})$ be a Finsler spacetime and let $S$ be a partial Cauchy hypersurface. Every generator of $H^+(S)$ which is past imprisoned in a compact set is past complete. Analogously, every generator of $H^-(S)$ which is future imprisoned in a compact set is future complete.
\end{theorem}

Here the compact set can depend on the generator. No differentiability assumption on the horizon and no curvature condition are required. A future Cauchy horizon \cite{hawking92} is said to be {\em compactly generated} if there is a compact set $K$ such that every generator extended in the past direction enters and remains within $K$. This happens, for instance, if the horizon is compact.

\begin{corollary} \label{cbqy}
All the generators of a compactly generated future Cauchy horizon are past complete, and all the generators of a compactly generated past Cauchy horizon are future complete. The same conclusions hold for any compactly generated connected component of the horizon.
\end{corollary}

The proof of these results is based on a deformation theorem for past-incomplete lightlike geodesics imprisoned in a compact set (Theorem \ref{npzs2}), which is of independent interest. The Lorentzian and the Finslerian cases are treated with the same short argument.

{\em Results of Part \ref{partII}.} The null convergence condition is the inequality $\textrm{Ric}(v)\ge0$ for every lightlike vector $v$. The main result is the following.

\begin{theorem} \label{mainint}
Let $(M,\mathscr{L})$ be a Finsler spacetime of dimension at least three which satisfies the null convergence condition. Suppose that the Legendre map is $C^{k,\alpha}$, with $3\le k<\infty$ and $0\le\alpha<1$. Let $S$ be a partial Cauchy hypersurface and let $H$ be a compactly generated connected component of $H^+(S)$ or $H^-(S)$. Then $H$ is a compact totally geodesic null hypersurface of class $C^{k,\alpha}$, and it is smooth (analytic) if $\mathscr{L}$ is smooth (analytic). If $\mathscr{L}$ is smooth then $H$ admits a smooth future-directed lightlike tangent field of constant surface gravity.
\end{theorem}

This is the Finslerian counterpart of the Lorentzian statement ``as regular as the metric'', as in the Lorentzian case the Legendre map is as regular as the metric. The theorem collects Theorems \ref{main} and \ref{sgn}, which are formulated for $H^-(S)$. The case of $H^+(S)$ follows by time duality. The proof uses Theorem \ref{cbqy2} and a quantitative area theorem for $C^0$ null hypersurfaces (Theorem \ref{at1}), of which we give also a version for the sections cut by the level sets of a time function (Theorem \ref{at3}, Corollary \ref{amon}).

Here it should be recalled that in Finsler geometry there are several inequivalent notions of totally geodesic hypersurface, see the comments and the references in \cite[Sect.\ 4]{minguzzi26d}, and \cite{bejancu00} for the geometry of pseudo-Finsler submanifolds. In this work we use that introduced by the author in \cite{minguzzi26d} for null hypersurfaces, see Definition \ref{tgdef}. In \cite{minguzzi26d} the constancy of the surface gravity was obtained under the additional equation $\chi_\alpha=0$, which implies the vanishing of the Ricci 1-form on the horizon. Here we show that this equation is not needed. Without it the Ricci 1-form does not vanish in general, not even on compact Cauchy horizons, but it is a derivative along the generators of the restriction to the horizon of the mean Landsberg tensor (Theorem \ref{ricj}), and this is sufficient. As a consequence, the zeroth law cannot be used to select the equation $\chi_\alpha=0$ among the possible equations of Finslerian gravity, contrary to what was suggested in \cite{minguzzi26d} (Section \ref{phys}).

We also show that Killing horizons, compact or not, are totally geodesic, and that under the null convergence condition they have constant surface gravity (Section \ref{kill}). Finally, we show that the argument for compact horizons extends to the weighted null convergence condition $\textrm{Ric}_N\ge0$ of \cite{lu19,lu20} (Section \ref{secw}). The mean Landsberg tensor is replaced by that of the weighted volume density (Proposition \ref{wric}). We also relate this case to the unweighted one by absorbing the weight into a modification of the Lagrangian which preserves the future causal cones \cite{minguzzi26nsplit}. In the weighted case the Ricci 1-form can be different from zero on compact Cauchy horizons even in Lorentzian spacetimes, provided the weight depends on the direction (Example \ref{exw}).

{\em Structure of the work.} In Section \ref{pres} we recall the elements of Lorentz-Finsler geometry that are used in both parts. Part \ref{partI} consists of Section \ref{defo}, devoted to the deformation theorem, and Section \ref{compl}, where we prove Theorem \ref{cbqy2}. It does not use Finsler connections, and it can be read independently of Part \ref{partII}. Part \ref{partII} starts with further preliminaries on connections, curvature and regularity (Section \ref{prel}). Horizons, their expansion and the area theorem are studied in Sections \ref{hor}-\ref{area5}, the non-negativity of the expansion and the regularity of the horizons with vanishing expansion in Sections \ref{posi} and \ref{secreg}. The results on compact Cauchy horizons and on Killing horizons are proved in Section \ref{cch}, and those for the weighted case in Section \ref{secw}. Each part begins with an introduction to its methods and to the previous literature.

{\em Conventions.} The manifold $M$ is smooth, connected, Hausdorff and paracompact.
The symbol of inclusion is reflexive, $X\subset X$. We use the same symbol, say $\gamma$, for a curve and its image. The reader is referred to \cite{minguzzi18b} for all the other conventions of causality theory adopted without mention in this work.

\section{Finsler spacetimes}  \label{pres}

We recall the notions of Lorentz-Finsler geometry that are used in both parts of this work. For more details the reader is referred to \cite{minguzzi13c,minguzzi15}. For general introductions to Finsler geometry see \cite{antonelli93,abate94,bao00,shen01,mo06,dahl06,szilasi14,minguzzi14c,ohta21}.

Let $n+1$ be the dimension of $M$. In Part \ref{partI} we assume $n\ge 1$ and in Part \ref{partII} $n\ge2$.\footnote{In Part \ref{partII} the symbol ``$n$'' will also be used to denote a lightlike vector field; we trust this will not cause confusion.} Let \( \{x^\mu\} \) be a local chart on \( M \) and \( \{ x^\mu,v^\nu\} \) the induced chart on \( TM \). A {\em Finsler Lagrangian} is a function \( \mathscr{L}\colon TM\backslash 0 \to \mathbb{R} \) which is positively homogeneous of degree two, \( \mathscr{L}(sv)=s^2 \mathscr{L}(v) \) for every \( s>0 \). The metric is its fiber Hessian,
\begin{equation}
g_{\mu \nu}(x,v)= \frac{\partial^2 \mathscr{L}}{\partial v^\mu \partial v^\nu},
\end{equation}
which we also denote with \( g_v \). Following Beem \cite{beem70}, we demand that $g_v$ be Lorentzian, i.e.\ of signature $(-,+,\ldots,+)$, for every $v\in TM\backslash0$ (see \cite{lammerzahl12} for a discussion of the definition of Finsler spacetime). The Lagrangian is not assumed to be reversible, namely $\mathscr{L}(-v)$ and $\mathscr{L}(v)$ can differ. We work with a Lagrangian defined on the whole slit bundle \( TM\backslash 0 \) because the theory of Finsler connections and that of convex neighborhoods \cite{minguzzi13d} have been developed on this space. A Lagrangian defined only on the future causal cone, and sufficiently regular at its boundary, can be extended to the slit tangent bundle so as to satisfy these conditions (see \cite{minguzzi14h} for a full discussion). The results of this work do not depend on the extension, since they involve only $\mathscr{L}$ and its derivatives on the future causal cone.

As for the regularity, in this section and in Part \ref{partI} we assume that $g_{\mu\nu}(x,v)$ is $C^{1,1}$ on $TM\backslash 0$ (in this work ``$C^{1,1}$'' and ``Lipschitz'' are understood locally). In the Lorentzian case this means that the spacetime metric is $C^{1,1}$. By homogeneity $\mathscr{L}(v)=\frac{1}{2} g_v(v,v)$, thus $\mathscr{L}$ and the 1-form
\[
\ell_v:=\frac{\p\mathscr{L}}{\p v^\mu}\,\dd x^\mu =g_v(v,\cdot)
\]
have at least the same regularity. The map $v\mapsto \ell_v$ is the {\em Legendre map}. We shall also write $\ell(v)$ for $\ell_v$. The Legendre map is positively homogeneous of degree one, and it does not vanish on $TM\backslash 0$ because $g_v$ is non-degenerate. The assumption is satisfied if the Legendre map is $C^{2,1}$, and in particular if $\mathscr{L}$ is smooth. The conditions used in Part \ref{partII} are discussed in Section \ref{prel}.

The connected components of the set $\{v\in T_xM\backslash 0\colon \mathscr{L}(v)<0\}$ are open convex cones \cite{minguzzi13c}.
A {\em Finsler spacetime} is a pair $(M,\mathscr{L})$ as above in which a continuous choice of one of these components, the {\em future timelike cone}, has been made at every point. The vectors in it are the {\em future-directed timelike} vectors, and the non-zero vectors in its boundary are the {\em future-directed lightlike} vectors. The vectors of either type are the {\em future-directed causal} vectors. So a Finsler spacetime is time oriented from the outset. There is no natural notion of past cone, unless the Lagrangian is reversible.

The geodesics are the stationary points of the functional $\int \mathscr{L}(\dot x)\,\dd t$. With this parametrization, called {\em affine}, they satisfy the Euler-Lagrange equation
\begin{equation} \label{ele}
\frac{\dd}{\dd t}\frac{\p\mathscr{L}}{\p v^\mu}(x,\dot x)=\frac{\p\mathscr{L}}{\p x^\mu}(x,\dot x) ,
\end{equation}
and $\mathscr{L}(\dot x)$ is constant. Under our assumptions the coefficients of the geodesic equation solved for $\ddot x$ are Lipschitz, and the local theory of convex neighborhoods and of maximizing geodesics holds \cite{minguzzi13d}. As a consequence, the standard results of causality theory hold as well \cite{minguzzi15,minguzzi17}. We shall say more on this in Section \ref{compl}.

The {\em time dual} of a statement on $(M,\mathscr{L})$ is obtained by applying the statement to the Lagrangian $\mathscr{L}^{\textrm{rev}}(v):=\mathscr{L}(-v)$, with the opposite of the future timelike cone of $\mathscr{L}$ as future timelike cone. The future-directed causal curves (affinely parametrized geodesics) of $\mathscr{L}^{\textrm{rev}}$ are those of $\mathscr{L}$ with the reversed parametrization. Notice that in general the opposite of a future-directed causal vector is not causal for $\mathscr{L}$.

\part{Completeness of the generators} \label{partI}

This part is devoted to the proof of Theorem \ref{cbqy2} and Corollary \ref{cbqy}. We first prove a theorem on the deformation of past-incomplete lightlike geodesics, and then we apply it to the generators of the horizon.

In the Lorentzian case Corollary \ref{cbqy} was proved in \cite[Thm.\ 1.1]{minguzzi14} by means of a variant of Theorem \ref{npzs2} \cite[Thm.\ 2.1]{minguzzi14}, in which the variation of the geodesic was obtained with the exponential map. This choice led to some technicalities.
Subsequently Krasnikov \cite{krasnikov14} gave a new and simpler proof, based on a previous result of his \cite{krasnikov14b} (see also \cite[Lemma 18, Prop.\ 19]{krasnikov18}), in which the variation is obtained with the flow of a timelike field. We use Krasnikov's flow and also his choice of the function $f$ \cite[Eq.\ (5)]{krasnikov14}. We show that the flow time tends to zero at the incomplete end of the geodesic, so the deformation preserves the whole set of past accumulation points.

The main novelty is in the way we estimate the causal character of the deformed curve. In Lorentz-Finsler geometry the metric $g_v$ depends on the direction $v$. A natural approach would be that of repeating the Lorentzian calculation by using a Finsler connection with the tangent to the geodesic as support vector. However, the accumulation set of an imprisoned geodesic can be quite irregular, and the geodesic can return to the same point, or accumulate on it, with different directions. So the tangents to the geodesic do not define in general a vector field on spacetime. We avoid this problem as follows. The lightlike vectors tangent to the geodesic, when suitably normalized, belong to a compact subset of the slit tangent bundle, and the Lagrangian of the deformed curve can be expressed through a function defined in a neighborhood of this compact subset, having the flow time among its arguments. A first order expansion in the flow time, with uniform remainder, is then all that is needed. No connection or curvature enters the argument, only the Euler-Lagrange equation for geodesics. As a result the proof is short also in the Lorentzian case, and the field $T$ can be any timelike vector field.

\section{The deformation theorem} \label{defo}

For a past-inextendible causal curve $\eta\colon (c, d]\to M$, $-\infty\le c<d$, we denote with $\Omega_p(\eta)$ the closed set of the accumulation points of $\eta$ in the past direction, that is,
\[
\Omega_p(\eta)=\bigcap_{t\in (c,d]} \overline{\eta((c,t])} .
\]
It does not depend on the (increasing) parametrization. The set $\Omega_p(\eta)$ is non-empty and compact if and only if $\eta$ is past imprisoned in some compact set \cite[Prop.\ 3.2]{minguzzi07f}. The deformation theorem is as follows.\footnote{In many examples of Lorentz-Finsler spaces the Lagrangian is not regular in some lightlike directions. Theorem \ref{npzs2} still holds provided the closure of the set of directions of $\gamma$ avoids them, that is, if $\mathscr{L}$ satisfies the above conditions in a neighborhood of the closure of the image of the curve $w$ introduced in Lemma \ref{xitr}. The proof is the same with this closure in place of the set $N_K$ introduced below.}

\begin{theorem} \label{npzs2}
Let $(M,\mathscr{L})$ be a Finsler spacetime and let $\gamma\colon(-a,0]\to M$, $0<a<\infty$, be an affinely parametrized future-directed lightlike geodesic which is past inextendible and past imprisoned in a compact set. Let $T$ be a smooth future-directed timelike vector field defined in a neighborhood of $\bar\gamma$ and let $\phi$ denote its flow.
There is a positive $C^1$ function $f\colon(-a,0]\to \mathbb{R}$, $\lim_{t\to -a} f=0$, such that for every sufficiently small constant $\epsilon>0$ the curve
\[
\sigma(t)=\phi_{-\epsilon f(t)}(\gamma(t))
\]
is future-directed, timelike, past inextendible, and such that $\Omega_p(\sigma)=\Omega_p(\gamma)$. If $\mathscr{L}$ is smooth then $f$ can be chosen smooth.
\end{theorem}

The next result is a consequence of the reverse Cauchy-Schwarz inequality \cite[Thm.\ 3]{minguzzi13c}. We include the short proof.

\begin{lemma} \label{lneg}
Let $v,T\in T_xM$ be future directed, $v$ lightlike and $T$ timelike. Then $\ell_v(T)<0$.
\end{lemma}

\begin{proof}
Let $C$ be the future timelike cone at $x$. It is open and convex, $v\in \bar C$, and so $v+\epsilon X\in C$ for every $X\in C$ and $\epsilon>0$. Thus $\mathscr{L}(v+\epsilon X)<0=\mathscr{L}(v)$, and taking the derivative at $\epsilon=0$, $\ell_v(X)\le0$ for every $X\in C$. If it were $\ell_v(T)=0$ then, as $C$ is a neighborhood of $T$, the linear function $\ell_v$ would have a local maximum at $T$, and hence it would vanish, a contradiction.
\end{proof}

In the rest of this section $\gamma\colon(-a,0]\to M$ and $T$ are as in Theorem \ref{npzs2}. Since $\gamma$ is past imprisoned in a compact set, its closure $K:=\bar\gamma$ is compact. Let $\phi_\tau$ be the flow of $T$ and let $\dd\phi_\tau$ be the induced flow on the tangent bundle. The generator of the latter is the {\em complete lift} of $T$,
\[
T^c=T^\mu\frac{\p}{\p x^\mu}+v^\nu\frac{\p T^\mu}{\p x^\nu}\frac{\p}{\p v^\mu} ,
\]
so that for $v\in TM\backslash 0$
\begin{equation} \label{clf}
(T^c\mathscr{L})(v)=\frac{\dd}{\dd \tau}\,\mathscr{L}\big(\dd\phi_\tau(v)\big)\Big\vert_{\tau=0} .
\end{equation}
The maps $\dd\phi_\tau$ are linear on the fibers, so $T^c\mathscr{L}$ is positively homogeneous of degree two.

Let us consider the set of the future-directed lightlike vectors over $K$ normalized with $T$
\[
N_K:=\{v\in TM\backslash 0\colon v \textrm{ is lightlike and future directed},\ \pi(v)\in K,\ \ell_v(T)=-1\} ,
\]
where $\pi\colon TM\to M$ is the projection. It is a compact subset of $TM\backslash 0$. Indeed, the set of the future-directed lightlike vectors over $K$ that have unit norm with respect to an auxiliary Riemannian metric is compact, and on it the continuous function $v\mapsto-\ell_v(T)$ is positive by Lemma \ref{lneg}, thus it has positive minimum and finite maximum. The set $N_K$ is the image of this compact set under the continuous map $v\mapsto v/(-\ell_v(T))$.

The next lemma controls the geodesic near the incomplete end.

\begin{lemma} \label{xitr}
Let us define on $(-a,0]$
\[
u:=-\frac{1}{\ell_{\dot\gamma}(T)}>0,\qquad w:=u\,\dot\gamma .
\]
Then $w(t)\in N_K$ for every $t$, the function $u$ is $C^1$, its derivative
\begin{equation} \label{udot}
\dot u=(T^c\mathscr{L})(w)
\end{equation}
is bounded, and $\lim_{t\to-a}u=0$.
\end{lemma}

\begin{proof}
The first statement is clear since $\ell_w(T)=u\,\ell_{\dot\gamma}(T)=-1$. By the Euler-Lagrange equation (\ref{ele})
\[
\frac{\dd}{\dd t}\,\ell_{\dot\gamma}(T)=\frac{\dd}{\dd t}\Big(\frac{\p\mathscr{L}}{\p v^\mu}\,T^\mu\Big)=\frac{\p\mathscr{L}}{\p x^\mu}\,T^\mu+\frac{\p\mathscr{L}}{\p v^\mu}\,\frac{\p T^\mu}{\p x^\nu}\,\dot\gamma^\nu=(T^c\mathscr{L})(\dot\gamma) .
\]
Thus $\dot u=u^2\,(T^c\mathscr{L})(\dot\gamma)=(T^c\mathscr{L})(w)$ by homogeneity. The function $T^c\mathscr{L}$ is continuous on $TM\backslash 0$ (over the domain of $T$), hence bounded on $N_K$. So $\dot u$ is bounded and, as $a$ is finite, $u$ has a finite limit $u_0\ge0$ for $t\to-a$. Suppose that $u_0>0$. Then $1/u$ is bounded, so $\dot\gamma=w/u$ has bounded norm with respect to a complete auxiliary Riemannian metric. This implies that $\gamma$ has finite length, and so that it has a past endpoint, in contradiction with its past inextendibility.
\end{proof}

\begin{proof}[Proof of Theorem \ref{npzs2}]
{\em Choice of $f$.} Let
\begin{equation} \label{fdef}
f(t):=\frac{u(t)}{2a+t}, \qquad q:=u\,\frac{\dot f}{f} .
\end{equation}
Since $a<2a+t\le 2a$, the function $f$ is positive, bounded, $C^1$, and by Lemma \ref{xitr} it converges to zero for $t\to-a$. Moreover,
\begin{equation} \label{qdef}
q=\dot u-\frac{u}{2a+t}=\dot u-f ,
\end{equation}
so $q$ is bounded. Let $B$ be a bound for $\vert q\vert$. If $\mathscr{L}$ is smooth then $\gamma$, $u$ and $f$ are smooth.

{\em The Lagrangian of the deformed curves.} For $r$ in a neighborhood of zero let
\[
\sigma_r(t):=\phi_{rf(t)}(\gamma(t)) .
\]
As the field $T$ is invariant under its own flow, $T\circ\phi_\tau=\dd\phi_\tau(T)$, we have
\[
\dot\sigma_r=\dd\phi_{rf}(\dot\gamma)+r\dot f\,T\circ\sigma_r=\dd\phi_{rf}\big(\dot\gamma+r\dot f\,T\big) .
\]
Multiplying by $u$ and using $u\dot f=fq$ we get $u\,\dot\sigma_r=\dd\phi_{rf}(w+rf\,q\,T)$, and by homogeneity
\begin{equation} \label{lfo}
u^2\mathscr{L}(\dot\sigma_r)=F(w,q,rf),\qquad F(v,b,\tau):=\mathscr{L}\big(\dd\phi_\tau(v+\tau b\,T)\big) .
\end{equation}

{\em Expansion in the flow time.}
By the compactness of $K$ and $N_K$ there is $\tau_0>0$ such that for $v\in N_K$, $\vert b\vert\le B$, $\vert\tau\vert\le\tau_0$, the flow $\phi_\tau$ is defined in a neighborhood of $K$ and the vector $v+\tau bT$ does not vanish. On this compact set of triples the function $F$ is defined, it is differentiable with respect to $\tau$, and since the first derivatives of $\mathscr{L}$ are Lipschitz there is a constant $A>0$ such that
\[
\vert \p_\tau F(v,b,\tau)-\p_\tau F(v,b,0)\vert\le A\vert\tau\vert
\]
(for smooth $\mathscr{L}$ one can take for $A$ the maximum of $\vert\p^2_\tau F\vert$). For $v\in N_K$ we have $F(v,b,0)=\mathscr{L}(v)=0$ and by (\ref{clf})
\[
\p_\tau F(v,b,0)=(T^c\mathscr{L})(v)+b\,\ell_v(T)=(T^c\mathscr{L})(v)-b .
\]
For $v=w(t)$ and $b=q(t)$ the right-hand side is, by (\ref{udot}) and (\ref{qdef}), $\dot u-q=f$. Hence for $\vert rf\vert\le\tau_0$
\begin{equation} \label{esti}
\big\vert u^2\mathscr{L}(\dot\sigma_r)-r f^2\big\vert\le \tfrac{1}{2}\,A\, r^2f^2 .
\end{equation}

{\em Conclusion.} Let $\epsilon>0$ be such that $\epsilon\sup f\le\tau_0$ and $\epsilon<2/A$. For every $r\in[-\epsilon,0)$ and every $t\in(-a,0]$ equation (\ref{esti}) gives
\[
u^2\mathscr{L}(\dot\sigma_{r})\le-\vert r\vert f^2\Big(1-\frac{A\vert r\vert}{2}\Big)<0 ,
\]
so $\sigma_r$ is timelike. It is also future directed. Indeed, fix $t$. The vectors $\dot\sigma_r(t)$, $r\in[-\epsilon,0]$, do not vanish, depend continuously on $r$, are timelike for $r<0$, and for $r=0$ we have the future-directed lightlike vector $\dot\gamma(t)$. Since $\ell_{\dot\gamma}\ne0$, near this vector the set $\mathscr{L}=0$ is a hypersurface and the set $\mathscr{L}<0$ lies on just one side of it, so all the timelike vectors sufficiently close to $\dot\gamma(t)$ are future directed. By continuity $\dot\sigma_r(t)$ is future directed for every $r\in[-\epsilon,0)$. This applies to $\sigma=\sigma_{-\epsilon}$.

If $\gamma(t_k)\to p$ for some sequence $t_k\to-a$, then $\sigma(t_k)=\phi_{-\epsilon f(t_k)}(\gamma(t_k))\to p$, since $f(t_k)\to0$. Conversely, if $\sigma(t_k)\to p$ then $\gamma(t_k)=\phi_{\epsilon f(t_k)}(\sigma(t_k))\to p$. This proves $\Omega_p(\sigma)=\Omega_p(\gamma)$. By the same argument a past endpoint of $\sigma$ would be a past endpoint of $\gamma$, so $\sigma$ is past inextendible.
\end{proof}

\begin{remark}[The choice of $f$]
The previous proof is based on the identity
\[
\p_\tau F(w,q,0)=f ,
\]
which means that the first order coefficient in the flow time is comparable with the flow time itself. This makes it possible to control the remainder uniformly in $t$. Setting $f=u k$ this identity reads $\dot k=-k^2$, whose positive solutions on $(-a,0]$ are $k=(c+t)^{-1}$ with $c\ge a$. The choice $c=2a$, or any other choice $c>a$, assures that $k$ is bounded, and hence that $f\to0$. This is the function used by Krasnikov \cite[Eqs.\ (5)-(6)]{krasnikov14}. In terms of the parameter $s$, $\dd s=\dd t/u$, the tangent vector is $w$ and, denoting with a prime the derivative with respect to $s$, $q=f'/f$. By Lemma \ref{xitr} there is a constant $C>0$ such that $u(t)\le C(t+a)$, hence $\int_{-a}^0\dd t/u=+\infty$, that is, $s\to-\infty$ for $t\to-a$.
\end{remark}

\begin{remark}[The Lorentzian case] \label{lcase}
In the Lorentzian case $\mathscr{L}(v)=\frac{1}{2} g(v,v)$ and $\ell_v=g(v,\cdot)$, so $N_K$ consists of the future-directed lightlike vectors $v$ over $K$ such that $g(v,T)=-1$. Moreover, $T^c\mathscr{L}(v)=\frac{1}{2}(L_Tg)(v,v)$, where $L_T$ is the Lie derivative, and
\[
\dot u=\tfrac{1}{2}\,(L_Tg)(w,w), \qquad F(v,b,\tau)=\tfrac12\,(\phi_\tau^*g)(v+\tau b\,T,v+\tau b\,T) .
\]
With these replacements the above proof can be read without any knowledge of Finsler geometry. The field $T$ need not be normalized.
\end{remark}

\begin{remark}[Regularity and assumptions on $T$]
The proof of Theorem \ref{npzs2} uses only the Lipschitzness of the first derivatives of $\mathscr{L}$, the Euler-Lagrange equation, and the non-vanishing of the Legendre map. The condition that $g_v$ be $C^{1,1}$ is used just in the causality theory needed in the next section.

The field $T$ is timelike for $\mathscr{L}$. In Finsler geometry this does not imply that it is timelike for the metrics $g_{\dot\gamma}$, and no condition of this type is needed. What matters is only the inequality $\ell_v(T)<0$ of Lemma \ref{lneg}. It must hold not only for the tangents to $\gamma$ but also for the limits of the normalized tangents $w(t)$, since this gives the compactness used in the proof. This is assured by the fact that the lemma applies to every future-directed lightlike vector over $K=\bar\gamma$.
\end{remark}

\begin{example} \label{mis}
On $M=(-\infty,1)\times S^1$, with coordinates $x$ and $z$, $z\sim z+1$, let us consider the Misner type metric and the vector field
\[
g=-2\,\dd x\,\dd z+2x\,\dd z^2,\qquad T=\p_x+\p_z .
\]
Since $g(T,T)=-2+2x<0$ we can take $T$ as future directed. The curve
\[
\gamma(t)=(0,\log(1+t)), \qquad t\in(-1,0],
\]
is an affinely parametrized future-directed lightlike geodesic which winds infinitely many times around the circle $x=0$, so $a=1$ and $\gamma$ is past inextendible, past incomplete, and imprisoned in a compact set. We have
\[
u=1+t,\qquad w=\p_z,\qquad f=\frac{1+t}{2+t},\qquad \sigma(t)=\big(-\epsilon f,\,\log(1+t)-\epsilon f\big),
\]
and
\[
\tfrac12\, g(\dot\sigma,\dot\sigma)=-\epsilon\,\Big(\frac{1}{1+t}-\frac{\epsilon}{(2+t)^2}\Big)\frac{1+t}{(2+t)^2}\Big(1-\frac{\epsilon}{2+t}\Big) ,
\]
which is negative for $0<\epsilon<1$. The curve $\sigma$ is contained in the region $x<0$, where the circles $x=\textrm{const}$ are timelike, and it accumulates on the circle $x=0$. Since the future-directed causal vectors satisfy $\dd z\ge0$ and $\dd x\ge x\,\dd z$, the function $x$ is increasing over the causal curves of the region $x>0$, which cannot be left in the future direction by crossing $x=0$. Hence, for $0<c<1$, the set $S=\{x=c\}$ is a partial Cauchy hypersurface, and $H^-(S)$ is the circle $x=0$. According to Theorem \ref{cbqy2} its generator is future complete, and in fact $\gamma$ extends to the affine domain $(-1,+\infty)$. This example shows that the generators of a compact past Cauchy horizon can be past incomplete.
\end{example}

\section{Completeness of the generators} \label{compl}

We recall that for a partial Cauchy hypersurface $S$ the future domain of dependence $D^+(S)$ is the set of points $p$ such that every past-inextendible continuous causal curve ending at $p$ intersects $S$, and that $H^+(S)=\overline{D^+(S)}\backslash I^-(D^+(S))$, see \cite[Def.\ 2.17]{minguzzi17}. We shall use the following facts:
\begin{itemize}
\item[(i)] $H^+(S)$ is closed and $H^+(S)\cap S=\emptyset$,
\item[(ii)] every point of $H^+(S)$ is the future endpoint of a past-inextendible lightlike geodesic contained in $H^+(S)$.
\end{itemize}
The curves in (ii), and their extensions inside $H^+(S)$, are the {\em generators} of the horizon. These facts are well known in the Lorentzian case, see e.g.\ \cite[Eq.\ (3.6), Cor.\ 3.25]{minguzzi18b}, and they extend to the Finslerian case \cite[Remark 6.6]{minguzzi15}. In fact, they hold in the more general framework of cone structures. Under our regularity assumptions the future causal cones of a Finsler spacetime define a locally Lipschitz proper cone structure, whose lightlike geodesics, there defined through a local achronality property, are precisely the unparametrized lightlike geodesics of $\mathscr{L}$ \cite[Thm.\ 6]{minguzzi13d} \cite[Sect.\ 3.7]{minguzzi17}. Moreover, the set $S$, being acausal and edgeless, is a closed topological hypersurface (the proof is as in the Lorentzian case \cite[Thm.\ 2.147]{minguzzi18b}). Now, $H^+(S)$ is closed by definition, and $H^+(S)\cap S=\emptyset$ by \cite[Thm.\ 2.34]{minguzzi17}, which proves (i). By \cite[Thm.\ 2.32]{minguzzi17} every point of $H^+(S)$ is the future endpoint of a lightlike geodesic contained in $H^+(S)$, which is either past inextendible or starts from a point of $S$. The latter possibility is excluded by (i), which proves (ii).

\begin{proof}[Proof of Theorem \ref{cbqy2}]
The second statement is the time dual of the first one, so we need only to consider $H^+(S)$. Let $p$ be a point of a generator which is past imprisoned in a compact set, and let $\gamma$ be the portion of the generator that ends at $p$. It is past inextendible, and we parametrize it affinely in such a way that $\gamma(0)=p$.
Suppose, by contradiction, that $\gamma$ is not past complete, so that its domain is $(-a,0]$ for some $0<a<\infty$.

The set $\bar\gamma$ is compact and contained in the closed set $H^+(S)$, thus $\bar \gamma\cap S=\emptyset$. As $S$ is closed we can find an open neighborhood
$U\supset \bar \gamma$ such that $\bar{U}\cap S=\emptyset$. Let $T$ be a smooth future-directed timelike vector field on $M$ (it exists because the future timelike cones are convex), and let $f$ be the function of Theorem \ref{npzs2}. As $f$ is bounded and $\bar\gamma$ is compact, for sufficiently small $\epsilon>0$ we have $\phi_\tau(\gamma(t))\in U$ for every $t\in(-a,0]$ and $\tau\in[-\epsilon f(t),0]$. Hence, if $\epsilon$ is small enough, the curve $\sigma$ of Theorem \ref{npzs2} is a past-inextendible future-directed timelike curve contained in $U$. Its future endpoint $z:=\sigma(0)=\phi_{-\epsilon f(0)}(p)$ is connected to $p$ by an integral curve of $T$ contained in $U$, thus $p$ belongs to $I^+(z,U)$, the chronological future of $z$ in the spacetime $U$, which is an open set.

Since $p\in H^+(S)\subset\overline{D^+(S)}$ there is a point $p'\in D^+(S)\cap I^+(z,U)$. By joining $\sigma$ with a timelike curve contained in $U$ which connects $z$ to $p'$, we obtain a past-inextendible causal curve which ends at $p'$ and does not intersect $S$, in contradiction with $p'\in D^+(S)$.
\end{proof}

\begin{proof}[Proof of Corollary \ref{cbqy}]
It is immediate from Theorem \ref{cbqy2}, as all the generators are imprisoned in a compact set.
\end{proof}

\part{Area theorem and regularity of horizons} \label{partII}

In this part we study $C^0$ null hypersurfaces in Finsler spacetimes. The final aim is the proof of Theorem \ref{mainint}, but most results hold for general horizons.

Our starting point is the generalization obtained in \cite[Prop.\ 6.13]{minguzzi15} of the regularity results for horizons. These are based on sufficient regularity of the exponential map and of the light cone on the tangent space to prove the semi-convexity (or the lower-$C^2$ property) for horizons. Again these properties follow from the existence of convex neighborhoods as in the usual Lorentzian theory provided the Lagrangian is $C^2$ in the velocity space including at the light cone, a property which holds since we adopt Beem's definition of Finsler spacetime. Smooth lightlike hypersurfaces in cone structures have been studied in \cite{pendas22}, with applications to achronal boundaries, while in \cite{dehkordi25} Finslerian structures have been used to describe the horizons of stationary black holes.

Less trivial generalizations are those of statements that involve in their proofs some PDE arguments, as there the transition to Finsler geometry implies a departure from linearity. Of this nature is the result on the regularity of compact Cauchy horizons under the null convergence condition \cite{larsson14,minguzzi14d}, which we generalize in this part.

Let us describe the main new difficulty and how it is overcome. In Lorentzian geometry, if a horizon is locally the graph $x^0=h(x)$, its semitangent is obtained from the conormal $\dd h-\dd x^0$ by raising the index with the metric. As a result, the expansion is a divergence of a vector field affine in $\nabla h$, and the equation $\theta=0$ is a quasi-linear elliptic equation whose coefficients have the regularity of the metric \cite{minguzzi14d}. In the Lorentz-Finsler case the conormal is a null covector and the semitangent is its image under the inverse Legendre map. The expansion is still the divergence of a vector field, $\theta\propto\p_i[\rho\,\p\mathscr{H}/\p p_i(x,h,\nabla h)]$, where $\mathscr{H}$ is the co-Lagrangian, but this field is non-linear in $\nabla h$, and $\nabla h$ is constrained to belong to the eikonal set $\{\mathscr{H}=0\}$, the boundary of a strictly convex body. Strict convexity of this body and positivity of the Hessian of $\mathscr{H}$ in the directions tangent to its boundary replace the linear algebra of the Lorentzian proof. They give the sign of the singular part of the expansion, and hence the area theorem. Moreover, combined with the eikonal equation satisfied by $h$, they turn $\theta=0$ into a uniformly elliptic equation. The cylinder neighborhood strategy of \cite{minguzzi14d} goes through unchanged. Accordingly, the regularity of the horizon is governed by the Legendre map rather than by the metric (the two coincide in the Lorentzian case): if the Legendre map is $C^{k,\alpha}$, $3\le k<\infty$, $0\le\alpha<1$, the horizon is $C^{k,\alpha}$, while it is smooth or analytic when $\mathscr{L}$ is.

We also give the version of the area theorem in which the sections are cut by the level sets of a time function (Theorem \ref{at3}, Corollary \ref{amon}). In \cite{minguzzi14d} it was stated for almost every level. Here, for $C^1$ functions with timelike differential, the inequality holds for every pair of levels, and the boundary terms, calculated from the past of the sections, are classical areas for every level outside a countable set. They are classical areas for every level whenever the singular set of the horizon meets the sections in null sets, as in the setting of \cite{minguzzi26g,minguzzi26f}.

The compactness of compactly generated Cauchy horizons is obtained with a new argument, based on the fact that the flow of the generators does not decrease the volume (Proposition \ref{comp}), which clarifies a step of the proof given in \cite{minguzzi14d} for the Lorentzian case.

In Part \ref{partI} we considered mostly future Cauchy horizons, whose generators are past complete. Here, following \cite{minguzzi14d}, we formulate the results for past horizons, such as $H^-(S)$, whose generators are future inextendible. By time duality this is not a restriction.

\section{Connections, curvature and regularity} \label{prel}
We adopt the notations and conventions of \cite{minguzzi15,minguzzi26d}, to which we refer the reader for more details and for the proofs of the statements recalled in this section. In the first paragraphs the reader can assume that $\mathscr{L}\colon TM\backslash 0 \to \mathbb{R}$ is smooth. In Sections \ref{srf}, \ref{scl} and \ref{secreg} we shall discuss in detail weaker regularity conditions on $\mathscr{L}$ which still ensure the validity of the main results. The tensor $C_{\alpha\beta\gamma}:=\frac{1}{2}\frac{\p}{\p v^\gamma}g_{\alpha\beta}$ is the {\em Cartan torsion}.

{\em Spray and non-linear connection.} The geodesic equation (\ref{ele}) can be rewritten \( \ddot x^\alpha+2G^\alpha(x,\dot x)=0 \), where the coefficients of the {\em spray}
\begin{equation} \label{axo}
2 {G}^\alpha(x,v)= g^{\alpha\delta}\Big( \frac{\partial^2\mathscr{L} }{\partial x^\gamma \partial v^\delta} \,v^\gamma -\frac{\partial\mathscr{L} }{\partial x^\delta } \Big)
\end{equation}
are positively homogeneous of degree two in $v$. Let \( E=TM\backslash 0 \). A {\em non-linear connection} is a splitting \( TE=VE\oplus HE \) of the tangent space of $E$ into vertical and horizontal bundles \cite{modugno91,michor08}. We shall only consider that determined by the spray. Its coefficients are \( N^\mu_\alpha=G^\mu_\alpha:=\partial G^\mu/\partial v^\alpha \), and the horizontal space is spanned by the vectors
\[
\frac{\delta}{\delta x^\mu}=\frac{\partial}{\partial x^\mu}-N^\nu_\mu(x,v) \frac{\partial}{\partial v^\nu}.
\]
The curvature of the non-linear connection measures the non-holonomicity of the horizontal distribution:
\begin{equation} \label{nsp}
\left[ \frac{\delta}{\delta x^\alpha}, \frac{\delta}{\delta x^\beta}\right]= -R^\mu_{\alpha \beta} \frac{\partial}{\partial v^\mu}, \qquad R^\mu_{\alpha \beta}=\frac{\delta N^\mu_\beta}{\delta x^\alpha}-\frac{\delta N^\mu_\alpha}{\delta x^\beta}.
\end{equation}
It is a map $R^N\colon E \to TM\otimes  \Lambda^2 T^*M$, where $N$ stands for {\em non-linear}. We shall also write it $R^N_v$ to stress that it depends on the vector $v$. The index $N$ is dropped when we consider the components.

The covariant derivative for the non-linear connection of a section \( s\colon U\to E \), \( U\subset M \), and the {\em flipped or dynamical derivative}\footnote{Sometimes improperly called itself covariant derivative \cite{shen01}.} are, respectively,
\[
 D_{\xi} s^\alpha=\Big(\frac{\partial s^\alpha}{\partial x^\mu} +N^\alpha_\mu\big(x, s(x)\big) \Big)\xi^\mu , \qquad
{\tilde{D}_{\xi}} s^\alpha=\frac{\partial s^\alpha}{\partial x^\mu} \, \xi^\mu+N^\alpha_\mu(x, \xi) s^\mu .
\]
The former is non-linear in $s$, the latter in the derivative vector \( \xi \). If \( X,Y\colon M\to TM \) are vector fields then
\begin{equation} \label{kkq}
{\tilde D_{X}} Y- D_Y X=[X,Y].
\end{equation}
A geodesic is a curve \( x(t) \) satisfying \( D_{\dot x} \dot{x}=0 \), or equivalently \( {\tilde D_{\dot x}} \dot x=0 \). A field $u$ is {\em pregeodesic} if $D_uu=fu$ for some function $f$. As the map \( X\mapsto \tilde{D}_u X \) is linear, \( \tilde{D}_u \) extends to one-forms and tensors in the usual way, and for every pregeodesic field $u$
\begin{equation} \label{aao}
\tilde{D}_u g_u=0.
\end{equation}

{\em Linear Finsler connections.} They will be needed only in a few proofs, so, following the philosophy of \cite{minguzzi15}, our statements involve just the non-linear connection. A {\em linear Finsler connection} \( \nabla \) is a linear connection for the vertical bundle \( VE\to E \) \cite{minguzzi14c}. The Berwald, Cartan, Chern-Rund and Hashiguchi connections are of this type, and they are all compatible with the above non-linear connection. We denote with \( \nabla^H_X \) the covariant derivative in the direction of the horizontal vector $X^\mu\delta/\delta x^\mu$. Its coefficients \( H^\alpha_{\mu \nu}(x,v) \) satisfy \( N^\alpha_\nu=H^\alpha_{\mu \nu}v^\mu \). They are \( G^\alpha_{\mu \nu}:=\partial G^\alpha_\mu /\partial v^\nu\) for the Berwald connection, and
\begin{equation} \label{sog}
\Gamma_{\beta \gamma}^{\alpha}:=\frac{1}{2} g^{\alpha \sigma} \Big( \frac{\delta}{\delta x^\beta} \,g_{\sigma \gamma}+\frac{\delta}{\delta x^\gamma} \, g_{\sigma \beta}-\frac{\delta}{\delta x^\sigma}\, g_{\beta \gamma}\Big)
\end{equation}
for the Chern-Rund and Cartan connections, for both of which \( \nabla^H g=0 \). The difference
\begin{equation} \label{lan}
L_{\beta \gamma}^{\alpha}=G_{\beta \gamma}^{\alpha}-\Gamma_{\beta \gamma}^{\alpha}
\end{equation}
is the {\em Landsberg tensor}. The tensor \( L_{\alpha \beta \gamma}:=g_{\alpha \mu} L^{\mu}_{\beta \gamma} \) is symmetric and satisfies \( L_{\alpha \beta \gamma}(x,v) v^\gamma=0 \). For each of these connections the horizontal-horizontal curvature $R^{HH}$ is related to that of the non-linear connection by $R^{HH} {}^\alpha_{\ \beta \mu \nu} v^\beta=R^\alpha_{\mu \nu}$ \cite[Eq.\ (67)]{minguzzi14c}.

When using \( \nabla^H \) one must specify at which point of \( TM \) the expression is evaluated; this point is called the {\em support vector}. If $X$ is a field on $M$, then at the support vector \( u \) we have \( \nabla^H_u X=\tilde D_u X \), while at the support vector \( X \) we have \( \nabla^H_u X=D_u X \).

{\em Curvature.} Following Bao, Chern and Shen \cite{bao00,shen01} we introduce the endomorphism of $TM$
\begin{equation} \label{hhn}
R_v(X):=R^N_v(X, v), \qquad (\textrm{in components} \ R^\alpha_{\ \beta}(x,v)= R^\alpha_{\beta \mu}(x,v) v^\mu).
\end{equation}
We define the {\em Ricci 1-form} at support vector $v$ as\footnote{It is a bit unfortunate, but we denote the Ricci 1-form and Ricci scalar similarly, $\textrm{Ric}_v$ and $\textrm{Ric}(v)$, respectively.}
\begin{equation}
\textrm{Ric}_v(Y):=\textrm{tr}(X\mapsto R^N_v(X, Y)), \qquad (\textrm{in components} \ (\textrm{Ric}_v)_\alpha= R^\mu_{ \mu \alpha}),
\end{equation}
and the {\em Ricci scalar} as $\textrm{Ric}(v):=\textrm{tr}\, R_v =\textrm{Ric}_v(v)$. All these objects depend only on the non-linear connection.

\begin{proposition}[\cite{minguzzi15}] \label{xll}
For every \( X,Y\in T_pM \)
\begin{align*}
R_v(v)&=0, & g_v(v, R^N_v(X,Y))&=0,\\
g_v(v, R_v(X))&=0, & g_v(X, R_v(Y))&=g_v(Y, R_v(X)).
\end{align*}
\end{proposition}

The tensor \( R_v \) is related to the non-commutativity of the covariant and flipped derivatives.

\begin{theorem}[\cite{minguzzi15}] \label{tiu}
Let \( u \) and \( X \) be fields on \( M \), and suppose \( u \) is  pregeodesic, \( D_uu=f u \). Then
\begin{equation} \label{com}
D_X \tilde{D}_u u-\tilde{D}_u D_X u-D_{[X,u]} u=R_u(X),
\end{equation}
where the first term is understood as $D_X(fu):=\p_Xf\,u+f D_X u$ (for $f>0$ this is an identity by the homogeneity of the non-linear connection).
\end{theorem}

In particular, if \( x(t,s) \) is a variation of geodesics \( x(\cdot, s) \), then the Jacobi field \( J(t)=\partial_s x(t,0) \) satisfies \cite{minguzzi15} \cite[Lemma 6.1.1]{shen01}
\begin{equation} \label{cmo}
{\tilde D_{\dot x}}\,\,{\tilde D_{\dot x}} J+ R_{\dot{x}} (J)=0,
\end{equation}
as it follows from (\ref{kkq}) and (\ref{com}) using \( [J,\dot{x}]=0 \) and \( D_{\dot{x}}\dot{x}=0 \).

\subsection{Regularity of functions on $TM\backslash 0$} \label{srf}

In the previous Section we introduced several geometric objects. In this section we study their regularity. Let us start by considering a function $f: TM\backslash 0\to \mathbb{R}$. In order to determine its regularity property we need to keep in mind that in a coordinate change $x'{}^\alpha=x'^\alpha(x)$, $v'^{\alpha}=J^\alpha{}_\beta(x) v^\beta$ where the Jacobian is $J^\alpha{}_\beta=\p x'{}^\alpha/\p x^\beta$ and the derivatives transform as follows
\begin{align*}
\frac{\p}{\p x^\alpha}&=J^\beta{}_\alpha \frac{\p}{\p x'{}^\beta}+ (\frac{\p}{\p x^\alpha} J^\gamma{}_\beta) v^\beta \frac{\p}{\p v'{}^\gamma} , \\
\frac{\p}{\p v^\alpha}&= J^\beta{}_\alpha \frac{\p}{\p v'{}^\beta} .
\end{align*}
Observe that the charts belong to a smooth atlas thus the Jacobian is smooth.
The regularity condition must be independent of the coordinate chart. The first equation in display shows that, for instance, the statement ``$\p_{x'} f$ is continuous'' is insufficient to ensure  ``$\p_{x} f$ is continuous'', however the statement ``$\p_{x'} f$ and $\p_{v'} f$  are continuous'' is  sufficient to ensure ``$\p_{x} f$ and $\p_{v} f$  are continuous''. We now introduce a general regularity condition which is well defined as independent of the chart.

\begin{figure}[ht]
\centering
\includegraphics[width=12cm]{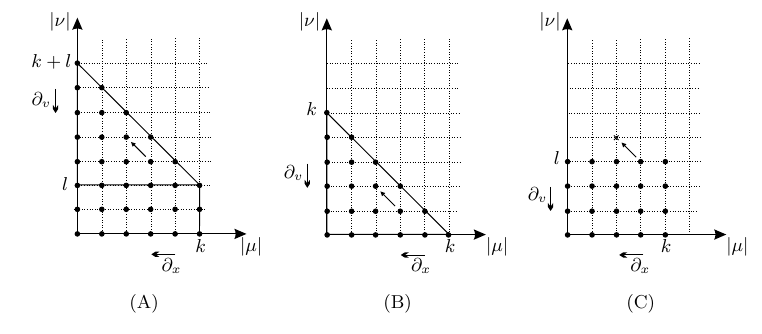}
\caption{The domain $D$ of pairs $(\vert \mu\vert,\vert \nu\vert)$ of partial derivatives with $\alpha$-H\"older regularity. The domain is independent of the chart if it has the shape as in $(A)$ (here depicted for $(k,l)=(5,3)$). The triangular case (B), $l=0$, corresponds to standard $C^{k,\alpha}$ regularity on $TM\backslash 0$. Separate regularity notions in $x$ and $v$ correspond to the rectangular domain as in (C) but this possibility is not chart independent. Derivation with respect to $x$ moves the figure to the left, that with respect to $v$ moves it down. Columns or rows are removed in the process.}\label{mcp}
\end{figure}

In what follows  $\partial_x^{\mu} \partial_v^{\nu} f$ is a placeholder for a derivative of the form
\[
(\p_{x^0})^{\mu_0}\ldots (\p_{x^n})^{\mu_n} (\p_{v^0})^{\nu_0}\ldots (\p_{v^n})^{\nu_n} f
\]
and for any other expression obtained from it commuting the derivatives there appearing. Here  $\mu=(\mu_0,\ldots, \mu_n)$,  is a multi-index and 
$\vert \mu \vert=\mu_0+\mu_1+\ldots+\mu_n$ is its order.
Consider the statement that for a given $\alpha\in [0,1]$ and pair of orders of multi-indices $(\vert \mu\vert,\vert \nu \vert)$,     $\p^\mu_x \p_v^\nu f$ belongs to $C^{0,\alpha}$ for any pair of multi-indices of the given orders. The first equation in display shows that this statement is chart independent  if we have also  that $\p^{\tilde \mu}_x \p_v^{\tilde\nu} f$ belongs to  $C^{0,\alpha}$ for any multi-indices such that  $(\vert \tilde \mu\vert,\vert \tilde\nu \vert)=(\vert \mu\vert-1,\vert \nu \vert+1)$. The argument can now be repeated concluding that, if we plot on the space $\mathbb{N}_0^2$  a prescribed set $D$ of pairs $(\vert \mu\vert,\vert \nu\vert)$ for which all the corresponding derivatives are required to be $C^{0,\alpha}$, a sufficient condition for this requirement to be independent of the chart, is that  $D$ is invariant under the diagonal movement $(\vert \mu\vert,\vert \nu \vert)\to (\vert \mu\vert-1,\vert \nu \vert+1)$ also depicted in Figure \ref{mcp} by a diagonal arrow. We demand that $D$ be also invariant under  $(\vert \mu\vert,\vert \nu \vert)\to (\vert \mu\vert-1,\vert \nu \vert)$
 and $(\vert \mu\vert,\vert \nu \vert)\to (\vert \mu\vert,\vert \nu \vert-1)$, namely that with every derivative also those of lower order that precede it be $C^{0,\alpha}$.

This means that if $D$ has rectangular trapezium shape as in Figure \ref{mcp} (A) determined by non-negative integers $k$ and $l$ then the property of function $f$ is independent of the coordinate chart. This leads to the following definition introduced in \cite{minguzzi26b}

\begin{definition}[$C^{(k,l), \alpha}_{\textrm{loc}}$-regular functions]
    Let $M$ be a smooth manifold and let $k,l \in \mathbb{N}_0 \cup \{+\infty\}$, $\alpha \in [0,1]$.
    A function $f: TM\backslash 0 \to \mathbb{R}$ is called $C^{(k,l), \alpha}_{\textrm{loc}}$-\emph{regular} if, in any bundle chart, for its coordinate representation $f(x,v)$ the partial derivatives $\partial_x^{\mu} \partial_v^{\nu} f$ exist and are locally $\alpha$-H\"older continuous for all multi-indices $\mu,\nu$ with $|\mu|\leq k$, $|\nu| \leq k + l - |\mu|$.
    We write $C^{(k,l), \alpha}_{\textrm{loc}}$ for the space of $C^{(k,l), \alpha}_{\textrm{loc}}$-regular functions.
\end{definition}

For simplicity, we omit ``loc'' in what follows.
For $\alpha=0$ we might omit it, writing: $C^{(k,l), 0}=C^{(k,l)}$.

\begin{remark}
Some observations are in order
\begin{itemize}
\item[(i)] $C^{(k,l), \alpha}$ is contained in $C^{(k',l'), \alpha'}$ for $\alpha \ge \alpha'$, $k\ge k'$, $k+l\ge k'+ l'$.
\item[(ii)] The product of a function in  $C^{(k,l), \alpha}$   and a function in $C^{(k',l'), \alpha'}$ has a regularity associated to the intersection $D\cap D'$ which has still trapezoidal shape, that is, the product belongs to
    \[
    C^{(\min(k,k'),\min(k+l,k'+l')-\min(k,k')), \min(\alpha,\alpha')}.
    \]
\item[(iii)] For $l=0$ we recover the standard regularity classes:  $C^{(k,0), \alpha}=C^{k, \alpha}$. This corresponds to the triangular shape in Figure  \ref{mcp} (B).
\item[(iv)] The condition of being jointly   $C^{k,\alpha}$-regular in $x$ and $C^{l,\alpha}$-regular in $v$ for $l<+\infty$ is chart dependent, so not well posed. It corresponds to the rectangular shape in Figure  \ref{mcp} (C) which is not invariant under the displayed diagonal movement. Nevertheless, by comparing the sets $D$ it is immediate that if a function is jointly $C^{k,\alpha}$-regular in $x$ and $C^{k+l,\alpha}$-regular in $v$ in one chart (that is, all the derivatives $\p^\mu_x\p^\nu_v f$ with $\vert\mu\vert\le k$, $\vert\nu\vert\le k+l$ exist and are $C^{0,\alpha}$) then it is $C^{(k,l), \alpha}$ (which is chart independent), and if a function is $C^{(k,l), \alpha}$-regular then it is jointly $C^{k,\alpha}$-regular in $x$ and $C^{l,\alpha}$-regular in $v$  in every chart.

    For $l=+\infty$ we have that  $C^{(k,+\infty), \alpha}$ is equivalent to joint smoothness in $v$ and $C^{k,\alpha}$-regularity in $x$.
\item[(v)]    If $f\in  C^{(k,l), \alpha}$ then $\p_{x^\sigma} f\in C^{(k-1,l), \alpha}$, and more generally, $\p^\gamma_x f\in C^{(k-\vert \gamma\vert,l),\alpha}$. That is, differentiating with respect to $x$ moves to the left the domain $D$ in Figure  \ref{mcp} (A) returning again a rectangular trapezium shape by cancelling the first column on the left.
\item[(vi)]     If $f\in  C^{(k,l), \alpha}$ then $\p_{v^\sigma} f\in C^{(k,l-1), \alpha}$, for $l\ge 1$, and  $\p_{v^\sigma} f\in C^{(k-1,0), \alpha}$, for $l=0$. More generally,  $\p^\gamma_v f\in C^{(k-\max(\vert\gamma\vert-l,0), \max(l-\vert \gamma\vert,0)),\alpha}$. That is differentiating with respect to $v$ moves down the domain $D$ in Figure  \ref{mcp} (A) by cancelling the row at the bottom. Once the shape has become a triangle as in (B) it remains so in any successive derivatives.
\item[(vii)] In the context of (pseudo-)Finsler geometry one can take advantage of positive homogeneity to express regularity of a function by means of other functions  obtained under sufficient vertical differentiation. Indeed, after $l$ vertical differentiations (for $l<+\infty$) we get the triangular shape, as outlined in (vi), and hence, by (iii),  the standard regularity notion. Positive homogeneity is then used to recover the original function from the differentiated one. We shall meet examples of this idea in what follows (e.g.\ Prop.\ \ref{mmkt}).
\end{itemize}
\end{remark}

\begin{remark}
The geometric objects introduced in the previous section are not just functions. Still, their regularity can be defined as the regularity of their coordinate components. It is true that these functions get altered under the coordinate change but this happens in a controlled way.

For instance, for Finsler tensors such as the metric, the transformation involves the Jacobian
\[
g'_{\mu \nu}= g_{\alpha \beta} \frac{\p x^\alpha}{\p  x'{}^\mu} \frac{\p x^\beta}{\p  x'{}^\nu}  .
\]
Since the Jacobian is smooth its presence is really irrelevant and the previous definition of regularity applies.

Similarly,  the coordinate change for the spray is as follows
\[
G'{}^\alpha= \frac{\p  x'{}^\alpha}{\p x^\beta } \, G^\beta-\frac{1}{2}\frac{\p^2  x'{}^\alpha}{\p x^\beta \p x^\gamma} \frac{\p x^\gamma}{\p  x'{}^\delta }  \frac{\p x^\beta}{\p x'{}^\mu } \, v'{}^\delta v'{}^\mu
 \]
which besides the Jacobian involves an additional term. Still it is smooth so its  presence is again  irrelevant and the previous definition of regularity applies to the spray.

Analogous considerations apply to the coefficients $N^\alpha_\beta$ of the non-linear connection whose coordinate transformation  is the same as the vertical derivative of the spray, or to any linear Finsler connection, e.g.\ $\Gamma^\alpha_{\mu \nu}$, whose coordinate transformation  is the same as the vertical derivative of the non-linear coefficients. In conclusion,  we can safely  describe the regularity of the geometrical objects of pseudo-Finsler geometry through  the regularity classes $C^{(k,l), \alpha}$.
\end{remark}

In the following examples we summarize the regularities of the various geometrical objects in specific cases. The regularity of the spray is deduced from Eq.\ (\ref{axo}) and we shall be mostly interested in it. The regularity of the non-linear curvature is deduced from Eq.\ (\ref{nsp}). By Legendre map we mean the 1-form over $TM\backslash 0$, $\frac{\p \mathscr{L}}{\p v^\alpha} \dd x^\alpha$, which for given $x$ can be seen as a map sending $T_xM\backslash 0$ to $T^*_xM\backslash 0$.

\begin{example}
Suppose $\mathscr{L}\in C^{(k,l), \alpha}$, with $k\ge2$, $l\ge 2$. The geometrical objects have the following regularity.
\begin{center}
\renewcommand{\arraystretch}{1.25}
\begin{tabular}{lll}
\hline
Object & $l\ge 3$ & $l=2$ \\
\hline
Legendre map $\frac{\p \mathscr{L}}{\p v^\alpha}$ & \multicolumn{2}{l}{$C^{(k,l-1), \alpha}$} \\
metric $g_{\mu\nu}$ & \multicolumn{2}{l}{$C^{(k,l-2), \alpha}$} \\
$\frac{\delta}{\delta x^\sigma} g_{\mu\nu}$ & \multicolumn{2}{l}{$C^{(k-1,l-2), \alpha}$} \\
Cartan torsion $C_{\alpha\beta \gamma}$ & $C^{(k,l-3), \alpha}$ & $C^{(k-1,0), \alpha}$ \\
spray $G^\alpha$ & \multicolumn{2}{l}{$C^{(k-1,l-1), \alpha}$} \\
non-linear connection $N^\alpha{}_\beta$ & \multicolumn{2}{l}{$C^{(k-1,l-2), \alpha}$} \\
non-linear curvature $R^\alpha{}_{\beta \gamma}$ & $C^{(k-2,l-3), \alpha}$ & $C^{(k-2,0), \alpha}$ \\
Berwald connection $G^\alpha_{\beta\gamma}$ & $C^{(k-1,l-3), \alpha}$ & $C^{(k-2,0), \alpha}$ \\
Chern-Rund connection $\Gamma^\alpha_{\beta\gamma}$ & \multicolumn{2}{l}{$C^{(k-1,l-2), \alpha}$} \\
\hline
\end{tabular}
\end{center}
The regularity of the curvature endomorphism and Ricci scalar coincide with that of the non-linear curvature. The regularity of the Landsberg  tensor is the same as that of the Berwald connection.
\end{example}

\begin{example} \label{eclr}
Suppose $\mathscr{L}\in C^{(k,1), \alpha}$, with $k\ge 3$ (for smaller $k$ the lines of the table for which the orders are non-negative still hold). The geometrical objects have the following regularity.
\begin{center}
\renewcommand{\arraystretch}{1.25}
\begin{tabular}{ll}
\hline
Object & Regularity \\
\hline
Legendre map $\frac{\p \mathscr{L}}{\p v^\alpha}$ & $C^{(k,0), \alpha}$ \\
metric $g_{\mu\nu}$ & $C^{(k-1,0), \alpha}$ \\
$\frac{\delta}{\delta x^\sigma} g_{\mu\nu}$ & $C^{(k-2,0), \alpha}$ \\
Cartan torsion $C_{\alpha\beta \gamma}$ & $C^{(k-2,0), \alpha}$ \\
spray $G^\alpha$ & $C^{(k-1,0), \alpha}$ \\
non-linear connection $N^\alpha{}_\beta$ & $C^{(k-2,0), \alpha}$ \\
non-linear curvature $R^\alpha{}_{\beta \gamma}$ & $C^{(k-3,0), \alpha}$ \\
Berwald connection $G^\alpha_{\beta\gamma}$ & $C^{(k-3,0), \alpha}$ \\
Chern-Rund connection $\Gamma^\alpha_{\beta\gamma}$ & $C^{(k-2,0), \alpha}$ \\
\hline
\end{tabular}
\end{center}
The regularity of the curvature endomorphism and Ricci scalar coincide with that of the non-linear curvature. The regularity of the Landsberg  tensor is the same as that of the Berwald connection.
\end{example}
From Example \ref{eclr} we get

\begin{proposition} \label{mmkt} The Legendre map is $C^{k,\alpha}$ iff $\mathscr{L}\in C^{(k,1), \alpha}$. In this case, for $k\ge1$, the spray is  $C^{k-1,\alpha}$. Suppose that $k\ge2$, or that $k=\alpha=1$. Let $p\in M$, let $U$ be a convex neighborhood of $p$, and let $V\subset T_pM$ be such that $V=\exp_p^{-1}U$. Let $N_p\subset T_pM$ be the future light cone at $p$, then the local image of the light cone $\exp_p: N_p\cap V\to U$ is, away from $p$, a
$C^{k-1,\alpha}$ hypersurface.  In particular:

If the Legendre map is $C^{1,1}$, equivalently  $\mathscr{L}\in C^{(1,1), 1}$, then the spray and the local image of the light cone are $C^{0,1}$.

 If the Legendre map is $C^{2,1}$, equivalently  $\mathscr{L}\in C^{(2,1), 1}$, then the spray and the local image of the light cone are $C^{1,1}$.

 If the Legendre map is $C^{3}$, equivalently  $\mathscr{L}\in C^{(3,1)}$, then the spray and the local image of the light cone are $C^{2}$.
\end{proposition}

\begin{proof}
We need  to prove the equivalence. The direction from $\mathscr{L}$ to the Legendre map is clear. For  the converse, suppose $\frac{\p \mathscr{L}}{\p v^\alpha}  \in  C^{k, \alpha}$, $k\ge 0$, which reads $\frac{\p \mathscr{L}}{\p v^\alpha}  \in  C^{(k,0), \alpha}$. The $D$ diagram of $\frac{\p \mathscr{L}}{\p v^\alpha}$ is obtained from that of $\mathscr{L}$ translating in the vertical direction, but for the row with no vertical derivatives. This row is recovered from Euler's identity $2\mathscr{L}=v^\alpha\frac{\p \mathscr{L}}{\p v^\alpha}$, thus  $\mathscr{L}\in C^{(k,1), \alpha}$.

Observe that $\mathscr{L}\vert_{T_pM}$ is $C^{k+1,\alpha}$, thus its 0 level set is a $C^{k+1,\alpha}$ hypersurface of $T_pM\backslash 0$ (note that $\p\mathscr{L}/\p v^\alpha=g_{\alpha \beta}(x(p),v) v^\beta$ does not vanish on it because $g$ is non-degenerate). Since, by ODE theory and its results on parameter dependence, the exponential map has the same regularity of the spray, namely $C^{k-1,\alpha}$, and so has its inverse in a convex neighborhood \cite{minguzzi13d}, the image of the light cone is the composition of a $C^{k+1,\alpha}$ function with a $C^{k-1,\alpha}$ function, hence $C^{k-1,\alpha}$.
\end{proof}

\begin{remark}
In Lorentzian geometry $\mathscr{L}=\frac{1}{2} g_{\mu \nu}(x) v^\mu v^\nu$, namely $l=+\infty$. Thus the Legendre map is $C^{k,\alpha}$ iff so is $\mathscr{L}$ iff so is the metric.  So, for instance, with a $C^3$ metric we obtain a local $C^2$  image of the light cone. This was the minimal regularity condition requested in \cite{minguzzi14d} as we required a $C^2$ spray. Actually, as we shall see, already in the Lorentz-Finsler case we can obtain most results on the regularity of horizons with a $C^{1,1}$ spray, thus, in a Lorentzian framework, a $C^{2,1}$ metric would be enough.
\end{remark}

\subsection{Regular null hypersurfaces} \label{ral}


In Lorentz-Finsler geometry a $C^1$  hypersurface $H$ is null if for every $p\in H$ there is a future-directed lightlike vector $n\in T_p H$ such that $\textrm{ker} g_{n}(n,\cdot)= T_pH$. The  vector $n$ is unique up to positive  rescaling due to the assumed regularity of the light cone, see \cite{minguzzi13c} for more on the Legendre map.

We recall the following generalization \cite{minguzzi15} of a standard result in Lorentzian geometry \cite{kupeli87,galloway00} which follows from the existence of convex neighborhoods and the local length maximization of lightlike geodesics \cite{minguzzi13d}.

\begin{theorem} \label{ppp}
Every $C^2$  hypersurface $H$ is null if and only if it is locally achronal and ruled by null geodesics.
\end{theorem}
The last terminology means that from every point of $H$ there passes a lightlike geodesic contained in $H$. These geodesics are also called {\em generators}.

It can  be shown  \cite{minguzzi15} that any $C^2$  null hypersurface $H$ (with boundary) can be enlarged to a hypersurface $H'$ by extending  the null generators in the future and past directions. The hypersurface will remain null as long as it remains $C^2$.

\subsection{Null Weingarten map, totally geodesic null hypersurfaces and $\chi_\alpha$} \label{stg}

We recall from \cite{minguzzi15,minguzzi26d} the objects needed in the last sections. Let $H$ be a $C^2$ null hypersurface and $n$ a $C^1$ future-directed lightlike tangent field, so that $D_nn=\tilde D_nn=\kappa n$ for a function $\kappa$ (surface gravity). Let $V=TH/\!\sim$, where $X\sim Y$ iff $Y-X\propto n$, and denote by $\bar X$ the class of $X$. On $V$ we have the positive definite metric $h(\bar X,\bar Y):=g_n(X,Y)$ and the endomorphisms
\[
b(\bar X):=\overline{D_Xn},\qquad \bar R(\bar X):=\overline{R_n(X)},\qquad \bar C:=\bar R-\tfrac{1}{n-1}(\textrm{tr}\,\bar R)\,\textrm{Id},
\]
all self-adjoint with respect to $h$, with $\textrm{tr}\,\bar R=\textrm{Ric}(n)$. With $'$ denoting the derivative induced by $\tilde D_n$, along each generator \cite{minguzzi15}
\be \label{ricc}
b'=-\bar R-b^2+\kappa b,\qquad h'=0 .
\ee
Setting $\theta:=\textrm{tr}\, b$, $\bar\sigma:=b-\frac{1}{n-1}\theta\,\textrm{Id}$, $\sigma^2:=\textrm{tr}\,\bar\sigma^2$,
\begin{align}
\theta'&=-\textrm{Ric}(n)-\sigma^2-\tfrac{1}{n-1}\theta^2+\kappa\theta, \label{ray}\\
\bar\sigma'&=-\bar C-\Big(\bar\sigma^2-\tfrac{1}{n-1}\textrm{tr}\,\bar\sigma^2\,\textrm{Id}\Big)-\tfrac{2}{n-1}\theta\bar\sigma+\kappa\bar\sigma . \label{shear}
\end{align}
Equation (\ref{ray}) is the Raychaudhuri equation (see \cite{stavrinos18} for timelike congruences in Finsler-Randers spacetimes).
The null convergence condition is: $\textrm{Ric}(v)\ge0$ for every future-directed lightlike $v$.

\begin{proposition}[{\cite[Prop.\ 4.1]{minguzzi26d}}] \label{tgeq}
Let $H$ be a $C^2$ null hypersurface and $n$ a lightlike tangent field. The following conditions are equivalent and independent of $n$:
\begin{itemize}
\item[(i)] $b=0$;
\item[(ii)] $\mathcal{L}_n\hat g=0$, where $\hat g=g_n|_{TH\times TH}$;
\item[(iii)] $\mathcal{L}_nh=0$;
\item[(iv)] there is a 1-form $\omega\colon H\to T^*H$ such that $D_Xn=\omega(X)\,n$ for every $X\in TH$;
\item[(v)] for some (equivalently every) extension of $n$ to a neighborhood of $H$, $\nabla^{g_n}_XY\in TH$ for every $X\in T_pH$, $p\in H$, and every field $Y\colon H\to TH$.
\end{itemize}
If they hold then $\bar R=0$ on $H$; in particular $\textrm{Ric}(n)=0$ and $\bar C=0$.
\end{proposition}

\begin{definition}[{\cite[Def.\ 4.2]{minguzzi26d}}] \label{tgdef}
A $C^2$ null hypersurface is {\em totally geodesic} if the equivalent conditions of Proposition \ref{tgeq} hold.
\end{definition}

As stressed in \cite{minguzzi26d}, we do not claim that this is equivalent to the property that geodesics starting tangent to $H$ remain in $H$; it is equivalent to $H$ being totally geodesic in the Lorentzian manifold $(U,g_n)$ for any extension of $n$. In the totally geodesic case $\kappa=\omega(n)$, and under $n\to e^fn$ we have $\omega\to\omega+\dd f$, $\kappa\to e^f(\kappa+\p_nf)$. Moreover \cite[Thm.\ 4.3]{minguzzi26d}, for $X,Y\in TH$,
\be \label{dom}
R^N_n(X,Y)=\dd\omega(X,Y)\,n,\qquad \textrm{Ric}_n(Y)=\dd\omega(n,Y).
\ee

Let $N^\alpha_\beta$ be the non-linear connection of the spray and $R^\alpha_{\ \beta\gamma}$ its curvature. Following \cite[Prop.\ 4.7]{minguzzi26d} we set
\be \label{chi}
\chi_\alpha(x,v):=-\frac{1}{2}\,\Big(\frac{\p}{\p v^\gamma}R^\gamma_{\ \alpha\nu}(x,v)\Big)\,v^\nu,
\ee
and by the contracted Bianchi identities
\be \label{chib}
-2\chi_\alpha=\frac{\p}{\p v^\alpha}\textrm{Ric}(v)-2(\textrm{Ric}_v)_\alpha ,
\ee
so that the equation $\chi_\alpha=0$ is equivalent to $\frac{\p}{\p v^\alpha}\textrm{Ric}(v)=2(\textrm{Ric}_v)_\alpha$, and in the pseudo-Finsler case also to $\frac{1}{2}\frac{\p^2}{\p v^\alpha\p v^\beta}\textrm{Ric}(v)=R^{HH}_{\textrm{Ber}}{}^\mu_{\ \alpha\mu\beta}$ (it holds, for instance, if the mean Cartan torsion vanishes). In Lorentzian geometry $\chi_\alpha\equiv 0$. Its role is the following \cite[Thm.\ 4.9]{minguzzi26d}:

\begin{theorem} \label{chith}
Suppose that $(M,\mathscr{L})$ satisfies the null convergence condition and $\chi_\alpha=0$. Let $H$ be a null hypersurface with $\textrm{Ric}(n)=0$ (e.g.\ totally geodesic). Then $\textrm{Ric}_n|_{TH}=0$, equivalently, if $H$ is totally geodesic, $i_n\dd\omega=0$.
\end{theorem}

Following \cite[Sect.\ 5]{minguzzi26d} we say that $H$ satisfies $(\star)$ if it is a smooth connected totally geodesic null hypersurface with $\textrm{Ric}_n|_{TH}=0$. Under $(\star)$, by \cite[Thm.\ 4.13, 4.14]{minguzzi26d} the Lorentzian results on compact totally geodesic null hypersurfaces expressed through $g_n$, $h$, $n$, $\omega$, $\kappa$ and the affine parametrization of the generators pass to the Finslerian case; in particular \cite[Cor.\ 5.8]{minguzzi26d}: if $H$ is compact there is a smooth future-directed lightlike tangent field $n$ with constant surface gravity, $\kappa=0$ iff $H$ is degenerate.

\subsection{The co-Lagrangian and null conormals} \label{scl}

Since $g_v$ is non-degenerate, the Legendre map $\ell\colon TM\backslash 0\to T^*M\backslash 0$, $\ell(v)=g_v(v,\cdot)$, introduced in Section \ref{pres}, is a local diffeomorphism, positively homogeneous of degree one, and on the cone of causal vectors it is a diffeomorphism onto its image \cite{minguzzi13c}. We denote by
\be
\mathscr{H}(x,p):=\mathscr{L}(x,\ell^{-1}(x,p))
\ee
the {\em co-Lagrangian} (Legendre dual of $\mathscr{L}$), defined at least on a conic neighborhood of the image of the future causal cone. It is positively homogeneous of degree two and the inverse Legendre map is $p\mapsto \p \mathscr{H}/\p p_\mu$. Moreover, the Hessian $g^{\mu\nu}(x,p):=\p^2\mathscr{H}/\p p_\mu\p p_\nu$ is the inverse of $g_w$, $w=\ell^{-1}(p)$:
\be \label{hes}
g^{\mu\nu}(x,p)= (g_w^{-1})^{\mu \nu}, \qquad w^\mu=\frac{\p \mathscr{H}}{\p p_\mu}(x,p)=g^{\mu\nu}(x,p)p_\nu .
\ee
In particular $\mathscr{H}(x,\ell(v))=\mathscr{L}(x,v)$, so $v$ is lightlike iff $\mathscr{H}(x,\ell(v))=0$. If $\mathscr{L}\in C^{(k,1),\alpha}$ then the Legendre map is $C^{k,\alpha}$ (Prop.\ \ref{mmkt}) and so is its inverse, namely $\p\mathscr{H}/\p p$. The regularity actually needed is counted in Lemma \ref{count} and Remark \ref{finreg}. Semi-convexity of horizons needs $\ell\in C^{2,1}$ and, once this is known, the area theorem needs $\ell\in C^2$. The elliptic regularity argument needs $\ell\in C^{2,1}$, after which the horizon is as regular as $\ell$ (Theorem \ref{reg}). Non-negativity of the expansion needs $\ell=(\p\mathscr{H}/\p p)^{-1}\in C^3$, i.e.\ $\mathscr{L}\in C^{(3,1)}$. So the threshold of the whole argument is $\mathscr{L}\in C^{(3,1)}$, the analogue of the $C^3$ metric of \cite{minguzzi14d}. We do not claim that it is optimal: Remark \ref{finreg} indicates where it might be lowered. To keep the presentation readable, we assume $\mathscr{L}$ smooth in the intermediate statements where regularity is not explicitly discussed. The arguments of Sections \ref{hor}-\ref{posi} require only $\mathscr{L}\in C^{(3,1)}$. The results on surface gravity, which rely on smooth Lorentzian results, assume smoothness explicitly.

If $H$ is a $C^1$ null hypersurface with lightlike normal $n$ then $\ell(n)$ annihilates $TH$, so the conormal of $H$ is the Legendre image of $n$ and is a {\em null covector}: $\mathscr{H}(x,\ell(n))=0$. This simple fact is the main source of non-linearity in what follows: in Lorentzian geometry $n$ depends linearly on the conormal, in Lorentz-Finsler geometry it depends on it through the non-linear map $\p \mathscr{H}/\p p$.

\section{Horizons} \label{hor}

\subsection{Definition, cylinders and semi-convexity}

We adopt verbatim the definition of $C^0$ future null hypersurface ({\em past horizon}) of \cite[Def.\ 1]{minguzzi14d}: a locally achronal topological hypersurface $H$ such that for every $p\in H$ and every neighborhood $U\ni p$ in which $H$ is achronal there is $q\in J^+(p,U)\cap H$, $q\ne p$. Using convex neighborhoods and the local maximization property of lightlike geodesics \cite{minguzzi13d} one gets, exactly as in the Lorentzian case, that $H$ is ruled by lightlike geodesic segments (generators) that cannot be extended in the past direction while remaining in $H$ only at past endpoints. A {\em semitangent} of $H$ at $p$ is a future-directed lightlike vector at $p$ which is tangent to a generator passing through $p$ or starting at $p$.

Let $V$ be a smooth future-directed $\mathscr{L}$-timelike vector field. As in \cite[Sect.\ 2.2]{minguzzi14d}, every $p\in H$ has a {\em cylinder} neighborhood $C\simeq (-\epsilon,\epsilon)\times B$, with coordinates $(x^0,x)=(x^0,x^1,\dots,x^n)$, $V=\p_0$, and spacelike slices $x^0=\textrm{const}$, in which $H\cap C$ is the graph $x^0=h(x)$ of a Lipschitz function $h\colon B\to \mathbb{R}$. The flow of $V$ projects $H$ onto a smooth $n$-manifold $\tilde H$ and the charts $x$ provide a smooth atlas on $H$ (depending on $V$, but nothing below will).

\begin{proposition} \label{scx}
The graphing function $h$ is locally semi-convex (lower-$C^2$).
\end{proposition}

\begin{proof}
This is \cite[Prop.\ 6.13]{minguzzi15}. The argument of \cite[Prop.\ 4]{minguzzi14d} uses only (a) the fact that $H$ is locally the boundary of the causal future of the past light cones of points on the generators (obtained by following backwards the future-directed lightlike geodesics that end at the point), i.e.\ $H$ admits at each point a local lower support hypersurface given by a past light cone, that is, by the image of a cone under the exponential map of the reverse spray \cite{minguzzi13d}, and (b) uniform $C^2$ bounds on these support hypersurfaces. Both follow from the existence of convex neighborhoods for $C^{1,1}$ sprays \cite{minguzzi13d} and from Prop.\ \ref{mmkt}. Uniformity of the $C^{1,1}$ constants is what is actually needed, so the $C^{1,1}$ regularity of the local image of the light cone, granted by $\mathscr{L}\in C^{(2,1),1}$, suffices.
\end{proof}

\subsection{Semitangents and the subdifferential}

In the cylinder let $P:=\dd h-\dd x^0=(-1,\p_1h,\dots,\p_nh)$. Let
\begin{align*}
E_{(x,z)}&:=\{\xi\in \mathbb{R}^n\colon (-1,\xi) \textrm{ is a causal covector at } (z,x)\},\\
\Sigma_{(x,z)}&:=\p E_{(x,z)}\subset\{\xi\colon \mathscr{H}((z,x),(-1,\xi))= 0\},
\end{align*}
where by ``causal covector'' we mean an element of the image under $\ell$ of the closed future causal cone (these covectors are negative on $V$, consistently with $p_0=-1$). Thus $\Sigma_{(x,z)}$ is the set of those $\xi$ for which $(-1,\xi)$ is the Legendre image of a future-directed lightlike vector. We write $\hat{\mathscr{H}}(x,z,\xi):=\mathscr{H}((z,x),(-1,\xi))$ and $\mathscr{H}^\mu(x,z,\xi):=\frac{\p\mathscr{H}}{\p p_\mu}((z,x),(-1,\xi))$, so that $\mathscr{H}^i=\frac{\p\hat{\mathscr{H}}}{\p\xi_i}$.

\begin{lemma} \label{nfo}
Let $x$ be a differentiability point of $h$ and let $n$ be the semitangent at $p=(h(x),x)$, normalized by $a:=-g_n(n,V)>0$. Then $\ell(n)=aP$, $\mathscr{H}(p,P)=0$, i.e.\ $\nabla h(x)\in \Sigma_{(x,h(x))}$, and
\be \label{nvec}
n^\mu= a\, \frac{\p \mathscr{H}}{\p p_\mu}\big((h(x),x),P\big),\qquad \tilde n^i=a\, \mathscr{H}^i(x,h,\nabla h),
\ee
where $\mathscr{H}^i:=\p\mathscr{H}/\p p_i$ and $\tilde n$ is the projection of $n$ to $\tilde H$.
\end{lemma}

\begin{proof}
$\ell(n)$ annihilates $T_pH=\ker \dd(x^0-h)$, so $\ell(n)=cP$; evaluating on $V=\p_0$ gives $g_n(n,V)=cP_0=-c$, i.e.\ $c=a$. Inverting the Legendre map with its positive homogeneity gives the formula. In the Lorentzian case it reduces to \cite[Eq.\ (16)]{minguzzi14d}, $\tilde n^i=-g(n,V)[g^{ij}\p_jh-g^{i0}]$.
\end{proof}

\begin{lemma}[Strict convexity of the eikonal set] \label{eik}
$E_{(x,z)}$ is a compact strictly convex set with $C^2$ boundary $\Sigma_{(x,z)}$, depending continuously (in $C^2$) on $(x,z)$. Moreover, for $\xi\in \Sigma_{(x,z)}$ and $\zeta\in \mathbb{R}^n\backslash 0$ with $\zeta_i\mathscr{H}^i=0$ (i.e.\ $\zeta$ tangent to $\Sigma$),
\be \label{tpos}
\frac{\p^2 \hat{\mathscr{H}}}{\p \xi_i\p\xi_j}\, \zeta_i\zeta_j>0 .
\ee
\end{lemma}

\begin{proof}
The set of causal covectors at a point is a closed convex cone (it is the polar of the causal cone, which is convex \cite{minguzzi13c}), so $E$ is convex as a section of it by the affine hyperplane $p_0=-1$; it is compact because $V$ is timelike, so $-p(V)$ has a positive minimum on the causal covectors which are unitary with respect to an auxiliary Euclidean metric. For (\ref{tpos}) let $w=\ell^{-1}(P)$, $\hat \zeta:=(0,\zeta)\in T^*_pM$. By (\ref{hes}) the left-hand side is $g_w^{-1}(\hat\zeta,\hat\zeta)$. The condition $\zeta_i\mathscr{H}^i=0$ means $\hat\zeta(w)=0$. Covectors annihilating a $g_w$-lightlike vector are $g_w^{-1}$-spacelike or proportional to $g_w(w,\cdot)\propto P$. The latter is excluded since $\hat\zeta_0=0\ne P_0$. Hence (\ref{tpos}). Since $\p_\xi \hat{\mathscr{H}}\ne 0$ on $\Sigma$ (its components are the spatial components of $w$, and $w\not\propto \p_0$ because $\p_0$ is timelike), (\ref{tpos}) says that $\Sigma$ has positive definite second fundamental form, i.e.\ $E$ is strictly (indeed uniformly) convex.
\end{proof}

\begin{remark}
In the Lorentzian case $\p^2\hat{\mathscr{H}}/\p\xi_i\p\xi_j=g^{ij}$ is positive definite on all of $\mathbb{R}^n$ because the covectors $\zeta_i\dd x^i$ annihilate the timelike vector $\p_0$, and so are spacelike. In the Finslerian case positivity holds in general only on the tangent space of $\Sigma$: the vector $\p_0$ being $\mathscr{L}$-timelike need not be $g_w$-timelike for lightlike $w$. For this reason, in Section \ref{secreg} the ellipticity of the equation $\theta=0$ is obtained only by making use of the eikonal equation.
\end{remark}

\begin{proposition} \label{sdif}
Let $\partial h(x)$ be the (Clarke = Fr\'echet, by semi-convexity) subdifferential and $\partial^* h(x)$ the set of reachable gradients. Then $\partial^*h(x)\subset \Sigma_{(x,h(x))}$ and $\xi\in \partial^*h(x)$ iff $a\,\mathscr{H}^\mu(x,h(x),\xi)\p_\mu$ is a semitangent at $(h(x),x)$ (for a suitable $a>0$). Moreover $\partial h(x)=\textrm{conv}\, \partial^* h(x)$ and every reachable gradient is an extreme point of $\partial h(x)$.
\end{proposition}

\begin{proof}
The proof of \cite[Prop.\ 5, Prop.\ 7]{minguzzi14d} goes through using Lemma \ref{nfo} in place of \cite[Eq.\ (15)]{minguzzi14d}, the limit curve theorem and the closure of the light cone. The last statement follows from the strict convexity of $E$, since all reachable gradients lie on $\p E$.
\end{proof}

We now go through \cite[Sects.\ 2.3, 2.4]{minguzzi14d} and record what changes. In the Lorentzian case the normalized semitangents $n$, $g(n,V)=-1$, and the vectors $v=\nabla h$ are related by the affine bijection $\beta\colon v\mapsto n$, $-\dd x^0+v\cdot\dd x=g(\cdot,n)$. In the Finslerian case this is replaced by $-\dd x^0+v\cdot\dd x=\ell(n)/a$, $a=-g_n(n,V)$ (Lemma \ref{nfo}). This relation is affine in the covector but not in $n$. Accordingly we let $\Lambda(x)\subset\Sigma_{(x,h(x))}$ be the set of $v$ such that $\ell^{-1}(-\dd x^0+v\cdot\dd x)$ is a semitangent at $(h(x),x)$. It is compact by the limit curve theorem.
\begin{itemize}
\item \cite[Prop.\ 5]{minguzzi14d}: $\p h(x)=\textrm{conv}\,\Lambda(x)$. The proof goes through. At a differentiability point the tangent hyperplane contains a semitangent $n$, cannot be timelike by achronality, hence is the unique lightlike hyperplane containing $n$, namely $\ker\ell(n)$ (the cone is $C^1$ and strictly convex). The limit argument uses the continuity of $\ell$. The converse uses the past light cone of a point $q$ on the generator as a $C^{1,1}$ lower support, as in Prop.\ \ref{scx}.
\item \cite[Prop.\ 6]{minguzzi14d} must be modified. $\dim\p h(x)$ equals the dimension of the affine hull of the normalized Legendre images $\ell(n)/a$ of the semitangents, not of the semitangents themselves. Since both the section of the light cone and $\Sigma$ are strictly convex spheres, a set of $m\le3$ points of either is affinely independent. Hence ``$\dim\p h(x)\ge1$'' and ``$\dim\p h(x)\ge2$'' mean ``at least two'' and ``at least three'' generators, in particular $\tilde\Sigma_1\backslash\tilde\Sigma_2$ is the set of points on exactly two generators. For $k\ge2$, however, the exact strata $\{\dim\p h=k\}$ defined through the semitangents and through their Legendre images differ in general, since $\ell$ need not map coplanar null directions to coplanar covectors. We always define $\tilde\Sigma_k:=\{x\colon\dim\p h(x)\ge k\}$, i.e.\ through the Legendre images.
\item \cite[Thm.\ 6]{minguzzi14d} concerns semi-convex functions and holds verbatim. With the previous item it gives \cite[Thm.\ 7]{minguzzi14d}: $H$ is differentiable exactly at the points on one generator ($\ell$ is injective); $H$ is $C^1$ on the differentiability set with its induced topology; $\tilde\Sigma_n$ is countable, and it contains the points from which every future lightlike half-geodesic lies in $H$; $\tilde\Sigma_k$ is countably $C^2$ $(n-k)$-rectifiable \cite{alberti94}.
\item \cite[Thm.\ 8, Cor.\ 1]{minguzzi14d}: if $H$ has no endpoints on an open set, it is $C^{1,1}_{loc}$ there. On such a set $H$ is also a future horizon, and the semi-concavity of $h$ follows as in Prop.\ \ref{scx}, now using as upper supports the {\em future} light cones of points on the generators to the past. No past cone is involved, and $\ell\in C^{2,1}$ suffices. \cite[Remarks 4, 5]{minguzzi14d} are statements on graphing functions and hold verbatim.
\item \cite[Prop.\ 7]{minguzzi14d}: $\p^*h(x)=\Lambda(x)$, and it is the set of extreme points of $\p h(x)$. The first part has the same proof. For the second, the Lorentzian proof integrates semitangents and uses linearity of $\beta$. Here one uses instead that a non-trivial average of points of $\Sigma$ lies in the interior of the strictly convex set $E$, hence not in $\Sigma\supset\p^* h(x)$ (Lemma \ref{eik}, Prop.\ \ref{sdif}).
\item \cite[Thm.\ 9]{minguzzi14d} (propagation of singularities). We call the closed convex cone generated by the Legendre images of the semitangents the subdifferential of the horizon. It lies in the cone of causal covectors, and $\beta$ is replaced by the affine bijection $v\mapsto-\dd x^0+v\cdot\dd x$ onto its section $\{p_0=-1\}$. The hypothesis of (a) becomes ``$p$ belongs to at least two generators, and not every future lightlike direction at $p$ is a semitangent''. The latter condition is equivalent to $\Lambda(x)\ne\Sigma$, and to $\p h(x)\ne E$. Indeed, the extreme rays of the causal cone are exactly the lightlike ones, by strict convexity. Under this hypothesis $\p h(x)$ is a convex set which contains more than one point and differs from $E$, so it has a boundary point in the interior of $E$, hence not in $\p^*h(x)\subset\Sigma$, and \cite[Thm.\ 4.2.2]{cannarsa04} applies as in the Lorentzian proof. For (b), if $1\le\dim\p h(x)\le n-1$, every relative interior point of $\p h(x)$ is a non-extreme point, hence not in $\p^*h(x)$, and \cite[Thm.\ 4.3.2]{cannarsa04} applies. The ellipsoid used in the Lorentzian proof is replaced by the strictly convex sphere $\Sigma$.
\end{itemize}
So the only changes are the replacement of the semitangents by their Legendre images in \cite[Prop.\ 6, Thm.\ 9]{minguzzi14d}, the strict convexity argument in \cite[Prop.\ 7]{minguzzi14d}, and the use of future light cones only in \cite[Thm.\ 8]{minguzzi14d}.

\section{The expansion of a $C^0$ null hypersurface}

\subsection{The $C^2$ case: a pseudo-Riemannian reduction}

Let $H$ be $C^2$ and $n$ a $C^1$ future-directed lightlike tangent field, extended to a $C^1$ field (still denoted $n$) on a neighborhood $U$ of $H$; no lightlike or pregeodesic condition is needed for the extension. Let $\hat g:=n^*g$, $\hat g_{\mu\nu}(x)=g_{\mu\nu}(x,n(x))$, a $C^1$ Lorentzian metric on $U$.

\begin{proposition} \label{red}
$H$ is a $C^2$ null hypersurface of $(U,\hat g)$ with null normal $n$, the null Weingarten maps coincide, $b^{\hat g}=b$, and so do the quotient metrics, the surface gravity and the expansion: $\theta^{\hat g}=\theta$.
\end{proposition}

\begin{proof}
$\hat g(n,\cdot)=g_n(n,\cdot)$ on $H$, so $\hat g(n,n)=0$ and $\ker \hat g(n,\cdot)=TH$. By \cite[Prop.\ 2.5]{minguzzi26d} (the formula relating the Levi-Civita connection of $s^*g$ to the pullback of the Chern-Rund connection) with $s=n$, $Y=n$, all the Cartan-torsion terms vanish because $C_n(n,\cdot,\cdot)=0$ and $D_nn=\kappa n$ on $H$ (no condition on $D_nn$ off $H$ is needed), so $\nabla^{\hat g}_X n=\nabla^{\textrm{ChR},n}_X n=D_X n$ for every $X$. This gives $b^{\hat g}=b$, $\nabla^{\hat g}_nn=D_nn=\kappa n$. The quotient metrics coincide since $h(\bar X,\bar Y)=g_n(X,Y)=\hat g(X,Y)$.
\end{proof}

We can thus apply the Lorentzian computation \cite[Prop.\ 8, Cor.\ 3]{minguzzi14d} to $(U,\hat g)$. For $p\in H$ the metric $\hat g_p=g_{n(p)}$ depends only on the direction of $n(p)$, hence by Lemma \ref{nfo} only on $(x,h(x),\nabla h(x))$, and by (\ref{hes}), $\hat g^{\mu\nu}P_\nu\propto \mathscr{H}^\mu$. Defining
\be \label{rho}
\rho(x,z,\xi):=\sqrt{-\det g_{\mu\nu}\big((z,x),w\big)}=\big(-\det \tfrac{\p^2\mathscr{H}}{\p p_\mu\p p_\nu}((z,x),P)\big)^{-1/2},
\ee
where $P=(-1,\xi)$ and $w=\ell^{-1}(P)$,
\be \label{flux}
\Phi^i(x,z,\xi):=\rho(x,z,\xi)\,\mathscr{H}^i(x,z,\xi),
\ee
and recalling that the Lorentzian formula involves only the values of $\hat g$ on $H$ (the derivatives transverse to $H$ cancel, see the proof of \cite[Prop.\ 8]{minguzzi14d}) we obtain:

\begin{theorem}[Expansion of a $C^2$ null hypersurface] \label{exp2}
In the cylinder coordinates, with $n$ normalized by $a=-g_n(n,V)$,
\be \label{thet}
\theta=\frac{a}{\rho(x,h,\nabla h)}\, \p_i\big[\Phi^i(x,h(x),\nabla h(x))\big] .
\ee
Moreover, for every $C^1$ function $\varphi$ on a neighborhood of $H$,
\be \label{dive}
\p_i\Big(\varphi\, \tilde n^i\, \frac{\rho}{a}\Big)=\big(\varphi \theta+\p_n\varphi\big)\frac{\rho}{a} .
\ee
\end{theorem}

In the Lorentzian case $\rho=\sqrt{-|g|}$ does not depend on $\xi$ and $\Phi$ is affine in $\xi$, and (\ref{thet}) reduces to \cite[Eq.\ (20)]{minguzzi14d}. In the Finslerian case (\ref{thet}) is still linear in the second derivatives of $h$, but the coefficients depend non-linearly on $\nabla h$:
\be \label{nondiv}
\theta=\frac{a}{\rho}\Big(\frac{\p \Phi^i}{\p \xi_j}\,\p_i\p_jh+\frac{\p\Phi^i}{\p x^i}+\frac{\p\Phi^i}{\p z}\p_ih\Big).
\ee

\begin{remark}[Gauge freedom off the eikonal set] \label{gauge}
Since $\nabla h(x)\in\Sigma_{(x,h(x))}$, the vector field $x\mapsto \Phi(x,h(x),\nabla h(x))$ is unchanged if $\Phi$ is replaced by $\Phi+\hat{\mathscr{H}}\,\Psi$ for any $C^1$ field $\Psi(x,z,\xi)$. Indeed the two composite fields coincide pointwise (in the Lipschitz case below: almost everywhere, hence as $L^\infty$ functions, hence as distributions together with their divergences). This freedom was not needed in the Lorentzian treatment of \cite{minguzzi14d}. The proof of Theorem \ref{reg} exploits the same fact at the level of the derivatives, by adding to the equation $\theta=0$ a multiple of the differentiated eikonal equation.
\end{remark}

\subsection{The $C^0$ case: expansion and singular part}

Let now $H$ be a past horizon and $h$ a local graphing function on a cylinder. $h$ is Lipschitz and semi-convex, so $\nabla h\in BV_{loc}\cap L^\infty_{loc}$; let $\mu_{ij}:=[\p_i\p_jh]$ be the Hessian measure and $\mu_{ij}=\mu^a_{ij}+\mu^s_{ij}=\mu^a_{ij}+\mu^j_{ij}+\mu^c_{ij}$ its Lebesgue decomposition into absolutely continuous, jump and Cantor parts. Since $h$ is semi-convex, $\mu^s$ is positive semidefinite: $\mu^s=M\,|\mu^s|$ with $M\ge 0$; by Alberti's rank-one theorem $M=\eta\otimes\eta$, $|\eta|=1$, $|\mu^s|$-a.e.

Define on the cylinder base
\be \label{vfield}
v^i(x):=\Phi^i(x,h(x),\nabla h(x))\qquad (\mathcal{L}^n\textrm{-a.e.}).
\ee
For $\ell\in C^2$ the map $\Phi$ is $C^1$ in a neighborhood of $\cup\,\{(x,z)\}\times\Sigma_{(x,z)}$, and we extend it outside a smaller neighborhood to a $C^1$ map, in an arbitrary way. By the chain rule in $BV$ \cite[Thm.\ 3.96]{ambrosio00} applied to the $C^1$ map $\Phi$ and to the $BV\cap L^\infty$ map $x\mapsto(x,h(x),\nabla h(x))$ (whose values lie, up to a negligible set, in $\cup_x\{x\}\times\{h(x)\}\times\Sigma_{(x,h(x))}$, and whose approximate limits and one-sided traces also lie there because $\Sigma$ is closed), $v\in [BV_{loc}]^n\cap L^\infty_{loc}$ and
\begin{multline} \label{divdec}
[\p_iv^i]=\Big(\frac{\p \Phi^i}{\p\xi_j}\p^a_i\p_jh+\frac{\p \Phi^i}{\p x^i}+\frac{\p \Phi^i}{\p z}\p_ih\Big)\mathcal{L}^n\\+\frac{\p \Phi^i}{\p\xi_j}(x,h,\tilde\nabla h)\,\mu^c_{ij}+\big(\Phi(\xi^+)-\Phi(\xi^-)\big)\cdot\nu\ \mathcal{H}^{n-1}\llcorner J_{\nabla h},
\end{multline}
where $\p^a_i\p_jh$ is the density of $\mu^a$ (= Alexandrov Hessian), $\tilde \nabla h$ the approximate limit, $\xi^\pm$ the one-sided traces of $\nabla h$ on the jump set $J_{\nabla h}$ with normal $\nu$ oriented so that $\xi^+-\xi^-=|\xi^+-\xi^-|\nu$ (this is possible because $\mu^j=(\xi^+-\xi^-)\otimes\nu\,\mathcal{H}^{n-1}$ is symmetric and positive semidefinite).

\begin{definition}
The {\em expansion} $\theta\in L^1_{loc}(H,\mu_H)$ of the horizon (for the normalization $a=-g_n(n,V)$ of the semitangents) is defined by
\be \label{tdef}
[\p_iv^i]^a=\frac{\rho}{a}\,\theta\,\mathcal{L}^n .
\ee
We choose the representative which at every Alexandrov point of $h$ is given by (\ref{nondiv}), with $\p_i\p_jh$ the Alexandrov Hessian.
\end{definition}

\begin{proposition} \label{alex}
At every Alexandrov point $x$ of $h$, $\theta(x)$ coincides with the expansion at $p=(h(x),x)$ of any $C^2$ null hypersurface having second order contact with $H$ at $p$ (e.g.\ the sheet of $\partial J^+(S)$ tangent to $H$ at $p$, for a $C^2$ spacelike codimension-two surface $S\ni p$ which has second order contact at $p$ with $H\cap T$, $T$ a timelike hypersurface through $p$ transverse to the generator). In particular $\theta$ does not depend on $V$ and on the cylinder construction, and $\theta\mapsto a^{-1}\theta$ is the usual rescaling.
\end{proposition}

\begin{proof}
At an Alexandrov point the density in (\ref{divdec}) is the expression (\ref{nondiv}) evaluated on the second order Taylor polynomial of $h$. Then argue as in \cite[Remark 12]{minguzzi14d}.
\end{proof}

\begin{proposition}[Sign of the singular part] \label{sing}
The singular part of the divergence measure
\be
\Theta^s:=[\p_iv^i]^s=\frac{\p \Phi^i}{\p\xi_j}(x,h,\tilde\nabla h)\,\mu^c_{ij}+\big(\Phi(\xi^+)-\Phi(\xi^-)\big)\cdot\nu\, \mathcal{H}^{n-1}\llcorner J_{\nabla h}
\ee
is a non-negative measure. More precisely, for every compact subset $K$ of the base of the cylinder there are constants $0<c\le C$ such that on $K$
\be \label{quant}
c\,\textrm{tr}\,\mu^s\le\Theta^s\le C\,\textrm{tr}\,\mu^s ,
\ee
so $\Theta^s$ vanishes on a Borel set $B$ iff $\mu^s(B)=0$. On the jump set $\Phi(\xi^+)\cdot\nu>0>\Phi(\xi^-)\cdot\nu$, so the density is the sum of two positive terms. Over $K$ each of them lies between two positive multiples of $|\xi^+-\xi^-|$.
\end{proposition}

\begin{proof}
Cantor part. By the chain rule, $D^c[\hat{\mathscr{H}}(x,h,\nabla h)]=\p_\xi\hat{\mathscr{H}}\, D^c\nabla h=0$, because the composite function vanishes a.e.\ and $x\mapsto(x,h(x))$ is Lipschitz. With $D^c\nabla h=\eta\otimes\eta\,|\mu^c|$ this gives $\eta\cdot\p_\xi\hat{\mathscr{H}}=0$, i.e.\ $\eta$ is tangent to $\Sigma$, $|\mu^c|$-a.e. As $\Phi=\rho\,\p_\xi\hat{\mathscr{H}}$, the Cantor density is
\[
\eta^T\p_\xi\Phi\,\eta=\rho\,\eta^T\p^2_\xi\hat{\mathscr{H}}\,\eta+(\eta\cdot\p_\xi\hat{\mathscr{H}})(\eta\cdot\p_\xi\rho)=\rho\,\eta^T\p^2_\xi\hat{\mathscr{H}}\,\eta ,
\]
which is positive by (\ref{tpos}). Since $\eta$ is a unit vector tangent to $\Sigma$, by compactness it lies between two positive constants over $K$, while $\textrm{tr}\,\mu^c=|\mu^c|$.

Jump part. Let $\xi\ne\zeta$ be points of $\Sigma=\p E$ at the same pair $(x,h(x))$, $x\in K$. Since $\p_\xi\hat{\mathscr{H}}$ is an outer normal to the strictly convex set $E$, the quotient $q(\xi,\zeta):=\p_\xi\hat{\mathscr{H}}(\xi)\cdot(\xi-\zeta)/|\xi-\zeta|^2$ is positive. As $\hat{\mathscr{H}}(\xi)=\hat{\mathscr{H}}(\zeta)=0$, Taylor's formula on the segment joining $\xi$ and $\zeta$, which is contained in $E$, gives $q(\xi,\zeta)=\frac12e^T\p^2_\xi\hat{\mathscr{H}}(\xi')\,e$, where $e:=(\xi-\zeta)/|\xi-\zeta|$ and $\xi'$ belongs to the segment. So $q$ is bounded from above. If $\xi-\zeta\to0$ then $\p_\xi\hat{\mathscr{H}}(\xi)\cdot e=q\,|\xi-\zeta|\to0$, thus the limit points of $q$ have the form $\frac12e^T\p^2_\xi\hat{\mathscr{H}}\,e$ with $e$ a unit vector tangent to $\Sigma$, and they are positive by (\ref{tpos}). By compactness $q$ lies between two positive constants over $K$. On the jump set $\xi^\pm\in\Sigma$ and $\xi^+-\xi^-=|\xi^+-\xi^-|\nu$, thus $\pm\Phi(\xi^\pm)\cdot\nu=\rho(\xi^\pm)\,q(\xi^\pm,\xi^\mp)\,|\xi^+-\xi^-|$, while $\textrm{tr}\,\mu^j=|\xi^+-\xi^-|\,\mathcal{H}^{n-1}\llcorner J_{\nabla h}$. This proves the claims.
\end{proof}

This result replaces \cite[Remark 11]{minguzzi14d}. In the Lorentzian case the positivity of the jump part follows from the linearity of the flux, whereas here it is a consequence of the convexity of $E$. By (\ref{quant}) the difference between the two sides of the area inequality (\ref{area}) below, which is the integral of $\varphi$ with respect to $\Theta^s$, is comparable with the total singular part of the Hessian of $h$.

\section{Volume, area and the area theorem} \label{area5}

Let $\hat g=g_n$ (any extension). We define the volume on $H$ and the area form on its sections by
\be
-g_n(n,V)\,\mu_H=i_V\mu_{g_n},\qquad -g_n(n,V)\,\sigma=i_ni_V\mu_{g_n},
\ee
where $\mu_{g_n}$ is the volume form of the Lorentzian metric $g_{n}$ (it depends only on the direction of $n$). In the cylinder, $\tilde\mu_H=\frac{\rho}{a}\,\dd x^1\wedge\cdots\wedge\dd x^n$ and $\tilde\sigma=i_{\tilde n}\tilde\mu_H=v^i\, i_{\p_i}\dd x^1\wedge\cdots\wedge\dd x^n$. On a $C^1$ spacelike section $S$ of $H$ transverse to $n$, $\sigma$ is the Riemannian area form of $g_n|_{TS}$, i.e.\ of the quotient metric $h$; it does not depend on $V$ nor on the normalization of $n$. (Here $\mu_H$ and $\sigma$ are understood as densities, or as forms once a local orientation is chosen. The volume $\mu_H$ depends on the normalization of $n$, while $\theta\mu_H$ and $\sigma$ do not.)

\begin{remark}[Areas are relative to the horizon] \label{arel}
In the Lorentzian case a spacelike codimension-two surface $S$ has an area independent of the null hypersurface it is regarded in (cf.\ \cite[Remark 8]{minguzzi14d}). In the Finslerian case $S$ lies on two (locally defined) null hypersurfaces whose normals $n^\pm$ are both {\em future-directed}. They are the two future lightlike vectors $g_{n^\pm}$-orthogonal to $TS$, whose Legendre images span the two boundary rays of the intersection of the polar cone with the annihilator of $TS$. No past cone is involved, and in general $g_{n^+}|_{TS}\ne g_{n^-}|_{TS}$, so $S$ has two areas $\sigma_{n^+}(S)$, $\sigma_{n^-}(S)$. The natural area of a section of a horizon is the one computed with the generators of that horizon. This has a visible consequence on the creases, see Theorem \ref{at2}.
\end{remark}

With these definitions, the oriented area functional $A(\p^*D,\varphi)$ and the splitting into future and past essential boundaries $\p_\pm D$ are defined exactly as in \cite[Eqs.\ (26)-(27)]{minguzzi14d} through the normal trace $S_v(x,\nu)$ of $v$, and \cite[Props.\ 9, 10]{minguzzi14d} hold verbatim (they only use $v\in BV\cap L^\infty$, the fact that $v$ is continuous on the $C^1$ part of $H$, and $\sigma=i_n\mu_H$).

\begin{theorem}[Finslerian area theorem] \label{at1}
Let $H$ be a past horizon, $D\subset H$ an open relatively compact subset of finite perimeter, $\varphi$ a positive Lipschitz function on a neighborhood of $\overline{D}$, $\mu_H$, $n$ and $\theta$ as above. Then
\be \label{area}
\int_D[\varphi\theta+\p_n\varphi]\,\mu_H\le|A(\p_+D,\varphi)|-|A(\p_-D,\varphi)|
\ee
with equality iff $\mu^s(D^{(1)})=0$, where $D^{(1)}\supset D$ is the set of points of density one of $D$. In particular, if equality holds the local graphing functions are $W^{2,1}$ on $D$, and the converse is true if $D=D^{(1)}$.
\end{theorem}

\begin{proof}
Identical to that of \cite[Thm.\ 13]{minguzzi14d}, the divergence theorem \cite{chen09,silhavy05} being applied to the field $\varphi v$, with \cite[Eq.\ (25)]{minguzzi14d} replaced by $[\p_iv^i]=\tilde\mu_H\llcorner\theta+\Theta^s$ and \cite[Remark 11]{minguzzi14d} replaced by Proposition \ref{sing}. The term $\int D\varphi\cdot v\,\dd x$ gives $\int\p_n\varphi\,\mu_H$ because $v=\frac{\rho}{a}\tilde n$. The divergence theorem involves the normalized set $D^{(1)}$, thus the difference between the right-hand side and the left-hand side of (\ref{area}) is $\int_{D^{(1)}}\varphi\,\dd\Theta^s$. By Proposition \ref{sing} it is non-negative, and it vanishes iff $\mu^s(D^{(1)})=0$.
\end{proof}

\begin{theorem}[Area theorem II] \label{at2}
Under the assumptions of Theorem \ref{at1}, let $\Sigma_1(H)$ be the crease set (points on exactly two generators, up to an $\mathcal{H}^{n-1}$-negligible set), with semitangents $n^\pm$. Then
\be
\int_D[\varphi\theta+\p_n\varphi]\,\mu_H+\int_{\Sigma_1(H)\cap D^{(1)}}\varphi\,(\sigma_{n^+}+\sigma_{n^-})\le|A(\p_+D,\varphi)|-|A(\p_-D,\varphi)|,
\ee
with equality iff $\mu^c(D^{(1)})=0$, that is, iff on $D^{(1)}$ the semitangent field, normalized with $a=1$, is $SBV$ (no Cantor part).
\end{theorem}

\begin{proof}
As in \cite[Thm.\ 14]{minguzzi14d}. The jump density is $\Phi(\xi^+)\cdot\nu-\Phi(\xi^-)\cdot\nu$, and $\pm\Phi(\xi^\pm)\cdot\nu\,\dd\mathcal{H}^{n-1}$ are the $g_{n^\pm}$-area elements of the rectifying hypersurface (as in \cite[Eqs.\ (22),(24)]{minguzzi14d}); the Lorentzian identity ``twice the area'' becomes the sum of the two (generally different, Remark \ref{arel}) areas of the two supporting sheets.
\end{proof}

The set $D^{(1)}$ cannot be replaced by $D$ in the previous theorems. In Minkowski spacetime let $H$ be the past horizon $x^0=|x^1|$, let $B$ be a ball of the base centered at the origin, and let $D$ be the portion of $H$ over $B\backslash\{x^1=0\}$. Then $\mu^s(D)=0$, but $D$ has the same reduced boundary as the portion of $H$ over $B$, so for $\varphi=1$ the left-hand side of (\ref{area}) vanishes while the right-hand side is twice the area of the crease.

\subsection{Sections by the level sets of a time function} \label{stime}

In \cite[Prop.\ 9, Thm.\ 23]{minguzzi14d} the boundary terms of the area theorem were identified with classical areas of the sections of $H$ by the level sets of a time function, for almost every level. In this subsection we give the Finslerian version and improve it so that, for $C^1$ functions with timelike differential, the area inequality holds for every pair of levels. The classical area is then recovered for every level outside an at most countable set, and for every level whenever the singular set of $H$ meets the sections in null sets, as it does in the setting of \cite{minguzzi26g,minguzzi26f}.

Let $\tau$ be a locally Lipschitz time function defined on a neighborhood of $H$, that is, $\tau$ is strictly increasing along every future-directed causal curve. (The results of this subsection are local to the horizon tube introduced below, so it suffices that $\tau$ be defined in a neighborhood of its closure.) Set $S_t:=H\cap\tau^{-1}(t)$ and let $\mathcal{N}\subset H$ be the set of non-differentiability points of $H$, namely the points that lie on at least two generators. On $H$ we use the Hausdorff measure $\mathcal{H}^{n-1}$ of a Riemannian metric on $H$ (or of the coordinates $x$ in the cylinders). Its null sets and $\sigma$-finiteness do not depend on this choice, since all these metrics are locally bi-Lipschitz equivalent. As above, for a measurable $E\subset H$, $E^{(1)}$ denotes the set of points of density one of $E$.

\begin{definition}[Horizon tube] \label{tube}
Let $t_0<t_2$. A {\em horizon tube} is a set $\Omega=U\cap H\cap\tau^{-1}((t_0,t_2))$, with $U\subset M$ open, such that $\overline{\Omega}$ is a compact subset of $H$ and the side $\p U\cap H\cap\tau^{-1}([t_0,t_2])$ is contained in a $C^1$ hypersurface $W$ of $H$, each point of which lies in the interior of a generator segment contained in $W$. For $t\in(t_0,t_2]$ we set $D(t):=U\cap H\cap\tau^{-1}((t_0,t))$. If $H\cap \tau^{-1}([t_0,t_2])$ is compact we can take $U=M$, and then there is no side.
\end{definition}

This is the horizon analogue of the calibrated tubes of \cite[Def.\ 4.1]{minguzzi26g}. Whenever $D(t)$ has locally finite perimeter we define
\be \label{aft}
A(t,\varphi):=\int_{\p^*D(t)\cap S_t}\varphi\, S_v(x,\nu_{D(t)})\,\dd\mathcal{H}^{n-1}.
\ee
This is the contribution of the top section $S_t$ to the area functional $A(\p^*D(t),\varphi)$ of \cite[Eq.\ (26)]{minguzzi14d}. It is computed with the normal trace of $v$ from the side of $D(t)$, that is, from the past of $S_t$. By \cite[Prop.\ 10]{minguzzi14d} the side $W$ does not contribute to $A(\p^* D(t),\varphi)$.

\begin{theorem}[Area theorem for level sets of a time function] \label{at3}
Let $H$ be a past horizon, $\tau$ a locally Lipschitz time function, $\Omega$ a horizon tube and $\varphi$ a positive Lipschitz function on a neighborhood of $\overline\Omega$.
\begin{itemize}
\item[(a)] Let $t_0<t_1<t_2$ be such that $D(t_1)$ and $D(t_2)$ have locally finite perimeter. Then
\be \label{area3}
\int_{\Omega\cap\tau^{-1}([t_1,t_2))}[\varphi\theta+\p_n\varphi]\,\mu_H\le A(t_2,\varphi)-A(t_1,\varphi),
\ee
with equality iff $\mu^s\big(D(t_2)^{(1)}\backslash D(t_1)^{(1)}\big)=0$. If $\tau$ is $C^1$ with timelike differential the assumption on $t_1$, $t_2$ holds for every $t_1,t_2$. In general, if $H\cap\tau^{-1}((t_0,+\infty))$ has locally finite perimeter in $H$, which is true for almost every $t_0$, it holds for almost every $t_1,t_2$.
\item[(b)] Let $t\in(t_0,t_2]$ be such that $D(t)$ has locally finite perimeter and $\mathcal{H}^{n-1}(S_t\cap U\cap\mathcal{N})=0$. Then $S_v(x,\nu_{D(t)})=v\cdot\nu_{D(t)}$ for $\mathcal{H}^{n-1}$-a.e.\ $x\in\p^*D(t)\cap S_t$, and $A(t,\varphi)=\int_{\p^*D(t)\cap S_t}\varphi\,\sigma$ is the classical area, with $\sigma$ the $g_n$-area form of the approximate tangent space. If moreover $\tau$ is $C^1$ with timelike differential, then $\p^*D(t)\cap S_t$ can be replaced by $S_t\cap U$, that is, $A(t,\varphi)=\int_{S_t\cap U}\varphi\,\sigma$.
\item[(c)] The set of $t\in\mathbb{R}$ such that $\mathcal{H}^{n-1}(S_t\cap\mathcal{N})>0$ is at most countable.
\end{itemize}
\end{theorem}

Thus (\ref{area3}) holds for {\em every} $t_1<t_2$ when $\tau$ is $C^1$ with timelike differential, provided the boundary terms are calculated from the past of the sections, and these terms are the classical $g_n$-areas of the sections for every level outside a countable set.

\begin{proof}
(a) We work in the cylinders as in the proof of \cite[Thm.\ 13]{minguzzi14d}. The Gauss-Green formula for bounded divergence-measure fields on sets of locally finite perimeter \cite{chen09,silhavy05}, together with the Leibniz rule for $\varphi v$, gives for $t=t_1,t_2$
\[
\textrm{div}(\varphi v)\big(D(t)^{(1)}\big)=A(t,\varphi)-B(\varphi).
\]
Here $B(\varphi)$ is the contribution of $\p^*D(t)\cap S_{t_0}$, and the side gives no contribution \cite[Prop.\ 10]{minguzzi14d}. The term $B(\varphi)$ does not depend on $t\in\{t_1,t_2\}$. Indeed, by continuity of $\tau$ and compactness of $\overline\Omega$, the sets $D(t_1)$ and $D(t_2)$ coincide in a neighborhood of $\overline{\Omega}\cap S_{t_0}$, and the normal trace is local. Since $D(t_1)\subset D(t_2)$, also $D(t_1)^{(1)}\subset D(t_2)^{(1)}$. Subtracting, and
writing $\Delta:=D(t_2)^{(1)}\backslash D(t_1)^{(1)}$,
\[
A(t_2,\varphi)-A(t_1,\varphi)=\textrm{div}(\varphi v)(\Delta)=\int_{\Delta}[\varphi\theta+\p_n\varphi]\,\mu_H+\int_{\Delta}\varphi\,\dd\Theta^s .
\]
The last term is non-negative by Proposition \ref{sing}, and it vanishes iff $\mu^s(\Delta)=0$. By the Lebesgue density theorem, $\Delta$ differs from $\Omega\cap\tau^{-1}([t_1,t_2))$ by a Lebesgue-null set, which proves (\ref{area3}).

It remains to prove the claims on the perimeter of $D(t)$. In a cylinder let $f(x):=\tau(h(x),x)$, a Lipschitz function. The set $\{f<t\}$ has locally finite perimeter for almost every $t$ by the coarea formula \cite[Cor.\ 2]{minguzzi14d}. Let us show that if $\tau$ is $C^1$ with timelike differential this is true for every $t$. At a differentiability point of $h$ let $w:=\mathscr{H}^\mu(x,h,\nabla h)\p_\mu$, which is lightlike and future-directed. As $v^i=\rho\, w^i$ and $w^0=w^i\p_ih$ (that is, $P(w)=2\mathscr{H}(P)=0$), we have
\[
v\cdot\nabla f=\rho\,(\p_0\tau\, w^i\p_ih+w^i\p_i\tau)=\rho\,\dd\tau(w).
\]
The function $\dd \tau$ is positive on the future-directed causal vectors, so by compactness for every compact subset $C$ of the base there is $c>0$ such that $v\cdot\nabla f\ge c$, and hence $v\cdot\nabla f\ge c'|\nabla f|$ for some $c'>0$, almost everywhere on $C$. Let $\chi\ge0$ be a smooth function with support in $C$, and for $\epsilon>0$ let $g_\epsilon:=\min\{1,\max\{0,(t-f)/\epsilon\}\}$, a Lipschitz function with values in $[0,1]$. We have
\be \label{fper}
c'\!\int\chi\,|\nabla g_\epsilon|\,\dd x\le-\int\chi\, v\cdot\nabla g_\epsilon\,\dd x=\int g_\epsilon\,\dd\,\textrm{div}(\chi v)\le|\textrm{div}(\chi v)|(C).
\ee
The last term is finite and does not depend on $\epsilon$. For $\epsilon\to0$ the functions $g_\epsilon$ converge in $L^1(C)$ to the characteristic function of $\{f<t\}$, which has therefore locally finite perimeter by the lower semicontinuity of the total variation. The same argument with $(f-t)/\epsilon$ applies to $\{f>t\}$. Finally, in a neighborhood of $\overline{\Omega}$ the essential boundary of $D(t)$ is contained in the union of the essential boundaries of $\{f<t\}$ and $\{f>t_0\}$ and of the side. The latter is contained in a compact portion of a $C^1$ hypersurface. Thus $\mathcal{H}^{n-1}$ is finite on the essential boundary of $D(t)$, and $D(t)$ has locally finite perimeter by Federer's criterion.

(b) Since $v$ is continuous on the differentiability set of $H$ with its induced topology (see the discussion after Prop.\ \ref{sdif}), $v$ is continuous at $\mathcal{H}^{n-1}$-a.e.\ point of $S_t\cap U$, and the normal trace reduces to $v\cdot\nu_{D(t)}$ there. Since $\p^*D(t)$ is countably $(n-1)$-rectifiable, $\varphi\, v\cdot\nu_{D(t)}\,\dd\mathcal{H}^{n-1}=\varphi\,\sigma$ on it, exactly as in \cite[Prop.\ 9]{minguzzi14d}. Let now $\tau\in C^1$ have timelike differential, and set $f(x):=\tau(h(x),x)$. At a differentiability point $x$ of $h$, semi-convexity gives $\p h(x)=\{\nabla h(x)\}$, so the Clarke gradient of $f$ is the singleton $\{\p_0\tau\,\nabla h(x)+\nabla_x\tau\}$. This vector is non-zero: otherwise $-\nabla_x\tau/\p_0\tau=\nabla h(x)\in\Sigma_{(x,h(x))}=\p E_{(x,h(x))}$ (Lemma \ref{nfo}), whereas $-\nabla_x\tau/\p_0\tau$ belongs to the interior of $E_{(x,h(x))}$ because $\dd\tau$ is timelike. By Clarke's implicit function theorem, near such $x$ the set $\{f=t\}$ is a Lipschitz hypersurface and $\{f<t\}$ lies on one side of it. Hence $S_t\cap U\backslash\mathcal{N}\subset\p^* D(t)$ up to an $\mathcal{H}^{n-1}$-null set. Conversely, $\p^*D(t)\cap S_t\subset S_t\cap \overline{U}$, and $S_t\cap\p U$ lies in the side, which does not contribute (points of $W$ belonging to $\p U$ give no contribution as the flux is tangent to $W$).

(c) In a cylinder, $\mathcal{N}$ corresponds to $\tilde\Sigma_1=\{x\colon\dim\p h(x)\ge1\}$. By Prop.\ \ref{sdif} and the subsequent discussion, this set is countably $C^2$ $(n-1)$-rectifiable \cite{alberti94}, so $\mathcal{H}^{n-1}\llcorner\mathcal{N}$ is $\sigma$-finite. The sets $S_t\cap\mathcal{N}$, $t\in\mathbb{R}$, are pairwise disjoint, and a $\sigma$-finite measure gives positive measure to at most countably many members of a disjoint family.
\end{proof}

\begin{remark}[On ``every level'']\label{every}
Part (a) holds for every pair of levels, with the boundary terms seen from the past of the sections. In \cite[Thm.\ 11]{minguzzi14d} the finiteness of the perimeter of the sublevels was obtained, for every level and $\tau\in C^2$, with a geometric argument based on exterior balls. The estimate (\ref{fper}) is simpler, it needs only $\tau\in C^1$, and it uses just the positivity of $\dd\tau$ on the semitangents and the fact that the divergence of $v$ is a measure. The restriction to almost every $t_1$ in \cite[Thm.\ 23, Remark 13]{minguzzi14d} came from applying the divergence theorem to the region between the two levels. Its lower boundary term is $|A(\p_-(H\backslash D(t_1)),\varphi)|$, computed from the future of $S_{t_1}$, which coincides with $A(t_1,\varphi)$ only when no singular mass sits on $S_{t_1}$. Applying Gauss-Green to $D(t_1)$ and $D(t_2)$ separately removes this restriction.

The identification with the classical area of the section, (b), cannot hold for every $t$ for a general horizon. By \cite[Remark 6]{minguzzi14d}, for $H=\p J^+(C)$, $C$ a circle of radius $r$ in $\{x^0=0\}$ of $2+1$ Minkowski spacetime (restricted to $\{x^0<r/2\}$, a Finsler spacetime with quadratic $\mathscr{L}$), and $\tau=x^0$, the section $S_0=C$ consists entirely of non-differentiability points. Here $D(0)=\emptyset$, so $A(0,\varphi)=0$, while $A(t,\varphi)\to\int_C\varphi\,(\sigma_{n^+}+\sigma_{n^-})$ as $t\downarrow0$. The jump is the crease term of Theorem \ref{at2}. In general, by (a), $t\mapsto A(t,\varphi)-\int_{D(t)}[\varphi\theta+\p_n\varphi]\mu_H$ is non-decreasing. Its jumps, which are at most countably many, come from the singular measure $\varphi\,\Theta^s$ carried by the sections.

In \cite[Sect.\ 4]{minguzzi26g} the classical identification holds for every level. There the horizon is the graph of a Cauchy Busemann function, and its singular set meets every section over an achronal hypersurface of the base in an $\mathcal{H}^n$-null set \cite[Thm.\ 5.21(c)]{minguzzi26e}. This reflects the structure of that singular set described in \cite{minguzzi26f}, which is swept by timelike curves, each met at most once by an achronal set. Theorem \ref{at3}(b) applies verbatim to every horizon with the analogous property $\mathcal{H}^{n-1}(\mathcal{N}\cap S_t)=0$ for all $t$. Trivially, this includes $C^1$ horizons. For the compact Cauchy horizons of Theorem \ref{main} the statement is meaningful only locally, for there is no time function defined on a neighborhood of a compact horizon, as its generators are imprisoned.
\end{remark}

\section{Non-negativity of the expansion and compactness} \label{posi}

\begin{theorem} \label{tpos2}
Suppose that the null convergence condition holds. Let $H$ be an achronal past horizon whose generators are future complete. Then $\theta\ge0$ at every Alexandrov point of $H$, hence $\mu_H$-a.e.
\end{theorem}

\begin{proof}
As in \cite[Thm.\ 15]{minguzzi14d}. Let $x$ be an Alexandrov point with $\theta(x)<0$, let $p=(h(x),x)$ and let $\gamma$ be the generator starting at $p$ (or the portion of generator after $p$). Take a quadratic upper support $\tilde h\ge h$ on a transverse hypersurface of the base through $x$, with slightly larger Hessian. Its graph $\tilde\sigma$ is a spacelike codimension-two surface contained in $J^+(H)$ which is tangent to $H$ at $p$. The null hypersurface $N$ generated by $\tilde\sigma$ is $C^2$ near $p$ (Prop.\ \ref{mmkt}), it contains $\gamma$, and by (\ref{nondiv}) and Prop.\ \ref{alex} its expansion at $p$ is close to $\theta(x)$, hence negative: here one uses that $\theta$ depends continuously on the 2-jet of the graphing function. By the Finslerian Raychaudhuri equation and future completeness, $\tilde\sigma$ has a focal point on $\gamma$ to the future of $p$ \cite{minguzzi15} \cite[Cor.\ 6.5]{lu19}. The points of $\gamma$ after it belong to $I^+(\tilde\sigma)\subset I^+(H)$, in contradiction with the achronality of $H$.
\end{proof}

\begin{corollary}[Monotonicity of the area of the sections] \label{amon}
Under the assumptions of Theorem \ref{tpos2}, let $\tau$ and $\Omega$ be as in Theorem \ref{at3}, and let $t_0<t_1<t_2$ be such that $D(t_1)$, $D(t_2)$ have locally finite perimeter (every $t_1<t_2$ if $\tau$ is $C^1$ with timelike differential). Then $A(t_1,1)\le A(t_2,1)$. If equality holds, then $\mu^s=0$ and $\theta=0$ on $\Omega\cap\tau^{-1}((t_1,t_2))$, and Theorem \ref{reg} applies there. For all $t_1,t_2$ outside a countable set, $A(t_i,1)$ is the $g_n$-area of $\p^*D(t_i)\cap S_{t_i}$, which can be replaced by $S_{t_i}\cap U$ if $\tau$ is $C^1$ with timelike differential.
\end{corollary}

\begin{proof}
By Theorem \ref{at3} with $\varphi=1$ and $\theta\ge0$. In the equality case $\theta=0$ a.e.\ and $\mu^s=0$ on the open set $\Omega\cap\tau^{-1}((t_1,t_2))\subset D(t_2)^{(1)}\backslash D(t_1)^{(1)}$. The last claim is Theorem \ref{at3}(b),(c).
\end{proof}

This is the Finslerian version of \cite[Thm.\ 23]{minguzzi14d}, with ``for almost every $t_1,t_2$'' replaced by ``for every $t_1,t_2$'' when $\tau$ is $C^1$ with timelike differential.

Next we consider the propagation of the second order differentiability along the generators. We recall that through an interior point of a generator there passes no other generator, so $H$ is differentiable there.

\begin{theorem}[Propagation of the Alexandrov points] \label{prop}
Suppose that the Legendre map is $C^3$, i.e.\ $\mathscr{L}\in C^{(3,1)}$. Let $q$ be an Alexandrov point of $H$ which is an interior point of a generator $\gamma$. Then all the interior points of $\gamma$ which precede $q$ are Alexandrov points. On this portion of $\gamma$ the null Weingarten map $b$ of $H$, calculated with the Alexandrov Hessian, is $C^1$ and satisfies the Riccati equation $b'=-\bar R-b^2+\kappa b$; in particular the Raychaudhuri equation and the shear equation hold there.
\end{theorem}

In the Lorentzian case this is \cite[Thm.\ 5.1]{chrusciel01}. In \cite[Thm.\ 16]{minguzzi14d} the result was stated for the points that follow $q$. In that direction we shall prove that the claim holds for almost every starting point (Lemma \ref{flow}(b)), which is what is needed in the applications.

\begin{proof}
Let $I$ be a compact segment of $\gamma$ made of interior points, with final point $q$. On the Alexandrov points of $I$ the map $b$, calculated with respect to a fixed affine parametrization of $\gamma$, is bounded by a constant that depends only on $I$. The bound from below follows from semi-convexity. For the bound from above, for $r\in I$ let $r^-$ be a point on $\gamma$ which precedes $r$ by a small fixed parameter. By local achronality $H$ does not intersect the local future $I^+(r^-)$, so the image of the future light cone of $r^-$ is an upper support for $H$ at $r$, with $C^2$ bounds that are uniform in $r\in I$. As $\bar R$ and $\kappa$ are continuous along $\gamma$, there is $\delta>0$ such that for every Alexandrov point $q'\in I$ the solution $\hat b$ of the Riccati equation with initial condition $\hat b=b(q')$ at $q'$ exists on the segment $\gamma_\delta$ of $\gamma$ of parameter length $\delta$ which ends at $q'$. We take $\delta$ so small that $\gamma_\delta$ is contained in a convex neighborhood in which $H$ is achronal. We are going to prove that all the points of $\gamma_\delta$ in $I$ are Alexandrov points and that $b=\hat b$ there. The theorem follows applying this result a finite number of times. We keep denoting $q'$ with $q$.

{\em Comparison hypersurfaces.} Let $T$ be the union of the integral curves of $V$ which project on a smooth hypersurface of the base transverse to $\tilde n$ at $q$. By assumption the restriction of $h$ to this hypersurface has a second order expansion at $q$. Let $h^\pm_\epsilon$ be the second order polynomials obtained by adding $\pm\epsilon|x-x_q|^2$ to it, $\epsilon>0$, and let $\sigma^\pm$ be their graphs, two smooth codimension-two surfaces through $q$. Near $q$, $H\cap T$ lies between $\sigma^-$ and $\sigma^+$. Let $N^\pm$ be the hypersurfaces generated by the null geodesics that end at $\sigma^\pm$ with velocity the future null normal $m$, $\ell(m)|_{T\sigma^\pm}=0$, that agrees with $\dot\gamma$ at $q$ (Remark \ref{arel}). Since $\ell\in C^3$ and its fiber derivative is non-degenerate, the inverse Legendre map is $C^3$, so $m$ is a $C^3$ field along $\sigma^\pm$. The spray is $C^2$ (Prop.\ \ref{mmkt}), so its flow $\Phi_s$ on $TM\backslash0$ is $C^2$, and $N^\pm$ is the image of the $C^2$ map $(s,y)\mapsto \pi\big(\Phi_s(m(y))\big)$, $s\le0$, where $\pi\colon TM\to M$ is the projection. (As the spray need not be reversible, this map cannot be written in the form $\exp_y(s\,m(y))$ for $s<0$.) As long as this map is an immersion along $\gamma$, $N^\pm$ is a $C^2$ null hypersurface near $\gamma$, and its generator field $n^\pm$ is $C^2$ there, being the spray evaluated along the flow. The null Weingarten map $b^\pm$ is built from the first derivatives of $n^\pm$ and the coefficients of the non-linear connection, which are $C^{1}$ by Example \ref{eclr} with $k=3$. So $b^\pm$ is $C^1$ along $\gamma$. Differentiating once more along $\gamma$ produces the non-linear curvature, which is continuous (Example \ref{eclr}). Therefore the Riccati equation holds classically on $N^\pm$ along $\gamma$ \cite{minguzzi15}. It is a matrix ODE with coefficients which are continuous and common to $N^\pm$ and $\hat b$, and $b^\pm(q)\to b(q)$ for $\epsilon\to0$. Thus for sufficiently small $\epsilon$ the solutions $b^\pm$ exist on the whole $\gamma_\delta$. By uniqueness for the linear Jacobi equation, the Jacobi fields that generate $N^\pm$ satisfy $\bar J'=b^\pm\bar J$ on $\gamma_\delta$, so there are no focal points on it, the above map is an immersion, and $N^\pm$ are $C^2$ null hypersurfaces in a neighborhood of $\gamma_\delta$. Moreover, $b^\pm\to\hat b$ uniformly on $\gamma_\delta$ for $\epsilon\to0$.

{\em $H$ lies between $N^-$ and $N^+$.} Let $r\in\gamma_\delta$ be an interior point of $\gamma$. We claim that in a neighborhood of $r$ (depending on $\epsilon$), and with reference to the integral curves of $V$, no point of $H$ lies above $N^+$ and no point of $N^-$ lies above $H$. As $H$ is differentiable at $r$ the semitangents of $H$ at the points $w\in H$ converge to that at $r$ for $w\to r$. Hence for $w$ sufficiently close to $r$ the generator from $w$ remains close to $\gamma$ until it reaches a point $w'\in H\cap T$ close to $q$. Suppose that $w$ lies above $u\in N^+$, so that $u\ll w$. The point $w'$ lies on or below $\sigma^+$, so we get $u\ll w\le w'\le w''$ for some $w''\in\sigma^+\subset N^+$. All the curves involved are contained in a small neighborhood of $\gamma_\delta$, in which the $C^2$ null hypersurface $N^+$ is achronal, a contradiction. Suppose now that $u\in N^-$ lies above $w\in H$, so that $w\ll u$. Following the generator of $N^-$ from $u$ we reach a point $u'\in\sigma^-$ close to $q$, which lies on or below a point $u''\in H$, so $w\ll u\le u'\le u''$ in contradiction with the achronality of $H$.

{\em Conclusion.} The hypersurfaces $N^\pm$ contain $\gamma_\delta$ and have at $r$ the same tangent space, which is that of $H$. The Hessian at $r$ of their graphing functions is determined, in a continuous way, by this space and by the covariant derivatives $D_Xn$, $X\in T_rN^\pm$, with $n$ normalized as in Lemma \ref{nfo}, $a=1$, and hence by $b^\pm(r)$. So for $\epsilon\to 0$ the two Hessians converge to the same limit $Q$. Since the graph of $h$ is locally included between those of $N^\pm$ for every small $\epsilon$, $h$ admits at $r$ a second order expansion with Hessian $Q$, that is, $r$ is an Alexandrov point and $b(r)=\hat b(r)$.
\end{proof}

This is the only step of our argument, together with Theorem \ref{tpos2}, which requires $\ell\in C^3$. Below this threshold, for $\ell\in C^{2,1}$, $N^\pm$ is only $C^{1,1}$ and the curvature is defined just almost everywhere on $TM\backslash 0$, hence possibly at no point of the given generator. So the previous argument does not apply, and we do not pursue this.

We need a result on the volume of the sets transported by the generators. We shall assume that the generators of $H$ are future inextendible in $M$. The definition of past horizon is local and does not imply this property, as shown by any open subset of a null hyperplane of Minkowski spacetime. The property holds if $H$ is a closed subset of $M$. Indeed, in this case a future endpoint $p$ of a generator would belong to $H$, so there would be a lightlike geodesic segment contained in $H$ and starting from $p$, and by local achronality it would continue the generator as a geodesic.

Let us fix a complete Riemannian metric on $M$, and let $n$ denote the semitangent field normalized to have unit length. It is defined on the differentiability set $H\backslash\mathcal{N}$, where $\mathcal{N}$ is the set of points that belong to at least two generators, which is negligible. Let $\mu_H$ be the corresponding volume. Since the generators are future inextendible, they have infinite length to the future. For $p\in H\backslash\mathcal{N}$ and $s\ge0$ let $F_s(p)$ be the point reached by following for a length $s$ the generator from $p$.

\begin{lemma}[Flow along the generators] \label{flow}
Suppose that the Legendre map is $C^3$ and that the generators of $H$ are future inextendible in $M$. For every $s>0$:
\begin{itemize}
\item[(a)] The map $F_s$ sends $H\backslash\mathcal{N}$ into itself, it is continuous and injective, and its inverse $G_s\colon F_s(H\backslash\mathcal{N})\to H\backslash\mathcal{N}$ is locally Lipschitz.
\item[(b)] For almost every $p\in H$ all the points of the generator starting from $p$, with the possible exception of $p$, are Alexandrov points.
\item[(c)] If $\theta\ge0$ at every Alexandrov point, then $\mu_H(F_s(E))\ge\mu_H(E)$ for every Borel set $E\subset H\backslash \mathcal{N}$.
\end{itemize}
\end{lemma}

\begin{proof}
(a) For $s>0$ the point $F_s(p)$ is in the interior of a generator, thus no other generator passes through it, and $F_s$ is injective with values in $H\backslash\mathcal{N}$. It is continuous because $n$ is continuous on $H\backslash\mathcal{N}$. Let $A:=F_s(H\backslash\mathcal{N})$. The points of $A$ in a small neighborhood in $H$ of a given point $q\in A$ are preceded, on their generators, by a segment of length $s$. As in the previous proof $h$ admits at these points quadratic upper supports, besides the lower ones provided by semi-convexity, and they are uniform. So there are $r,C>0$ such that for $x$ in the projection $\tilde A$ of this portion of $A$ and $|y-x|<r$
\[
|h(y)-h(x)-\nabla h(x)\cdot(y-x)|\le C|y-x|^2 .
\]
Let $x_1,x_2\in\tilde A$, $d:=|x_1-x_2|<r/2$, and let $e$ be a unit vector. By using this inequality at $x_1$ and $x_2$ for $y=x_2+d\,e$, and at $x_1$ for $y=x_2$, we get $|(\nabla h(x_1)-\nabla h(x_2))\cdot e|\le 6Cd$. Thus $\nabla h$ is Lipschitz on $\tilde A$, and so is $n$ on the given portion of $A$. The map $G_s$ is obtained by applying to $n$ the flow, for the time $-s$, of the spray reparametrized with the length, which is $C^2$, and then the projection to $M$. Hence $G_s$ is locally Lipschitz.

(b) The set of points of $H$ which are not Alexandrov points is negligible, and so is its image under the locally Lipschitz map $G_j$. Hence for almost every $p$ the points $F_j(p)$, $j=1,2,\ldots$, are all Alexandrov points. The claim follows from Theorem \ref{prop}.

(c) Let $A'\subset A$ be the set of Alexandrov points of $H$ that belong to $A$ and are density points for it. It has full measure in $A$, and $G_s$ sends negligible sets to negligible sets. By the area formula
\[
\mu_H(E)=\mu_H\big(G_s(F_s(E)\cap A')\big)=\int_{F_s(E)\cap A'}\mathcal{J}_s\,\mu_H ,
\]
where $\mathcal{J}_s$ is the Jacobian of $G_s$ with respect to $\mu_H$. We have to show that $\mathcal{J}_s\le1$. Let $q\in A'$. Let $N$ be a $C^2$ null hypersurface which has second order contact with $H$ at $q$, constructed as $N^\pm$ above for $\epsilon=0$, and let $n^N$ be its unit lightlike field. Since $h$ is semi-convex, at the Alexandrov point $q$ its gradient has the first order expansion determined by the Alexandrov Hessian. So $n|_A$ and $n^N$ have the same first order expansion at $q$, and the differential of $G_s$ at $q$ coincides with that of the map which moves the points of $N$ backwards along its generators by the length $s$. By (\ref{dive}) $\mathcal{L}_{n^N}\mu_N=\theta^N\mu_N$. Let $0<s'<s$. The points $G_{r}(q)$, $0\le r\le s'$, are interior points of a generator, so by Theorem \ref{prop} the map $b$ of $H$ is defined and satisfies the Riccati equation on this whole segment. We claim that $N$ is regular there. With respect to an affine parameter, the matrix $\bar J$ of the Jacobi fields that generate $N$, taken modulo $\dot\gamma$, satisfies $\bar J''=-\bar R\bar J$, with $\bar J=\textrm{Id}$ and $\bar J'=b(q)$ at $q$. The solution of the linear equation $\bar J'=b\bar J$ with $\bar J=\textrm{Id}$ at $q$ has the same initial conditions and satisfies $\bar J''=(b'+b^2)\bar J=-\bar R\bar J$, thus it coincides with this matrix. As $(\ln\det\bar J)'=\textrm{tr}\,b=\theta$ is bounded on the segment, $\det\bar J$ does not vanish on it. So $N$ has no focal points on the segment, near which it is a $C^2$ (immersed) null hypersurface with null Weingarten map $b$. In particular $\theta^N=\theta$ there. Hence
\be \label{jac}
\mathcal{J}_{s'}(q)=\exp\Big(-\int_0^{s'}\theta(G_r(q))\,\dd r\Big)\le1,
\ee
and $\mathcal{J}_s(q)\le1$ follows by continuity for $s'\to s$.
\end{proof}

\begin{proposition}[Compactness] \label{comp}
Suppose that the Legendre map is $C^3$. Let $H$ be a past horizon which is a closed subset of $M$ and such that $\theta\ge0$ at every Alexandrov point. If all the generators of $H$ are future imprisoned in a compact set $K$ then $H\subset K$, hence $H$ is compact.
\end{proposition}

\begin{proof}
Since $H$ is closed its generators are future inextendible, so Lemma \ref{flow} applies. For $j=1,2,\ldots$ let $E_j:=\{p\in H\backslash\mathcal{N}\colon F_j(p)\in K\}$. By Lemma \ref{flow}(c)
\[
\mu_H(E_j)\le\mu_H(F_j(E_j))\le\mu_H(H\cap K)<\infty.
\]
Every generator eventually remains in $K$, so the characteristic functions of the sets $E_j$ converge pointwise to 1 on $H\backslash\mathcal{N}$. By Fatou's lemma $\mu_H(H)\le\mu_H(H\cap K)$, that is, $\mu_H(H\backslash K)=0$. But $H\backslash K$ is open in $H$, so it is empty.
\end{proof}

\section{Regularity from the equation $\theta=0$} \label{secreg}

We first record how many derivatives of $\mathscr{L}$ each ingredient costs. Write $\ell\in C^{k,\alpha}$ for the Legendre map, equivalently $\mathscr{L}\in C^{(k,1),\alpha}$ (Prop.\ \ref{mmkt}); in the Lorentzian case this is just $g\in C^{k,\alpha}$.

\begin{lemma}[Derivative count] \label{count}
If $\ell\in C^{k,\alpha}$, $k\ge1$, then, jointly in $(x,z,\xi)$:
\[
\mathscr{H}^\mu=\ell^{-1}\in C^{k,\alpha},\quad \hat{\mathscr{H}}\in C^{k,\alpha},\quad \p^2_\xi\hat{\mathscr{H}},\ \rho,\ \Phi\in C^{k-1,\alpha}.
\]
\end{lemma}

\begin{proof}
The inverse function theorem gives $\ell^{-1}\in C^{k,\alpha}$; by Euler's theorem $\mathscr{H}(p)=\frac12 p_\mu\ell^{-1}(p)^\mu$, hence $\hat{\mathscr{H}}\in C^{k,\alpha}$. $\rho$ is a smooth function of $\p_p\ell^{-1}=\p^2_p\mathscr{H}$, so $\rho\in C^{k-1,\alpha}$, and so is $\Phi=\rho\,\p_\xi\hat{\mathscr{H}}$.
\end{proof}

\begin{theorem}[Regularity from $\theta=0$] \label{reg}
Let $\ell\in C^{k,\alpha}$ with $2\le k<\infty$ and $\alpha\in(0,1)$, and let $\ell\in C^{2,1}$ if $k=2$. Suppose that on an open set $O\subset H$ the graphing function has $\mu^s=0$ and $\theta=0$. Then $H\cap O$ is a $C^{k,\alpha}$ hypersurface, i.e.\ it is as regular as the Legendre map. Consequently:
\begin{itemize}
\item if $\ell\in C^k$, $k\ge3$ (i.e.\ $\mathscr{L}\in C^{(k,1)}$), then $H\cap O$ is $C^{k-1,\beta}$ for every $\beta<1$;
\item if $\ell$ is $C^\infty$ (e.g.\ $\mathscr{L}$ smooth), $H\cap O$ is smooth;
\item if $\mathscr{L}$ is analytic, $H\cap O$ is analytic.
\end{itemize}
In the Lorentzian case this is \cite[Thm.\ 17]{minguzzi14d}, with the precise form ``$g\in C^{k,\alpha}\Rightarrow H\in C^{k,\alpha}$''.
\end{theorem}

The assumption $\ell\in C^{2,1}$ is only used through the semi-convexity of $h$ (Prop.\ \ref{scx}).

\begin{proof}
By $\mu^s=0$, $h\in W^{2,1}_{loc}\cap W^{1,\infty}_{loc}$. By (\ref{tdef}) and $\theta=0$, $h$ is a Lipschitz weak solution of the quasi-linear equation in divergence form
\be \label{qle}
\p_i\big(\Phi^i(x,h,\nabla h)\big)=0 ,
\ee
where $\Phi$ is $C^1$ near $\Sigma$ (Lemma \ref{count}). We shall use the matrix
\be \label{aell}
a^{ij}:=\frac{\p\Phi^i}{\p\xi_j}+\lambda\rho^2\mathscr{H}^i\mathscr{H}^j,\qquad \lambda>0.
\ee
It is not symmetric, but on $\Sigma$, locally uniformly in $(x,z)$ and for $\lambda$ large, it satisfies
\be \label{aellb}
a^{ij}\zeta_i\zeta_j=\rho\,\zeta^T\p^2_\xi\hat{\mathscr{H}}\,\zeta+(\zeta\cdot\p_\xi\hat{\mathscr{H}})(\zeta\cdot\p_\xi\rho)+\lambda\rho^2(\zeta\cdot\p_\xi\hat{\mathscr{H}})^2\ge c|\zeta|^2,\quad c>0,
\ee
by (\ref{tpos}) and Finsler's lemma. In what follows $a^{ij}$ is evaluated at $(x,h,\nabla h)$, hence on $\Sigma$.

Step 1 ($C^{1,1}$). Here we use the semi-convexity of $h$. On a ball $B'$ relatively compact in the domain of $h$ there is a constant $m\ge0$ such that $M:=D^2h+m\,\textrm{Id}\ge0$ almost everywhere, where $D^2h\in L^1_{loc}$ is the Hessian of $h$. By the chain rule and (\ref{qle}), and by differentiating the eikonal identity $\hat{\mathscr{H}}(x,h,\nabla h)=0$, we have almost everywhere
\[
\frac{\p\Phi^i}{\p\xi_j}\p_i\p_jh=-\frac{\p\Phi^i}{\p x^i}-\frac{\p\Phi^i}{\p z}\p_ih,\qquad
\mathscr{H}^i\mathscr{H}^j\p_i\p_jh=-\mathscr{H}^i\Big(\frac{\p\hat{\mathscr{H}}}{\p x^i}+\frac{\p\hat{\mathscr{H}}}{\p z}\,\p_ih\Big).
\]
The right-hand sides are bounded, hence $a^{ij}\p_i\p_jh$ is bounded, and so is $a^{ij}M_{ij}$. Since $M$ is symmetric and $M\ge0$, (\ref{aellb}) gives $c\,\textrm{tr}M\le a^{ij}M_{ij}\le C$. Thus $M$, and hence $D^2h$, is bounded on $B'$. As $\mu^s=0$, $D^2h$ is the distributional Hessian of $h$, so $h\in W^{2,\infty}(B')=C^{1,1}(B')$.

Step 2 (linear equation for the derivatives). Let $w=\p_mh$, $1\le m\le n$, a locally Lipschitz function. As $\Phi(x,h,\nabla h)$ is locally Lipschitz, we can differentiate (\ref{qle}) with respect to $x^m$ in the sense of distributions, the derivative of the flux being given almost everywhere by
\[
\p_m\big(\Phi^i(x,h,\nabla h)\big)=\frac{\p\Phi^i}{\p\xi_j}\p_jw+\frac{\p\Phi^i}{\p x^m}+\frac{\p\Phi^i}{\p z}w .
\]
Differentiating the eikonal identity gives, a.e.,
\[
\mathscr{H}^j\,\p_jw=-\Big(\frac{\p\hat{\mathscr{H}}}{\p x^m}+\frac{\p\hat{\mathscr{H}}}{\p z}\,w\Big).
\]
Therefore $w$ is a weak solution of
\be \label{lin}
\p_i\big(a^{ij}\p_jw+b^i\big)=0,
\ee
\[
b^i:=\frac{\p\Phi^i}{\p x^m}+\frac{\p\Phi^i}{\p z}w+\lambda\rho^2\mathscr{H}^i\Big(\frac{\p\hat{\mathscr{H}}}{\p x^m}+\frac{\p\hat{\mathscr{H}}}{\p z}w\Big),
\]
all evaluated at $(x,h,\nabla h)$. The matrix $a^{ij}$ is not symmetric, but (\ref{aellb}) is all the linear theory requires.

Step 3 (bootstrap). The coefficients in (\ref{lin}) involve only first derivatives of $\Phi$ and $\hat{\mathscr{H}}$, i.e.\ they lie in the class $C^{k-2,\alpha}$ of $(x,z,\xi)$ (Lemma \ref{count}).

By Step 1 $\nabla h$ is Lipschitz, so $a^{ij},b^i\in C^{0,\alpha}$. Schauder theory for divergence-form equations with non-symmetric, uniformly elliptic coefficients \cite[Sect.\ 8.11]{gilbarg01} gives $w\in C^{1,\alpha}$, hence $h\in C^{2,\alpha}$. Suppose now that $h\in C^{r,\alpha}$ with $2\le r<k$. Then $\nabla h\in C^{r-1,\alpha}$ and $a^{ij},b^i\in C^{r-1,\alpha}$, and the higher-order version of the same result, obtained by differentiating the equation, gives $w\in C^{r,\alpha}$, hence $h\in C^{r+1,\alpha}$. After a finite number of steps $h\in C^{k,\alpha}$.

For $\ell\in C^k$ use $C^k\subset C^{k-1,\beta}$. For the analytic case use analytic coordinates and an analytic field $V$. The combination of (\ref{qle}) with the differentiated eikonal identity used in Step 1 shows that $h$ solves $a^{ij}(x,h,\nabla h)\p_i\p_jh+c(x,h,\nabla h)=0$ with analytic, uniformly elliptic coefficients near $\Sigma$, and Morrey's theorem applies.
\end{proof}

\begin{remark}[Where each derivative is spent] \label{finreg}
For the whole argument leading to the smoothness of compact Cauchy horizons:
\begin{itemize}
\item completeness of the generators (Thm.\ \ref{cbqy2}): $\ell\in C^{2,1}$;
\item semi-convexity of horizons (Prop.\ \ref{scx}): $\ell\in C^{2,1}$, i.e.\ $C^{1,1}$ spray and light cones;
\item the area theorem (Thms.\ \ref{at1}, \ref{at2}), once the semi-convexity of the horizon is known: $\ell\in C^2$, so that $\Phi\in C^1$ and the $BV$ chain rule applies;
\item non-negativity of $\theta$ (Thm.\ \ref{tpos2}) and compactness (Thm.\ \ref{prop}, Prop.\ \ref{comp}): $\ell\in C^3$. The comparison null hypersurfaces must be $C^2$ (Prop.\ \ref{mmkt}) and satisfy the Riccati equation with continuous $R_v$ (Example \ref{eclr}: $R\in C^{(k-3,0)}$);
\item Theorem \ref{reg}: $\ell\in C^{2,1}$, and then the horizon is $C^{2,\alpha}$ for every $\alpha<1$, or $\ell\in C^{k,\alpha}$ with $k\ge3$, $0<\alpha<1$, and then the horizon is as regular as $\ell$.
\end{itemize}
So the threshold is $\mathscr{L}\in C^{(3,1)}$, the analogue of the $C^3$ metric of \cite{minguzzi14d}, and it comes only from the results of Section \ref{posi}. Theorem \ref{reg} by itself requires one derivative less, because its proof uses just the first derivatives of $\Phi$ on $\Sigma$.
\end{remark}

\begin{remark}[Locally bounded expansion]
In the Lorentzian case \cite[Thm.\ 17]{minguzzi14d} also proves that $\mu^s=0$ and $\theta\in L^\infty_{loc}$ imply $C^{1,1}_{loc}$, via Tolksdorf's theorem. The same is true here for $\ell\in C^{2,1}$: in Step 1 of the previous proof one has just to add the bounded term $\frac{\rho}{a}\theta$ to the right-hand side of the first equation in display. The argument is elementary, since a semi-convex function has Hessian bounded from below, and a bound on its trace with respect to an elliptic matrix provides the bound from above.
\end{remark}

For totally geodesic hypersurfaces the regularity can be improved with an elementary argument, which does not use elliptic theory and includes the integer classes.

\begin{proposition}[Regularity of totally geodesic null hypersurfaces] \label{tgreg}
Let $\ell\in C^{k,\alpha}$ with $2\le k<\infty$ and $\alpha\in[0,1]$, and let $H$ be a $C^2$ totally geodesic null hypersurface. Then $H$ is $C^{k,\alpha}$. In particular, $H$ is smooth if $\ell$ is smooth.
\end{proposition}

\begin{proof}
Choose a cylinder whose slices $x^0=\textrm{const}$ are spacelike, and normalize the lightlike tangent field so that $n^0=1$. The fields $X_i=\p_i+\p_ih\,\p_0$ span $TH$. The components of the equation $D_{X_i}n=\omega(X_i)n$ are $\p_in^\beta+N^\beta_\mu(n)X_i^\mu=\omega(X_i)n^\beta$, where $n^\beta$ is regarded as a function of $x$. For $\beta=0$ we get $\omega(X_i)=N^0_\mu(n)X_i^\mu$. So, recalling that $\ell(n)\propto(-1,\nabla h)$,
\be \label{sysn}
\p_in^\beta=\big(n^\beta N^0_\mu(n)-N^\beta_\mu(n)\big)X_i^\mu,\qquad \p_ih=-\frac{\ell_i(n)}{\ell_0(n)},
\ee
where $N$ and $\ell$ are evaluated at the point $(h(x),x)$. Here $N\in C^{k-2,\alpha}$ (Example \ref{eclr}). Suppose that $h\in C^r$ with $2\le r<k$. Then $n\in C^{r-1}$, the right-hand side of the first equation is $C^{r-1}$, so $n\in C^r$, and the second equation gives $h\in C^{r+1}$. Thus $h\in C^k$ and $n\in C^{k-1}$. Then the right-hand side of the first equation is $C^{k-2,\alpha}$, so $n\in C^{k-1,\alpha}$, and the second equation gives $h\in C^{k,\alpha}$.
\end{proof}

\section{Compact Cauchy horizons} \label{cch}

We can now combine the completeness of the generators proved in Part \ref{partI} with the area theorem and with the results of Sections \ref{posi} and \ref{secreg}. By Theorem \ref{cbqy2} every generator of $H^-(S)$, $S$ a partial Cauchy hypersurface, which is future imprisoned in a compact set is future complete. As this result concerns one generator at a time, it applies to the generators of any compactly generated component of $H^-(S)$, whose compactness is not assumed. It does not require the differentiability of the horizon, and its regularity condition on $g_{\alpha\beta}(x,v)$ is satisfied under the assumption $\mathscr{L}\in C^{(3,1)}$ used below.

By the time dual of the properties (i) and (ii) of Section \ref{compl}, $H^-(S)$ is closed, it does not intersect $S$, and every point of it is the past endpoint of a future inextendible lightlike geodesic contained in $H^-(S)$. Moreover, since $S$ is acausal and edgeless, $H^-(S)$ is an achronal locally Lipschitz topological hypersurface \cite[Thms.\ 2.32, 2.34]{minguzzi17}. In particular, $H^-(S)$ and its components are $C^0$ future null hypersurfaces.

\begin{theorem} \label{main}
Let $(M,\mathscr{L})$ be a Finsler spacetime with $\mathscr{L}\in C^{(k,1),\alpha}$, $3\le k<\infty$, $\alpha\in[0,1)$ (i.e.\ Legendre map in $C^{k,\alpha}$), satisfying the null convergence condition $\textrm{Ric}(v)\ge 0$ for all lightlike $v$. Let $S$ be a partial Cauchy hypersurface and $H$ a compactly generated component of $H^-(S)$. Then $H$ is compact, it is a $C^{k,\alpha}$ hypersurface (smooth if $\mathscr{L}$ is smooth, analytic if $\mathscr{L}$ is analytic), it is generated by future complete lightlike lines, and on $H$
\[
\theta=\sigma^2=\textrm{Ric}(n)=0,\qquad b=\bar\sigma=\bar R=\bar C=0 .
\]
In particular $H$ is a totally geodesic null hypersurface in the sense of Definition \ref{tgdef}, and the null genericity condition fails everywhere on $H$. If $S$ is connected then $H=H^-(S)$ and $S$ is compact.
\end{theorem}

\begin{proof}
By Theorem \ref{cbqy2} the generators are future complete, and by Theorem \ref{tpos2} $\theta\ge0$ at every Alexandrov point. The generators are future imprisoned in a compact set, and $H$ is closed because it is a component of the closed set $H^-(S)$. By Proposition \ref{comp} $H$ is compact. Now apply Theorem \ref{at1} with $D=H$ and $\varphi=1$. As $D$ has no boundary, $\int_H\theta\,\mu_H\le0$, so $\theta=0$ a.e., equality holds in (\ref{area}), and $\mu^s=0$ on $H$. Theorem \ref{reg} gives $H\in C^{2}$, and it gives also the analyticity of $H$ for analytic $\mathscr{L}$. The Raychaudhuri equation (\ref{ray}) and the null convergence condition give $\sigma^2=\textrm{Ric}(n)=0$, so $\bar \sigma=0$, $b=0$, and the shear equation (\ref{shear}) gives $\bar C=0$, hence $\bar R=\bar C+\frac{1}{n-1}\textrm{Ric}(n)\textrm{Id}=0$. (These equations hold along the generators of a $C^2$ null hypersurface by Theorem \ref{prop}.) As $H$ is totally geodesic, Proposition \ref{tgreg} gives $H\in C^{k,\alpha}$. The generators are lines by the Finslerian version of \cite[Thm.\ 2]{minguzzi14d} (no endpoints on a $C^1$ horizon). The last statement is as in \cite[Thm.\ 18]{minguzzi14d}.
\end{proof}

The previous proof clarifies a step of the Lorentzian proof given in \cite[Thm.\ 18]{minguzzi14d}. There the area theorem was applied to $D=H\cap K$, with $K$ suitably enlarged, using the fact that no generator escapes $D$. However, imprisonment means that each generator remains in $K$ after some parameter value, which depends on the generator, and it does not exclude that a generator leaves $K$ and then returns to it. Proposition \ref{comp}, which holds in particular in the Lorentzian case, establishes the compactness of $H$ without using this property.

\begin{corollary} \label{surf}
Under the assumptions of Theorem \ref{main} with $\mathscr{L}$ smooth (as in \cite{minguzzi26d}), suppose in addition that $\chi_\alpha=0$, see (\ref{chi})--(\ref{chib}). Then $\textrm{Ric}_n|_{TH}=0$, $i_n\dd\omega=0$, and $H$ satisfies the standing assumption $(\star)$ of \cite[Sect.\ 5]{minguzzi26d}. Consequently $H$ admits a smooth future-directed lightlike tangent field of constant surface gravity, and all the results of \cite[Sect.\ 5]{minguzzi26d} apply (Riemannian flow of the generators, dichotomy degenerate/non-degenerate, topological restrictions). Since the generators are future complete, $H$ is either degenerate ($\kappa=0$) or non-degenerate with past incomplete generators ($\kappa$ normalizable to $1$).
\end{corollary}

\begin{proof}
$H$ is a smooth totally geodesic null hypersurface with $\textrm{Ric}(n)=0$, so Theorem \ref{chith} gives $\textrm{Ric}_n|_{TH}=0$, equivalently $i_n\dd\omega=0$ by (\ref{dom}). Then apply \cite[Cor.\ 5.8]{minguzzi26d} and the trichotomy stated after it.
\end{proof}

The next subsection clarifies what happens if the condition $\chi_\alpha=0$ is dropped.

\subsection{The surface gravity without the condition $\chi_\alpha=0$} \label{nochi}

In this subsection $\mathscr{L}$ is smooth, and $G=v^\mu\p_{x^\mu}-2G^\mu\p_{v^\mu}$ denotes the spray, regarded as a vector field on $TM\backslash0$ (while $G^\mu$, with an index, denotes its coefficients). For a function $f(x,v)$ on $TM\backslash0$ we define the {\em horizontal and vertical differentials}
\be \label{dhv}
d^Hf:=\frac{\delta f}{\delta x^\mu}\,\dd x^\mu, \qquad d^Vf:=\frac{\p f}{\p v^\mu}\,\dd x^\mu ,
\ee
where $\frac{\delta}{\delta x^\mu}=\frac{\p}{\p x^\mu}-N^\nu_\mu\frac{\p}{\p v^\nu}$. They are $v$-dependent 1-forms on $M$. If $f$ depends only on $x$ then $d^Hf=\dd f$ and $d^Vf=0$. We shall also need the dynamical derivative $\nabla_G$ of a $v$-dependent 1-form along $G$, $(\nabla_G\alpha)_\mu=G(\alpha_\mu)-N^\nu_\mu\alpha_\nu$ (along an affinely parametrized geodesic $\eta$ this is $\tilde D_{\dot\eta}$, and on the support $n$ of a field it is $\tilde D_n$ provided $D_nn=0$). From $[\p_{v^\mu},G]=\frac{\delta}{\delta x^\mu}-N^\nu_\mu\p_{v^\nu}$ we get the commutation rule
\be \label{comm}
d^V(Gf)=\nabla_G(d^Vf)+d^Hf .
\ee
Let
\[
I_\alpha(x,v):=\frac{\p}{\p v^\alpha}\ln\sqrt{-\det g_v}=\tfrac12\, g^{\beta\gamma}\frac{\p}{\p v^\alpha}g_{\beta\gamma}
\]
be the mean Cartan torsion, and let
\[
J:=\nabla_GI, \qquad J_\alpha=g^{\beta\gamma}L_{\alpha\beta\gamma},
\]
be the mean Landsberg tensor. By homogeneity $I_\alpha v^\alpha=0$, and since $\nabla_Gv=0$ we have also $J_\alpha v^\alpha=0$.

\begin{lemma} \label{chis}
Let $\rho_0(x)$ be a positive smooth density on a coordinate neighborhood, and let $\tau:=\ln(\sqrt{-\det g_v}/\rho_0)$, so that $d^V\tau=I$. Then
\[
S:=G\tau=N^\mu_\mu-v^\mu\p_\mu\ln\rho_0,\qquad 2\chi=\nabla_G(d^VS)-d^HS.
\]
\end{lemma}

The function $S$ is known as the {\em $S$-curvature}, and the second formula is well known in positive definite Finsler geometry. We include a proof for completeness.

\begin{proof}
From $\nabla_Gg=0$, namely $G(g_{\alpha\beta})=N^\mu_\alpha g_{\mu\beta}+N^\mu_\beta g_{\alpha\mu}$, we get by taking the trace $G\ln\sqrt{-\det g_v}=N^\mu_\mu$. This gives the first formula. For a function $\varphi(x)$ we have by (\ref{comm}) $d^V(G\varphi)=\dd\varphi$ and
\[
(\nabla_G\dd\varphi)_\alpha=v^\mu\p_\mu\p_\alpha\varphi-N^\mu_\alpha\p_\mu\varphi=\frac{\delta}{\delta x^\alpha}(v^\mu\p_\mu\varphi)=(d^H(G\varphi))_\alpha ,
\]
so the right-hand side of the second formula does not depend on $\rho_0$, and we can replace $S$ by $F:=N^\mu_\mu$. By (\ref{nsp}), $\frac{\delta}{\delta x^\alpha} v^\nu=-N^\nu_\alpha$ and $N^\gamma_\nu v^\nu=2G^\gamma$, we have
\[
R^\gamma_{\ \alpha\nu}v^\nu=2\frac{\delta}{\delta x^\alpha}G^\gamma+N^\gamma_\mu N^\mu_\alpha-G(N^\gamma_\alpha).
\]
We differentiate with respect to $v^\gamma$, using $[\p_{v^\gamma},\frac{\delta}{\delta x^\alpha}]=-(\p_{v^\gamma}N^\mu_\alpha)\p_{v^\mu}$, the expression of $[\p_{v^\gamma},G]$ given above, and $\p_{v^\gamma}N^\gamma_\mu=\p_{v^\mu}F$. The terms $N\,\p_vN$ cancel and we get
\[
\frac{\p}{\p v^\gamma}\big(R^\gamma_{\ \alpha\nu}v^\nu\big)=2\frac{\delta F}{\delta x^\alpha}-(\nabla_Gd^VF)_\alpha-\frac{\delta}{\delta x^\gamma}N^\gamma_\alpha .
\]
Since $-2\chi_\alpha$ is this expression minus $R^\gamma_{\ \alpha\gamma}=\frac{\delta}{\delta x^\alpha}F-\frac{\delta}{\delta x^\gamma}N^\gamma_\alpha$, we conclude $-2\chi=d^HF-\nabla_Gd^VF$.
\end{proof}

Let $H$ be a smooth totally geodesic null hypersurface, let $n$ be a smooth future-directed lightlike tangent field, and let $I_n$ and $J_n$ be the mean Cartan torsion and the mean Landsberg tensor at the support vector $n$. We denote with $j$ the restriction of the latter to $H$, that is, the 1-form on $H$
\be \label{zetai}
j:=J_n\big|_{TH}.
\ee

\begin{lemma} \label{xil}
The 1-form $j$ does not depend on the choice of $n$, and $j(n)=0$. Moreover,
\be \label{mlan}
j=\big(\tilde D_nI_n+\kappa I_n\big)\big|_{TH},
\ee
where $\kappa$ is the surface gravity of $n$, that is, the function on $H$ defined by $D_nn=\kappa n$ (Section \ref{stg}). It is not assumed to be constant.
\end{lemma}

\begin{proof}
$I$ is positively homogeneous of degree $-1$, so $J=\nabla_GI$ is positively homogeneous of degree zero, and $J_{e^fn}=J_n$. The second statement follows from $J_\alpha v^\alpha=0$. Finally, $D_nn=\kappa n$ implies that the components of $\tilde D_nI_n$ are those of $J_n$ plus $\kappa\, v^\nu\frac{\p}{\p v^\nu}I_\alpha|_n=-\kappa (I_n)_\alpha$.
\end{proof}

In particular, $j=0$ in the spaces with vanishing mean Landsberg tensor, e.g.\ in Berwald spaces, such as the Finsler $pp$-waves of \cite{fuster16}.

\begin{theorem} \label{ricj}
Let $H$ be a smooth totally geodesic null hypersurface. Then $\chi_n|_{TH}=\frac12\mathcal{L}_nj$. If the null convergence condition holds then
\be \label{ricjf}
\textrm{Ric}_n|_{TH}=i_n\dd\omega=\tfrac12\,\mathcal{L}_nj .
\ee
Hence the 1-form $\tilde\omega:=\omega-\frac12j$ satisfies
\[
\tilde\omega(n)=\kappa,\qquad i_n\dd\tilde\omega=0,\qquad \tilde\omega\mapsto\tilde\omega+\dd f\ \textrm{ under } n\mapsto e^fn .
\]
\end{theorem}

\begin{proof}
All the terms in the first two formulas are multiplied by $e^f$ under $n\mapsto e^fn$: for $\chi$ and $\textrm{Ric}_v$ this is homogeneity, for $i_n\dd\omega$ it holds because $\dd\omega$ is unchanged, and for $\mathcal{L}_nj$ it follows from Lemma \ref{xil}, since $\mathcal{L}_{e^fn}j=e^f\mathcal{L}_nj+j(n)\dd f$. So it suffices to prove them near a point of a generator segment, with $n$ affinely parametrized there ($\kappa=0$).

By (\ref{comm}) $d^VS=J+d^H\tau$, thus by Lemma \ref{chis}
\[
2\chi=\nabla_GJ+\nabla_G(d^H\tau)-d^HS.
\]
Let $Y\in TH$. Since $S(v)=d^H\tau_v(v)$ and the horizontal derivative of the support vanishes, $d^HS|_n(Y)=(\nabla^H_Yd^H\tau)(n)$. Also $(\nabla_Gd^H\tau)|_n(Y)=(\nabla^H_nd^H\tau)(Y)$. By (\ref{nsp}) $(\nabla^H_nd^H\tau)(Y)-(\nabla^H_Yd^H\tau)(n)=d^V\tau|_n(R^N_n(Y,n))=I_n(R_n(Y))$, which vanishes because $R_n(Y)\propto n$ ($\bar R=0$) and $I_n(n)=0$. Therefore, as $\kappa=0$, $2\chi_n(Y)=(\tilde D_nJ_n)(Y)$. Extend $Y$ with $[n,Y]=0$ along $H$. Then $\tilde D_nY=D_Yn=\omega(Y)n$, and as $j(n)=0$, $(\tilde D_nJ_n)(Y)=\p_n(j(Y))-j(\omega(Y)n)=(\mathcal{L}_nj)(Y)$. This proves the first claim.

Under the null convergence condition the function $\textrm{Ric}$ is $\ge0$ on the future light cone at $p\in H$ and vanishes at $n$, so $d^V\textrm{Ric}|_n\propto g_n(n,\cdot)$ (this is the argument of \cite[Thm.\ 4.9]{minguzzi26d}). Then (\ref{chib}) gives $\textrm{Ric}_n|_{TH}=\chi_n|_{TH}$, and (\ref{ricjf}) follows from (\ref{dom}). Finally, $\tilde\omega(n)=\omega(n)=\kappa$, by Cartan's formula $i_n\dd j=\mathcal{L}_nj-\dd(j(n))=\mathcal{L}_nj$, so $i_n\dd\tilde\omega=0$, and the gauge behaviour follows from that of $\omega$ and the invariance of $j$.
\end{proof}

The reduction of \cite[Thm.\ 4.12, 4.13]{minguzzi26d} to the Lorentzian space $(U,g_n)$ uses the fact that $\omega$ is the rotation form of $H$ in $(U,g_n)$. The Lorentzian metric can be modified off $H$ so that its rotation form becomes $\tilde\omega$.

\begin{lemma} \label{modg}
Let $H$ be a smooth totally geodesic null hypersurface of a Lorentzian manifold $(U,g)$, with rotation form $\omega$ ($\nabla_Xn=\omega(X)n$ for $X\in TH$), and let $\alpha$ be a smooth 1-form on $H$ with $\alpha(n)=0$. Then, on a smaller neighborhood of $H$, there is a Lorentzian metric $\hat g$ with $\hat g=g$ on $TM|_H$, such that $H$ is a totally geodesic null hypersurface of $(U,\hat g)$ with the same $n$, the same quotient metric $h$, the same surface gravity, and rotation form $\hat\omega=\omega+\alpha$.
\end{lemma}

\begin{proof}
Let $x$ be a local defining function of $H$ and $N$ a $g$-null vector field along $H$ with $g(n,N)=-1$; normalize $x$ by $\p_Nx=1$ on $H$ (this can be done globally on a neighborhood of $H$ using a transverse vector field). Let $\hat g=g+x\,\sigma$ with $\sigma$ a smooth symmetric tensor, so $\hat g=g$ on $H$; then $\hat g$ is Lorentzian near $H$, $H$ is $\hat g$-null with normal $n$, and $h$ is unchanged. In the Koszul formula for $2\hat g(\hat\nabla_Xn,Z)$ with $X\in TH$ and $Z$ arbitrary, the terms coming from $x\sigma$ are derivatives of $x\sigma$; on $H$ only the derivative in the direction $Z$ survives, since $X,n$ are tangent to $H$, where $x\sigma=0$. That derivative equals $-(\p_Zx)\sigma(X,n)$. For $Z\in TH$ it vanishes, so $\hat g(\hat\nabla_Xn,Z)=g(\nabla_Xn,Z)=0$, and $H$ is still totally geodesic. For $Z=N$ we get $\hat\omega(X)=-\hat g(\hat\nabla_Xn,N)=\omega(X)+\frac12\sigma(X,n)$. Choose $\sigma$ with $\sigma(X,n)=2\alpha(X)$ for $X\in TH$ (possible since $\alpha(n)=0$ is compatible with symmetry; e.g.\ $\sigma=2(\bar\alpha\otimes\ell+\ell\otimes\bar\alpha)$ with $\ell$ an extension of $-g(N,\cdot)$ and $\bar\alpha$ an extension of $\alpha$ vanishing on $N$). Then $\hat\omega=\omega+\alpha$ and $\hat\kappa=\hat\omega(n)=\kappa$.
\end{proof}

\begin{theorem}[Constant surface gravity] \label{sgn}
Under the assumptions of Theorem \ref{main} with $\mathscr{L}$ smooth, $H$ admits a smooth future-directed lightlike tangent field of constant surface gravity, and the results of \cite[Sect.\ 5]{minguzzi26d} hold, each under its own additional hypotheses, with $\omega$ replaced by $\tilde\omega=\omega-\frac12j$. Since the generators are future complete, either $\kappa=0$ (degenerate case) or $\kappa$ can be normalized to $1$ and the generators are past incomplete.
\end{theorem}

\begin{proof}
By Theorem \ref{main}, $H$ is smooth, compact and totally geodesic. Apply Lemma \ref{modg} to $(U,g_n)$ with $\alpha=-\frac12j$, obtaining $(U,\hat g)$ in which $H$ is a compact totally geodesic null hypersurface with rotation form $\tilde\omega$. By Theorem \ref{ricj} and the Lorentzian identity $\textrm{Ric}^{\hat g}(n,Y)=\dd\tilde\omega(n,Y)$ for $Y\in TH$ \cite[Lemma 3]{minguzzi21} (see \cite[Thm.\ 4.15]{minguzzi26d}), we have $\textrm{Ric}^{\hat g}(n,\cdot)|_{TH}=0$. So the Lorentzian results \cite[Thm.\ 4, Cor.\ 2]{minguzzi25d} apply to $H\subset(U,\hat g)$. Indeed, as stated explicitly in \cite[Sect.\ 1 and the remark before the proof of Thm.\ 6]{minguzzi25d}, the null energy condition enters those results only through $\textrm{Ric}(n,\cdot)|_{TH}=0$, equivalently $i_n\dd\omega=0$, obtained from \cite[Cor.\ 1]{minguzzi25d}. This includes the dichotomy and the relation between $\int\kappa$ and completeness of the generators taken from \cite{minguzzi21} \cite[Thm.\ 1]{minguzzi25d}. The remaining hypotheses are that the spacetime is smooth and that $H$ is a smooth, connected, compact, totally geodesic null hypersurface, a {\em horizon} in the sense of \cite[Def.\ 1]{minguzzi25d}. Orientability is not needed \cite[Prop.\ 3]{minguzzi25d}. All of these hold for $H\subset(U,\hat g)$: $\hat g$ is smooth as $\mathscr{L}$ is, $H$ is a component, and $i_n\dd\tilde\omega=0$ holds by Theorem \ref{ricj}. They are expressed in terms of $n$, $\kappa$, $h$, the flow of the generators and their affine parametrization, all of which coincide for $\hat g$, $g_n$ and $\mathscr{L}$ (Lemma \ref{modg} and \cite[Thm.\ 4.12]{minguzzi26d}). The last statement follows from the trichotomy after \cite[Cor.\ 5.8]{minguzzi26d}.
\end{proof}

We show that in general $\textrm{Ric}_n|_{TH}\ne0$. Thus the condition $\chi_\alpha=0$, though unnecessary for the constancy of the surface gravity, cannot be dropped in Theorem \ref{chith}, not even for compact Cauchy horizons.

\begin{example} \label{exric}
Let $M=(-\varepsilon,\varepsilon)\times\mathbb{T}^2$ with coordinates $(u,s,y)$, $s$ and $y$ having period $2\pi$. For $\eta\in\mathbb{R}$ let
\[
c=\eta\cos s,\qquad b=\tfrac12(c'+c)=\tfrac{\eta}{2}(\cos s-\sin s),\qquad a=\tfrac{\eta^2}{4}(\cos2s-\sin2s),
\]
\[
\mathscr{L}=-\dot u\dot s+\Big(u-\frac{u^2}{2}\Big)\dot s^2+\frac12\big(1-u^2+a(s)u\big)\dot y^2+u\,b(s)\,\dot y\dot s+\frac{c(s)}{6}\,\frac{\dot y^3}{\dot s}\,\Xi ,
\]
where $\Xi=\Xi_1(\dot y/\dot s)\,\Xi_1(\dot u/\dot s)$, and $\Xi_1\colon\mathbb{R}\to[0,1]$ is smooth with compact support and equal to 1 in a neighborhood of $0$. The last term is understood to vanish for $\dot s=0$, so $\mathscr{L}$ is smooth on $TM\backslash0$. For small $\varepsilon$ and $|\eta|$ it is a Finsler Lagrangian, and we take as future cone that containing $n=\p_s$ at $u=0$.

{\em Horizon.} For small $\varepsilon$ and $|\eta|$ every future-directed causal vector at a point with $u>0$ satisfies $\dot u>0$. So $u$ is a time function on $\{u>0\}$ with compact level sets, $S=\{u=\varepsilon/2\}$ is a compact spacelike hypersurface, and $H=\{u=0\}=H^-(S)$ is a compact Cauchy horizon. Its generators are the closed curves $y=\textrm{const}$. At $n=\p_s$ one computes $D_nn=n$, $D_{\p_y}n=\frac{b}{2}n$, so $H$ is totally geodesic with $\kappa=1$ and $\omega=\dd s+\frac{b}{2}\dd y$. By (\ref{dom})
\[
\textrm{Ric}_n(\p_y)=\dd\omega(n,\p_y)=\tfrac12b'=-\tfrac{\eta}{4}(\sin s+\cos s),
\]
which does not vanish identically for $\eta\ne0$. In agreement with (\ref{ricjf}), $I_n(\p_y)=\frac c2$, $j=\frac12(c'+c)\dd y=b\,\dd y$. Observe that $\tilde\omega=\dd s$.

{\em Null convergence condition.} For $\eta=0$ the metric is the warped product of a 2-dimensional Lorentzian metric with the circle, with warping function $E(u)=\sqrt{1-u^2}$. With $f=-2u+u^2$ (so that $f=g^{uu}$) its Ricci scalar on lightlike vectors is
\[
\textrm{Ric}(v)=-\frac{E''}{E}\,\dot u^2+\Big(E^2-\tfrac12EE'f'-EE''f\Big)\dot y^2 .
\]
For small $\varepsilon$ both coefficients are positive, so $\textrm{Ric}(v)>0$ unless $\dot u=\dot y=0$, which for a lightlike vector implies $u=0$ and $v\propto n$. Near these directions the lightlike vectors with $\dot s=1$ are parametrized by $(u,s,y,p)$, $p=\dot y$, and since $\dot u=u+\frac12(p^2-u^2)+\ldots$, we have $\textrm{Ric}=p^2+u^2+\ldots$, where the dots denote terms of higher order in $(u,p)$. For $\eta\ne0$ a direct calculation gives, at $u=p=0$,
\begin{align*}
\textrm{Ric}&=0,\qquad \frac{\p}{\p p}\textrm{Ric}=b'-\tfrac12(c''+c')=0,\\
\frac{\p}{\p u}\textrm{Ric}&=\tfrac12\big(2bb'+2b'c'+cb''+cb'-a''-a'\big)=0,
\end{align*}
by the choice of $b$ and $a$. As $\eta\to0$ the function $\textrm{Ric}$, restricted to the bundle of the future lightlike directions over $\{|u|\le\varepsilon\}$, which is compact and depends smoothly on $\eta$, converges in $C^2$ to that for $\eta=0$ (near $n$ the directions of the different bundles are identified through the coordinates $(u,s,y,p)$). Near $u=p=0$ it vanishes together with its first derivatives in $(u,p)$, and its Hessian in $(u,p)$ stays positive definite, so $\textrm{Ric}\ge0$ there. Elsewhere it remains positive. So the null convergence condition holds for $|\eta|$ small.
\end{example}

\subsection{Killing horizons} \label{kill}

A vector field $k$ on $M$ is {\em Killing}, in the sense of Knebelman \cite{knebelman29} (see also \cite{caponio18}), if its local flow $\phi_t$ preserves the Finsler Lagrangian, $\mathscr{L}(\phi_{t*}v)=\mathscr{L}(v)$. In this subsection $\mathscr{L}$ and $k$ are smooth. Differentiating twice with respect to $v$ we get
\be \label{kil}
g_{\phi_{t*}v}(\phi_{t*}X,\phi_{t*}Y)=g_v(X,Y).
\ee
We say that a connected $C^2$ null hypersurface $H$ is a {\em Killing horizon} if there is a Killing field $k$ which on $H$ is lightlike, future-directed and tangent to $H$; in particular it does not vanish on $H$. (If $-k$ is future-directed, replace $k$ with $-k$, which is also Killing.) No compactness is required. Observe that it does not suffice to demand that $k$ be tangent to $H$. For instance, the rotations of Minkowski spacetime are generated by fields which are tangent to the light cones, and these are not totally geodesic.

\begin{proposition} \label{kiltg}
Every Killing horizon is totally geodesic, that is, there is a 1-form $\omega$ on $H$ such that $D_Xk=\omega(X)k$ for every $X\in TH$.
\end{proposition}

\begin{proof}
The local flow of $k$ preserves $H$ because $k$ is tangent to it, and $\phi_{t*}k=k$. Thus (\ref{kil}) with $v=k$ and $X,Y\in TH$ gives $\mathcal{L}_k\hat g=0$, where $\hat g=g_k|_{TH\times TH}$. This is condition (ii) of Proposition \ref{tgeq} with $n=k$.
\end{proof}

The proof uses only the equation $\mathcal{L}_kg_k=0$ on $TH$, which is weaker than the Killing condition, see the comments after \cite[Thm.\ 5.17]{minguzzi26d}. In the Lorentzian case the result is well known, see e.g.\ \cite[footnote 1]{minguzzi25d}.

\begin{theorem}[Constant surface gravity of Killing horizons] \label{kilsg}
Let $H$ be a smooth Killing horizon with Killing field $k$, and let $\kappa$ be its surface gravity, $D_kk=\kappa k$. Then $\chi_k|_{TH}=0$ and
\be \label{kilk}
\dd\kappa=-i_k\dd\omega=-\textrm{Ric}_k|_{TH}.
\ee
If the null convergence condition holds, then $\textrm{Ric}_k|_{TH}=0$ and $\kappa$ is constant on $H$.
\end{theorem}

\begin{proof}
The 1-forms $\omega$ and $j$ on $H$ are determined by $\mathscr{L}$ and by the tangent field $n=k$ through natural constructions. Since the flow of $k$ preserves $\mathscr{L}$, $H$ and $k$, we have $\mathcal{L}_k\omega=0$ and $\mathcal{L}_kj=0$. The former equation and $\kappa=\omega(k)$ give $\dd\kappa=\dd\, i_k\omega=\mathcal{L}_k\omega-i_k\dd\omega=-i_k\dd\omega$, and $i_k\dd\omega=\textrm{Ric}_k|_{TH}$ by (\ref{dom}). The latter equation and Theorem \ref{ricj}, which does not require compactness, give $\chi_k|_{TH}=\frac12\mathcal{L}_kj=0$ and, under the null convergence condition, $\textrm{Ric}_k|_{TH}=\frac12\mathcal{L}_kj=0$. As $H$ is connected, $\kappa$ is constant.
\end{proof}

Hence for Killing horizons the condition $\chi_\alpha=0$ is not needed, as the components of $\chi_\alpha$ which matter vanish by symmetry. In the Lorentzian case the constancy of surface gravity on Killing horizons is a classical result, usually derived under the dominant energy condition, see \cite[Prop.\ 4.3.11]{chrusciel20}. The sufficiency of the null convergence condition was pointed out in \cite[Remark 1]{minguzzi25d}.

\subsection{Physical consequences: the zeroth law} \label{phys}

Although $\textrm{Ric}_n|_{TH}$ does not vanish in general, on compact horizons it has zero mean along the generators. This observation is not used in the proofs of this work, but it helps to interpret Theorem \ref{ricj}. Assume the null convergence condition, let $H$ be a smooth compact totally geodesic null hypersurface with smooth future-directed lightlike tangent field $n$, and let $\varphi_s\colon H\to H$ be the flow of $n$, which is complete because $H$ is compact. By (\ref{ricjf}) $\varphi_r^*(\textrm{Ric}_n|_{TH})=\frac12\varphi_r^*\mathcal{L}_nj=\frac12\frac{\dd}{\dd r}\varphi_r^*j$, hence
\be \label{zmean}
\int_0^s\varphi_r^*(\textrm{Ric}_n|_{TH})\,\dd r=\tfrac12\big(\varphi_s^*j-j\big).
\ee
Since $j(n)=0$ and $\mathcal{L}_nh=0$, the $h$-norm of the right-hand side is bounded by $\max_H\Vert j\Vert_h$ for every $s$. Dividing by $s$, we get that the mean of $\varphi_r^*(\textrm{Ric}_n|_{TH})$ over $[0,s]$ converges to zero, uniformly on $H$, for $s\to\pm\infty$. In other words, given $p\in H$ and $Y_0\in T_pH$, let us transport $Y_0$ along the generator through $p$ with the flow, $Y(s):=(\varphi_s)_*Y_0$. Then the function $s\mapsto\textrm{Ric}_n(Y(s))$ has zero mean. Here $Y$ is a field along the curve $s\mapsto\varphi_s(p)$. It need not be periodic if the generator is closed, and it need not come from an invariant vector field on $H$.

\begin{remark}
In some contexts the surface gravity can be interpreted as a temperature, and its constancy expresses the zeroth law of thermodynamics. In \cite[Sect.\ 6]{minguzzi26d} the author used the constancy of surface gravity on compact horizons as a criterion to select the gravitational equations of Finslerian gravity. The possibility that $\chi_\alpha=0$ might not be required was contemplated at the beginning of that section, but at its end \cite[Sect.\ 6, item (i)]{minguzzi26d} it was argued that, if the constancy of surface gravity has to follow from the null convergence condition, then the equation $\chi_\alpha=0$ must be imposed, also in the presence of matter. Theorem \ref{sgn} shows that the latter conclusion has to be revised. The null convergence condition is sufficient by itself, as in the Lorentzian case \cite{minguzzi25d}. By Theorem \ref{kilsg} the same is true for Killing horizons, compact or not, which is the case of interest for stationary black holes. This has the following consequences.
\begin{itemize}
\item[(a)] Suppose that the gravitational equations imply $\textrm{Ric}(v)=8\pi T_v(v)$ for every lightlike $v$, where $T_v$ is the velocity-dependent energy-momentum 1-form. Then the null energy condition $T_v(v)\ge0$ implies the constancy of surface gravity on compactly generated Cauchy horizons, whatever the other components of the equations are. In particular, in vacuum the equation $\textrm{Ric}(v)=0$, proposed in \cite{rutz93,li14}, suffices, with no need to add $\chi_\alpha=0$. The family of vectorial equations found in \cite[Thm.\ 6.3]{minguzzi26d} on the basis of the dominant energy condition is sufficient for this purpose, but it is not necessary.
\item[(b)] Therefore, the validity of the zeroth law supports the relation between $\textrm{Ric}(v)$ and the energy density on lightlike vectors, but it does not discriminate between theories which share it. In this sense the zeroth law is a robust property of Finslerian gravity.
\item[(c)] The equation $\chi_\alpha=0$, and similarly the equations of \cite[Thm.\ 6.3]{minguzzi26d} under the dominant energy condition, lead to the stronger property $\textrm{Ric}_n|_{TH}=0$, equivalently $\mathcal{L}_nj=0$. It is this property, rather than the constancy of surface gravity, that distinguishes them. If $\textrm{Ric}_n|_{TH}$ is interpreted as a flux of momentum through the horizon, then in the other theories this flux can be different from zero, but by (\ref{zmean}) on compact horizons it has zero mean along every generator. The arguments in favor of $\chi_\alpha=0$ based on its algebraic consequences \cite[Remark 4.11]{minguzzi26d} are not affected.
\end{itemize}
The spacetime of Example \ref{exric} does not satisfy $\textrm{Ric}(v)=0$ off the horizon. We do not know whether the vacuum equation $\textrm{Ric}(v)=0$ for every lightlike $v$ implies $\textrm{Ric}_n|_{TH}=0$ on compact horizons.
\end{remark}

\section[The weighted case]{The weighted case: Bakry-\'Emery null convergence condition and $\epsilon$-range} \label{secw}

We now replace the null convergence condition by its weighted (Bakry-\'Emery) version of \cite{lu19,lu20}. The comparison geometry of weighted Finsler spacetimes includes singularity theorems \cite{lu19}, comparison theorems with $\epsilon$-range \cite{lu20} and timelike splitting theorems \cite{lu20b,caponio26}. The latter were first obtained under a Berwald-type assumption \cite{lu20b}, which was removed in \cite{caponio26} through an elliptic $p$-d'Alembertian argument. Timelike lower bounds on the weighted Ricci curvature have been related to optimal transport in \cite{braun24}. Here we only need the null part of this theory, along the generators of the horizon. Let $\psi\colon \mathcal{C}\to\mathbb{R}$ be a weight, positively homogeneous of degree zero, on the bundle $\mathcal{C}\subset TM\backslash 0$ of the future-directed causal vectors. We assume that it is smooth, or of the differentiability specified below, up to the boundary, so that it can be extended with the same differentiability to a neighborhood of $\mathcal{C}$. The results do not depend on the extension. Along a causal geodesic $\eta$ write $\psi_\eta(t):=\psi(\dot\eta(t))$. For $N\in\mathbb{R}\backslash\{n\}$ the weighted Ricci curvature is
\[
\textrm{Ric}_N(v):=\textrm{Ric}(v)+\psi_\eta''(0)-\frac{\psi'_\eta(0)^2}{N-n},\qquad \dot\eta(0)=v,
\]
with the limits $\textrm{Ric}_\infty=\textrm{Ric}+\psi''_\eta$ and, for $N=n$, $\textrm{Ric}_{N=n}(v)=\textrm{Ric}(v)+\psi''_\eta(0)$ if $\psi'_\eta(0)=0$, $-\infty$ otherwise \cite[Def.\ 4.1]{lu19}. (Not to be confused with the Ricci 1-form $\textrm{Ric}_n$ at the lightlike field $n$.) We say that the {\em null $N$-convergence condition} holds if $\textrm{Ric}_N(v)\ge0$ for every lightlike $v$. Along a lightlike geodesic the $\epsilon$-parameter is $\tau_\epsilon=\int e^{\frac{2(\epsilon-1)}{n-1}\psi_\eta(t)}\dd t$ and the null $\epsilon$-range is \cite[Prop.\ 6.3]{lu19}
\be \label{erange}
\epsilon=0\ \textrm{ if } N=1,\qquad |\epsilon|<\sqrt{\tfrac{N-1}{N-n}}\ \textrm{ if } N\in(-\infty,1)\cup[n,+\infty],
\ee
where the last bound has to be read as $\epsilon\in\mathbb{R}$ for $N=n$ and as $|\epsilon|<1$ for $N=+\infty$. Recall that $\epsilon=1$ is admissible only for $N\in[n,+\infty)$.

\subsection{Weighted expansion and weighted area theorem}

For a $C^2$ null hypersurface we define the {\em weighted expansion}
\be \label{wexp}
\theta_\psi:=\theta-\p_n\psi(n),
\ee
which, like $\theta$, gets multiplied by $e^f$ under $n\to e^f n$ (because $\psi$ is 0-homogeneous). For an affinely parametrized generator, $\theta_\psi$ is, up to the positive factor $e^{\frac{2(1-\epsilon)}{n-1}\psi_\eta}$, the $\epsilon$-expansion $\theta_\epsilon$ of \cite[Sect.\ 6]{lu19}, whose sign therefore does not depend on $\epsilon$. Using (\ref{dive}) with $\varphi=e^{-\psi(n)}\phi$ we get
\be \label{wdive}
\p_i\Big(\phi\, e^{-\psi(n)}\tilde n^i\frac{\rho}{a}\Big)=\big(\phi\theta_\psi+\p_n\phi\big)\,e^{-\psi(n)}\frac{\rho}{a},
\ee
so that the natural objects are the {\em weighted volume} $e^{-\psi(n)}\mu_H$ and the {\em weighted area} $e^{-\psi(n)}\sigma$ (the latter is the area form induced on sections by the measure $m_n=e^{-\psi(n)}\textrm{vol}_{g_n}$ of \cite[Sect.\ 4]{lu19}).

In the $C^0$ case we consider the weighted flux
\begin{align*}
v_\psi^i(x)&:=\Phi^i_\psi(x,h(x),\nabla h(x)),\qquad \Phi_\psi:=e^{-\hat\psi}\,\Phi,\\
\hat\psi(x,z,\xi)&:=\psi\big((z,x),\mathscr{H}^\mu(x,z,\xi)\p_\mu\big),
\end{align*}
and define $\theta_\psi\in L^1_{loc}$ through the absolutely continuous part:
\[
[\p_iv^i_\psi]^a=e^{-\hat\psi}\tfrac{\rho}{a}\,\theta_\psi\,\mathcal{L}^n .
\] Note that $\Phi_\psi$ is again of the form $\rho_\psi\,\p_\xi\hat{\mathscr{H}}$, with $\rho_\psi:=e^{-\hat\psi}\rho>0$, so everything said about $\Phi$ applies to $\Phi_\psi$ with $\rho$ replaced by $\rho_\psi$. In particular Proposition \ref{alex} holds and at Alexandrov points $\theta_\psi$ is given by (\ref{wexp}), where $\p_n\psi(n)$ is the derivative of $\psi$ along the generator.

\begin{proposition}[Sign of the weighted singular part] \label{wsing}
$[\p_iv^i_\psi]^s\ge0$, with equality on a Borel set $B$ iff $\mu^s(B)=0$, and the estimate {\em (\ref{quant})} holds for $[\p_iv^i_\psi]^s$. On the jump set the density is $e^{-\psi(n^+)}\sigma_{n^+}+e^{-\psi(n^-)}\sigma_{n^-}$.
\end{proposition}

\begin{proof}
The proof of Proposition \ref{sing} uses only that $\Phi$ is of the form $\rho\,\p_\xi\hat{\mathscr{H}}$ with $\rho>0$, thus it applies to $\Phi_\psi=\rho_\psi\,\p_\xi\hat{\mathscr{H}}$. The two positive terms in the jump density are the weighted area elements of the two sheets.
\end{proof}

\begin{theorem}[Weighted area theorem] \label{wat}
Under the assumptions of Theorem \ref{at1},
\be
\int_D[\phi\,\theta_\psi+\p_n\phi]\,e^{-\psi(n)}\mu_H\le|A_\psi(\p_+D,\phi)|-|A_\psi(\p_-D,\phi)|,
\ee
where $A_\psi$ is the area functional built from $v_\psi$, with equality iff $\mu^s(D^{(1)})=0$. The analogue of Theorem \ref{at2} holds with the crease term $\int_{\Sigma_1\cap D^{(1)}}\phi\,(e^{-\psi(n^+)}\sigma_{n^+}+e^{-\psi(n^-)}\sigma_{n^-})$.
\end{theorem}

\begin{proof}
As for Theorem \ref{at1}, using $v_\psi\in BV_{loc}\cap L^\infty_{loc}$ (chain rule) and Proposition \ref{wsing}.
\end{proof}

Likewise, Theorem \ref{at3} and Corollary \ref{amon} hold with $v_\psi$, $\theta_\psi$ and the weighted areas $e^{-\psi(n)}\sigma$, with the same proofs, Theorem \ref{wpos} replacing Theorem \ref{tpos2}.

\begin{theorem} \label{wpos}
Suppose that the null $N$-convergence condition holds for some $N\in(-\infty,1]\cup[n,+\infty]$. Let $H$ be an achronal past horizon whose generators are future $\epsilon$-complete for some $\epsilon$ in the null $\epsilon$-range (\ref{erange}). Then $\theta_\psi\ge0$ at every Alexandrov point, hence almost everywhere.
\end{theorem}

\begin{proof}
As in Theorem \ref{tpos2}: at an Alexandrov point with $\theta_\psi<0$ the comparison null hypersurface $N$ shares the generator $\gamma$ with $H$, hence has the same $\psi_\gamma$, and its $\epsilon$-expansion at $p$ is negative. By \cite[Cor.\ 6.5]{lu19} (applied to the Lagrange tensor field of $N$ along $\gamma$) there is a focal point to the future of $p$ on $\gamma$, contradicting achronality.
\end{proof}

Lemma \ref{flow}(c) and Proposition \ref{comp} hold also with $\theta$ and $\mu_H$ replaced by $\theta_\psi$ and $e^{-\psi(n)}\mu_H$, with the same proofs. Indeed, by (\ref{wdive}) on a $C^2$ null hypersurface $\mathcal{L}_n(e^{-\psi(n)}\mu_H)=\theta_\psi\,e^{-\psi(n)}\mu_H$, so (\ref{jac}) holds with $\theta_\psi$ in place of $\theta$ for the Jacobian relative to the weighted volume.

\begin{remark}[Completeness] \label{wcomp}
If $H$ is compactly generated, every generator eventually stays in a compact set $K$, and $\psi$ is bounded on the (compact) set of future lightlike directions over $K$. Then on the future tail of each generator $\tau_\epsilon$ and the affine parameter are comparable, and affine future completeness implies future $\epsilon$-completeness for every $\epsilon$ (cf.\ \cite[Lemma 5.12]{lu19}). So for compactly generated horizons only standard (affine) completeness is needed, and Theorem \ref{cbqy2} already provides the hypothesis of Theorem \ref{wpos}, for every $N$.
\end{remark}

\subsection{Compact Cauchy horizons in the weighted case}

\begin{theorem} \label{wmain}
Let $(M,\mathscr{L},\psi)$ be a weighted Finsler spacetime with $\mathscr{L}\in C^{(k,1),\alpha}$, $3\le k<\infty$, $\alpha\in[0,1)$, and $\psi\in C^2$, satisfying the null $N$-convergence condition for some $N$ in $(-\infty,1)\cup[n,+\infty]$. Let $H$ be a compactly generated component of $H^-(S)$, $S$ a partial Cauchy hypersurface. Then $H$ is compact and $C^{k,\alpha}$ (smooth if $\mathscr{L}$ is smooth, analytic if $\mathscr{L}$ is analytic), and on $H$
\[
\p_n\psi(n)=0,\qquad \theta=\sigma^2=\textrm{Ric}(n)=\textrm{Ric}_N(n)=0,\qquad b=\bar R=0,
\]
so $H$ is totally geodesic and $\psi$ is constant along each generator.
\end{theorem}

\begin{proof}
The generators are future complete by Theorem \ref{cbqy2}, hence $\epsilon$-complete (Remark \ref{wcomp}), so $\theta_\psi\ge0$ at every Alexandrov point by Theorem \ref{wpos}. As in the proof of Theorem \ref{main}, the weighted version of Proposition \ref{comp} implies that $H$ is compact, and Theorem \ref{wat} with $D=H$, $\phi=1$ gives $\theta_\psi=0$ and $\mu^s=0$. The equation $[\p_iv^i_\psi]=0$ is of the same type as (\ref{qle}), with $\rho_\psi=e^{-\hat\psi}\rho\in C^2$ in place of $\rho$. So the proof of Theorem \ref{reg} applies and $H\in C^{2}$.

Let $\eta$ be an affinely parametrized generator. By $\theta_\psi=0$ we have $\theta=\psi'_\eta$, and the Raychaudhuri equation (\ref{ray}) reads $\psi''_\eta=-\textrm{Ric}(\dot\eta)-\sigma^2-\frac{1}{n-1}(\psi'_\eta)^2$. For $N\ne n$ it can be rewritten (this is a special case of \cite[Thm.\ 6.1]{lu19})
\be \label{wray}
\textrm{Ric}_N(\dot\eta)+\sigma^2+\Big(\frac{1}{n-1}+\frac{1}{N-n}\Big)(\psi_\eta')^2=0 ,
\ee
with $\frac{1}{N-n}=0$ for $N=+\infty$. The coefficient of the last term is $\frac{N-1}{(n-1)(N-n)}$ for $N$ finite. It is positive in the given range, so $\psi'_\eta=0$, $\sigma=0$ and $\textrm{Ric}_N(\dot\eta)=0$. For $N=n$ the inequality $\textrm{Ric}_{N=n}\ge0$ forces $\psi'_\eta=0$ along $\eta$, hence $\psi''_\eta=0$ and $\textrm{Ric}(\dot\eta)=\textrm{Ric}_{N=n}(\dot\eta)\ge0$, and the Raychaudhuri equation gives $\sigma=0$ and $\textrm{Ric}(\dot\eta)=0$. In all cases $\theta=\psi'_\eta=0$ and $\textrm{Ric}(n)=\textrm{Ric}_N(n)=0$. The shear equation (\ref{shear}) gives $\bar C=0$, so $\bar R=0$ and $b=0$. Hence $H$ is totally geodesic, and by Proposition \ref{tgreg} it is $C^{k,\alpha}$. If $\mathscr{L}$ is analytic, so is $H$ by Theorem \ref{reg}, since $\theta=0$.
\end{proof}

\begin{remark}[The borderline $N=1$]
For $N=1$ only $\epsilon=0$ is admissible and the last term in (\ref{wray}) disappears. All the previous steps still hold (compactness, $\theta_\psi=0$, $\mu^s=0$), but we get just $\sigma=0$ and $\textrm{Ric}_{1}(n)=0$, while $\psi'_\eta$ is not forced to vanish. So $b=\frac{\p_n\psi(n)}{n-1}\textrm{Id}$, that is, $H$ is totally umbilic rather than totally geodesic. Its regularity depends also on that of $\psi$. By the proof of Theorem \ref{reg} $H$ is $C^{k,\alpha}$ if $\psi\in C^{k-1,\alpha}$, $0<\alpha<1$, and it is smooth if $\mathscr{L}$ and $\psi$ are. In the latter case, let $f\colon M\to\mathbb{R}$ be a smooth function with $f=-\frac{1}{n-1}\psi(n)$ on $H$. Then $H$ is totally geodesic for the conformal Lagrangian $e^{2f}\mathscr{L}$, since its null Weingarten map is $b+\p_nf\,\textrm{Id}=0$. Here $f$ depends only on the base point, but $e^{2f}\mathscr{L}$ need not satisfy the null convergence condition away from $H$. In Theorem \ref{wsg} we use a different Lagrangian, with the same future causal cones as $\mathscr{L}$, which satisfies it, see \cite[Sect.\ 5.2, 5.3]{minguzzi26nsplit}.
\end{remark}

\subsection{Constant surface gravity in the weighted case}

In this subsection $\mathscr{L}$ and $\psi$ are smooth. The role of the mean Cartan torsion and of the mean Landsberg tensor is played by the analogous tensors of the weighted volume density
\be \label{wland}
I^\psi:=d^V\ln\big(e^{-\psi}\sqrt{-\det g_v}\big)=I-d^V\psi,\qquad J^\psi:=\nabla_GI^\psi .
\ee
As $I^\psi$ is positively homogeneous of degree $-1$ and annihilates $v$, the proof of Lemma \ref{xil} shows that on a smooth totally geodesic null hypersurface $H$ the 1-form $j^\psi:=J^\psi_n|_{TH}$ does not depend on $n$, and that $j^\psi(n)=0$, $j^\psi=(\tilde D_nI^\psi_n+\kappa I^\psi_n)|_{TH}=(\mathcal{L}_nI^\psi_n+\kappa I^\psi_n)|_{TH}$.

We use the fact that the weight can be absorbed into the Lagrangian. Let $\lambda:=e^{-\frac{2}{n-1}\psi}$. By \cite[Prop.\ 5.6]{minguzzi26nsplit} there is a smooth Finsler Lagrangian $\check{\mathscr{L}}$ on $M$ with the same future causal cones as $\mathscr{L}$, which coincides with $\lambda\mathscr{L}$ near the future light cones. It has the same null hypersurfaces and the same lightlike geodesics as $\mathscr{L}$, with affine parameter $\dd\tau_0=\lambda\,\dd t$, and
\be \label{absb}
\check b=b-\frac{\p_n\psi(n)}{n-1}\,\textrm{Id},\qquad \check\kappa=\kappa-\frac{2}{n-1}\,\p_n\psi(n),\qquad \check{\textrm{Ric}}(v)=\textrm{Ric}_1(v),
\ee
where the first two quantities refer to the same tangent field $n$, and $v$ is lightlike. Since $\textrm{Ric}_N\le\textrm{Ric}_1$ for every $N\in(-\infty,1]\cup[n,+\infty]$, the null $N$-convergence condition for $(\mathscr{L},\psi)$ implies the null convergence condition for $\check{\mathscr{L}}$. So, for smooth data, Theorem \ref{wmain} can also be deduced from Theorem \ref{main}, see \cite[Remark 5.7]{minguzzi26nsplit}.

\begin{proposition} \label{wric}
Assume the null $N$-convergence condition for some $N\in(-\infty,1]\cup[n,+\infty]$, and let $H$ be a smooth totally geodesic null hypersurface with $\p_n\psi(n)=0$, for instance that of Theorem \ref{wmain}. Then
\be \label{wricf}
\textrm{Ric}_n|_{TH}=i_n\dd\omega=\tfrac12\,\mathcal{L}_nj^\psi ,
\ee
hence $\tilde\omega:=\omega-\frac12j^\psi$ satisfies $\tilde\omega(n)=\kappa$, $i_n\dd\tilde\omega=0$, and $\tilde\omega\mapsto\tilde\omega+\dd f$ under $n\mapsto e^fn$. Moreover, $H$ is totally geodesic also for $\check{\mathscr{L}}$, and
\be \label{wrot}
\check\omega-\tfrac12\,\check j=\omega-\tfrac12\,j^\psi-\tfrac{1}{n-1}\,\dd(\psi(n)).
\ee
\end{proposition}

\begin{proof}
We prove (\ref{wricf}) directly, without using $\check{\mathscr{L}}$. As in the proof of Theorem \ref{ricj} we can assume $\kappa=0$. We have $G\psi(n)=G^2\psi(n)=0$ on $H$, where $G^2\psi:=G(G\psi)$. For a function $f(x,v)$ and $X\in TH$ we have $X(f(n))=d^Hf|_n(X)+\omega(X)\,d^Vf|_n(n)$. Since $\psi$ and $G\psi$ are positively homogeneous of degree zero and one, this gives $d^H\psi|_n=\dd(\psi(n))$ and $d^H(G\psi)|_n=0$ on $TH$. Thus, applying (\ref{comm}) to $\psi$ and to $G\psi$, we get on $TH$
\[
d^V(G\psi)|_n=j-j^\psi+\dd(\psi(n)),\qquad d^V(G^2\psi)|_n=\mathcal{L}_n(j-j^\psi),
\]
because $\tilde D_n$ acts as $\mathcal{L}_n$ on the 1-forms of $H$ which annihilate $n$ (see the proof of Theorem \ref{ricj}), and $\mathcal{L}_n\dd(\psi(n))=0$. The function $\textrm{Ric}_1=\textrm{Ric}+G^2\psi+\frac{1}{n-1}(G\psi)^2$ is $\ge0$ on the future light cone and vanishes at $n$, as $\textrm{Ric}(n)=0$ by (\ref{ray}). So its vertical differential at $n$ vanishes on $TH$, and by (\ref{chib}) and the identity $2\chi_n|_{TH}=\mathcal{L}_nj$ of Theorem \ref{ricj}
\[
2\,\textrm{Ric}_n|_{TH}=d^V\textrm{Ric}|_n+2\chi_n=-\mathcal{L}_n(j-j^\psi)+\mathcal{L}_nj=\mathcal{L}_nj^\psi .
\]
The first equality in (\ref{wricf}) is (\ref{dom}), and the properties of $\tilde\omega$ follow as in Theorem \ref{ricj}.

By (\ref{absb}) $\check b=0$ and $\check\kappa=\kappa$. We prove (\ref{wrot}). Extend $n$ to a lightlike field on a neighborhood $U$ of $H$, and let $\nu:=g_n(n,\cdot)$. The form $\omega$ is the rotation form of $H$ in the Lorentzian space $(U,g_n)$ \cite[Thm.\ 4.12]{minguzzi26d}, hence $2\,\omega(X)\nu=(\mathcal{L}_ng_n+\dd\nu)(X,\cdot)$ for $X\in TH$, and similarly for $\check\omega$. Let $\alpha:=j-j^\psi=(\mathcal{L}_n(d^V\psi|_n)+\kappa\, d^V\psi|_n)|_{TH}$. We have $\check g_n=\lambda\,g_n-\frac{2\lambda}{n-1}(d^V\psi\otimes\nu+\nu\otimes d^V\psi)$ \cite[Eq.\ (5.2)]{minguzzi26nsplit}. By inserting this expression, and using $\mathcal{L}_n\nu=\kappa\nu$ and $\p_n\lambda(n)=0$ on $H$, we get $\check\omega=\omega-\frac{1}{n-1}(\dd(\psi(n))+\alpha)$. Moreover, $\det\check g_v=\lambda^{n+1}\det g_v$ on the light cone, to which the vectors of $TH$ are tangent at $n$, thus $\check I_n=I_n-\frac{n+1}{n-1}\,d^V\psi|_n$ on $TH$ and $\check j=j-\frac{n+1}{n-1}\,\alpha$. Equation (\ref{wrot}) follows. Since $i_n\dd(\check\omega-\frac12\check j)=0$ by Theorem \ref{ricj} for $\check{\mathscr{L}}$, it gives also a second proof of (\ref{wricf}).
\end{proof}

If $\psi$ is a function on $M$ then $J^\psi=J$, so (\ref{ricjf}) holds unchanged, and $\textrm{Ric}_n|_{TH}=0$ if $\chi_\alpha=0$.

\begin{theorem}[Constant surface gravity, weighted case] \label{wsg}
Let $(M,\mathscr{L},\psi)$ be smooth and satisfy the null $N$-convergence condition for some $N\in(-\infty,1]\cup[n,+\infty]$. Let $H$ be a compactly generated component of $H^-(S)$. If $N\ne1$ then $H$ admits a smooth future-directed lightlike tangent field of constant surface gravity, and all the conclusions of Theorem \ref{sgn} hold, with $j$ replaced by $j^\psi$. If $N=1$ then $H$ is smooth, compact and totally geodesic with respect to $\check{\mathscr{L}}$, and Theorem \ref{sgn} holds for $\check{\mathscr{L}}$, so $H$ admits a field $n$ for which $\kappa-\frac{2}{n-1}\p_n\psi(n)$ is constant.
\end{theorem}

\begin{proof}
For $N\ne1$, by Theorem \ref{wmain} and Proposition \ref{wric} the proof of Theorem \ref{sgn} applies with $j^\psi$ in place of $j$. For $N=1$ apply Theorems \ref{main} and \ref{sgn} to $\check{\mathscr{L}}$, which has the same Cauchy horizons as $\mathscr{L}$, and use (\ref{absb}).
\end{proof}

The next example shows that for direction-dependent weights $\textrm{Ric}_n|_{TH}$ can be different from zero even if $\chi_\alpha=0$, in fact even in a Lorentzian spacetime.

\begin{example} \label{exw}
Let $M$, $a$, $b$, $c$, $\Xi$ and $\eta$ be as in Example \ref{exric}, thus $n=2$. We remove the cubic term from the Lagrangian of that example and introduce a weight,
\begin{align*}
g&=-2\,\dd u\,\dd s+(2u-u^2)\,\dd s^2+2u\,b(s)\,\dd s\,\dd y+\big(1-u^2+a(s)u\big)\dd y^2,\\
\psi&=-\frac{c(s)}{2}\,\frac{\dot y}{\dot s}\,\Xi ,
\end{align*}
where $\psi$ is understood to vanish for $\dot s=0$. So $(M,g)$ is a Lorentzian spacetime, $\chi_\alpha=0$ and $I=0$. As in Example \ref{exric}, for small $\varepsilon$ and $|\eta|$ the hypersurface $H=\{u=0\}$ is a compact Cauchy horizon, it is totally geodesic, and for $n=\p_s$ we have $\kappa=1$, $\omega=\dd s+\frac b2\dd y$ and $\textrm{Ric}_n(\p_y)=\frac12b'$, which does not vanish identically for $\eta\ne0$. We claim that for every $N\in(-\infty,1)\cup(n,+\infty]$ the null $N$-convergence condition holds for sufficiently small $|\eta|$. We have $\textrm{Ric}_N=\textrm{Ric}+G^2\psi-\frac{(G\psi)^2}{N-n}$. With the parametrization $(u,s,y,p)$ and the normalization $\dot s=1$ of Example \ref{exric} a direct calculation gives, up to terms of second order in $(u,p)$,
\begin{align*}
\textrm{Ric}&=b'p+\big(bb'-\tfrac12(a''+a')\big)u+\ldots,\\
G^2\psi&=-\tfrac12(c''+c')\,p+\big(\tfrac12(cb''+cb')+b'c'\big)u+\ldots,
\end{align*}
while $G\psi$ vanishes for $u=p=0$. By the choice of $b$ and $a$ the first order terms of $\textrm{Ric}+G^2\psi$ cancel out, the calculation being the same as in Example \ref{exric}. Hence $\textrm{Ric}_N$ vanishes at $u=p=0$ together with its first derivatives. For $\eta=0$ we have $\psi=0$, and $\textrm{Ric}_N=\textrm{Ric}$ is the same function as in Example \ref{exric}. So by the continuity argument given there $\textrm{Ric}_N\ge0$ on the lightlike vectors for $|\eta|$ small.

Here $j=0$ and $j^\psi=\frac12(c'+c)\,\dd y=b\,\dd y$, in agreement with (\ref{wricf}), and $\omega-\frac12j^\psi=\dd s$, as in Example \ref{exric}. The value $N=n$ is not included, for in that case $G\psi$ would vanish on the whole light cone.
\end{example}

\section{Conclusions}

In Part \ref{partI} we have proved that in a Finsler spacetime, and in particular in a Lorentzian one, a past-inextendible lightlike geodesic which is past-incomplete and imprisoned in a compact set can be varied slightly towards the past to become a timelike curve, without changing its set of past accumulation points. This result implies that the generators of a future Cauchy horizon that are past imprisoned in a compact set are past complete. There is no need to assume that the horizon is compact or differentiable, that the compact set is the same for all generators, or that some curvature condition holds.

The proof does not depend on the choice of a Finsler connection. It uses the Euler-Lagrange equation and the compactness of the set of normalized lightlike vectors over the imprisoning compact set. In this respect the Finslerian case is not more difficult than the Lorentzian one, although the metric depends on the direction and the geodesic can return to the same point with different directions.

In Part \ref{partII} we have extended to Lorentz-Finsler spacetimes the theory of $C^0$ null hypersurfaces developed in \cite{minguzzi14d}. The differentiability properties of horizons carry over once the semitangents are replaced by their Legendre images. The expansion of a horizon is the divergence of a flux that depends non-linearly on the gradient of the graphing function through the inverse Legendre map. Strict convexity of the eikonal set gives the sign of its singular part. This yields the quantitative area theorem, including a version for the sections cut by the level sets of a $C^1$ function with timelike differential, which holds for every pair of levels provided the boundary terms are calculated from the past of the sections. These terms are classical areas for every level outside a countable set.

The two parts are combined in the study of compactly generated Cauchy horizons. Under the null convergence condition, the completeness of the generators implies that the expansion is non-negative, and then by the area theorem the equation $\theta=0$ holds. This equation becomes, by using the eikonal equation satisfied by the graphing function, a uniformly elliptic quasi-linear equation. As a consequence, these horizons are compact, totally geodesic, and as regular as the Legendre map, in particular they are smooth or analytic when $\mathscr{L}$ is. Moreover, if $\mathscr{L}$ is smooth they admit a smooth lightlike tangent field of constant surface gravity, with no need of the condition $\chi_\alpha=0$ used in previous work. For smooth $\mathscr{L}$ the surface gravity of Killing horizons, compact or not, is also constant. So in Finslerian gravity the zeroth law for these horizons depends just on the null convergence condition, as in general relativity. The results on compact Cauchy horizons hold also under the weighted null convergence condition $\textrm{Ric}_N\ge0$ with $N\in(-\infty,1)\cup[n,+\infty]$, where the statement on the surface gravity requires that $\mathscr{L}$ and $\psi$ be smooth, and the mean Landsberg tensor is replaced by that of the weighted volume density. For $N=1$ one obtains totally umbilic horizons, which in the smooth case are totally geodesic with respect to a Lagrangian with the same future causal cones.

Some questions remain open. One is whether the regularity threshold $\mathscr{L}\in C^{(3,1)}$, which comes from the non-negativity of the expansion, can be lowered. Another is whether the vacuum equation $\textrm{Ric}(v)=0$, imposed on every lightlike vector $v$, implies $\textrm{Ric}_n|_{TH}=0$ on compact Cauchy horizons. Under the null convergence condition alone, or its weighted version, this is not the case (Examples \ref{exric} and \ref{exw}).

\section*{Acknowledgements}
For the writing of this paper we had the assistance of AI tools from Anthropic (Claude Opus 5.6) and OpenAI (GPT-6.3 Astra). This work was supported in part by a grant of access to OpenAI models through the ChatGPT for Academic Researchers program.

\bibliography{../../bibliografie/simultaneity,../../bibliografie/libri,../../bibliografie/miei,../../bibliografie/mieiPrep,../../bibliografie/mieiProc}
\bibliographystyle{plain}
\end{document}